\documentclass[longauth]{aa}
\usepackage{graphicx}
\usepackage{txfonts}
\usepackage[switch]{lineno}
\usepackage{booktabs}
\usepackage{subcaption}
\usepackage{amssymb}
\usepackage[table]{xcolor}
\usepackage{colortbl}
\usepackage{orcidlink}
\setcitestyle{aa}

\renewcommand{\emph}[1]{\protect\textit{#1}}
\usepackage{cancel}
\usepackage{ulem}
\usepackage{color}
\usepackage{natbib, twoopt}
\bibpunct{(}{)}{;}{a}{}{,}    
\definecolor{cobalt}{rgb}{0.06, 0.2, 0.65}
\hypersetup{
  colorlinks,
  citecolor=cobalt,
  linkcolor=cobalt,
  urlcolor=cobalt,
}
\makeatletter
  \newcommandtwoopt{\citeads}[3][][]{\href{http://adsabs.harvard.edu/abs/#3}%
    {\def\hyper@linkstart##1##2{}%
     \let\hyper@linkend\@empty\citealp[#1][#2]{#3}}}
  \newcommandtwoopt{\citepads}[3][][]{\href{http://adsabs.harvard.edu/abs/#3}%
    {\def\hyper@linkstart##1##2{}%
     \let\hyper@linkend\@empty\citep[#1][#2]{#3}}}
  \newcommandtwoopt{\citetads}[3][][]{\href{http://adsabs.harvard.edu/abs/#3}%
    {\def\hyper@linkstart##1##2{}%
     \let\hyper@linkend\@empty\citet[#1][#2]{#3}}}
  \newcommandtwoopt{\citeyearads}[3][][]%
    {\href{http://adsabs.harvard.edu/abs/#3}
    {\def\hyper@linkstart##1##2{}%
     \let\hyper@linkend\@empty\citeyear[#1][#2]{#3}}}
\makeatother

\usepackage{pifont}
\newcommand{\cmark}{\ding{51}}
\newcommand{\xmark}{\text{\ding{55}}}

\renewcommand{\emph}[1]{\protect\textit{#1}}
\usepackage{adjustbox}
\begin{document}

   \title{Linking multi-scale magnetic field morphology and\\ fragmentation properties in the G11.11-0.12 infrared dark cloud}
   
   \titlerunning{Linking multi-scale magnetic field morphology and fragmentation properties in G11}
   \authorrunning{A. Nucara et al.}

   \author{
          Alice~Nucara\inst{\ref{iaps}}\fnmsep\inst{\ref{ToV}}\fnmsep\inst{\ref{Haystack}}\fnmsep\thanks{alice.nucara@inaf.it}\orcidlink{0009-0005-9192-5491}
          \and
          Thushara~G.S.~Pillai\inst{\ref{Haystack}}\orcidlink{0000-0003-2133-4862}
          \and
          Alessio~Traficante\inst{\ref{iaps}}\orcidlink{0000-0003-1665-6402}
          \and
          Sergio~Molinari\inst{\ref{iaps}}\orcidlink{0000-0002-9826-7525}
          \and
          Gabriel~A.~P.~Franco\inst{\ref{ufmg}} \orcidlink{0000-0003-2020-2649}
          \and
          Veli-Matti~Pelkonen\inst{\ref{iaps}}\orcidlink{0000-0002-8898-1047}
          \and 
          Ugo~Lebreuilly\inst{\ref{Saclay}}\orcidlink{0000-0001-8060-1890}
          \and
          Seyma Mercimek\inst{\ref{JBCA}}\orcidlink{0000-0002-0742-7934}
          \and
          Chiara~Mininni\inst{\ref{iaps}}\orcidlink{0000-0002-2974-4703}
          \and Jens~Kauffmann\inst{\ref{Haystack}}\orcidlink{0000-0002-5094-6393}
          \and Ralf~S.~Klessen\inst{\ref{Heidelberg1}}\fnmsep\inst{\ref{Heidelberg2}}\orcidlink{0000-0002-0560-3172}
          \and
          Silvia~Leurini\inst{\ref{oac}}\orcidlink{0000-0003-1014-3390}
          \and
          Juan~D.~Soler\inst{\ref{iaps}}\fnmsep\inst{\ref{Vienna}}\orcidlink{0000-0002-0294-4465}
          \and
          Ian~W.~Stephens\inst{\ref{Worcester}}\orcidlink{000-0003-3017-4418}
          \and
          Paolo~Suin\inst{\ref{Saclay}}\fnmsep\inst{\ref{LAM}}\orcidlink{0000-0001-7044-3809}
          \and
          Leonardo~Testi\inst{\ref{DIFA}}\fnmsep\inst{\ref{Arcetri}}\orcidlink{0000-0003-1859-3070}
          \and
          Claudia~Toci\inst{\ref{Sevilla}}\fnmsep\inst{\ref{Arcetri}}\orcidlink{0000-0002-6958-4986}
          \and
          Qizhou~Zhang \inst{\ref{Cfa}}\orcidlink{0000-0003-2384-6589} 
          }

   \institute{INAF - Istituto di Astrofisica e Planetologia Spaziali, Via Fosso del Cavaliere 100, I-00133 Roma, Italy \label{iaps}
         \and
         Dipartimento di Fisica, Università di Roma Tor Vergata, Via della Ricerca Scientifica 1, I-00133 Roma, Italy \label{ToV}
         \and
         Haystack Observatory, Massachusetts Institute of Technology, 99 Millstone Rd., Westford, MA 01886, USA \label{Haystack}
         \and
         Institute for Astrophysical Research, Boston University, 725 Commonwealth Avenue, Boston, MA 02215, USA \label{Boston}
         \and
         Departamento de F\'\i sica -- ICEx -- UFMG, 
         Av. Ant\^onio Carlos 6627, 30.270-901
         Belo Horizonte, Brazil \label{ufmg}
         \and
         Université Paris-Saclay, Université Paris Cité, CEA, CNRS, AIM, F-91191, Gif-sur-Yvette, France \label{Saclay}
         \and 
         Jodrell Bank Centre for Astrophysics, Department of Physics \& Astronomy, The University of Manchester, Oxford Road, Manchester M13 9PL, UK \label{JBCA}
         \and
         Universität Heidelberg, Zentrum für Astronomie, Institut für Theoretische Astrophysik, Albert-Ueberle-Str. 2, 69120 Heidelberg, Germany \label{Heidelberg1}
         \and 
         Universität Heidelberg, Interdisziplinäres Zentrum für Wissenschaftliches Rechnen, Im Neuenheimer Feld 205, 69120 Heidelberg, Germany \label{Heidelberg2}
         \and
         INAF-Osservatorio Astronomico di Cagliari,  Via della Scienza 5, 09047 Selargius, Italy \label{oac}
         \and
         University of Vienna, Department of Astrophysics, T¨urkenschanzstraße 17, 1180 Wien, Austria \label{Vienna}
         \and
         Department of Earth, Environment, and Physics, Worcester State University, Worcester, MA 01602, USA \label{Worcester}
         \and 
         Aix Marseille Univ, CNRS, CNES, LAM Marseille, France \label{LAM}
         \and
         Alma Mater Studiorum Università di Bologna, Dipartimento di Fisica e Astronomia (DIFA), Via Gobetti 93/2, I-40129, Bologna, Italy \label{DIFA}
         \and
         INAF-Osservatorio Astrofisico di Arcetri, Largo E. Fermi 5, I-50125, Firenze, Italy \label{Arcetri}
         \and
         Universidad de Sevilla, ETSI, Camino de los Descubrimientos, 41092 Sevilla \label{Sevilla}
         \and
         Harvard-Smithsonian Center for Astrophysics, 60 Garden Street, Cambridge, MA 02138, U.S.A. \label{Cfa}
        }

        \date{Received June 16, 2026; accepted November 30, 2026}

  \abstract 
   {The interplay of gravity, turbulence, magnetic fields, and radiative feedback regulates the outcome of star formation, shaping how the gas in molecular clouds is assembled into clumps and cores.
   Yet the role of magnetic fields in governing the transition from large-scale filaments to fragmenting clumps remains among the least constrained aspects of this process.}
   {We perform a multi-scale morphological characterization of magnetic fields in the G11.11–0.12 (G11) infrared-dark cloud (IRDC) to explore potential connections between the magnetic field morphology and the fragmentation properties of dense clumps.}
   {We use multi-wavelength polarization observations, combining data from Observatório do Pico dos Dias (OPD), SOFIA, James Clerk Maxwell Telescope (JCMT), and Atacama Large Millimeter/Submillimeter Array (ALMA), to trace the magnetic fields from the cloud envelope down to the sub-pc scales,
   and continuum dust emission to characterize fragmentation. 
   To interpret our results, 
   we perform the same analysis on a set of ALMA-like synthetic observations of continuum and polarized dust emission from radiative magneto-hydrodynamic (RMHD) simulations designed to explore the impact of clump magnetization and clump evolution on the observables.}
   {The 10\,pc-scale magnetic field of G11 is broadly coherent across datasets: it is perpendicular to the spine of the cloud.
   At the scales of $\sim$\,$1$\,pc, two prominent clumps emerge: P1, known to be hosting a high-mass protostellar object, and P2, a fainter and highly fragmented clump. 
   Toward P1, polarized emission is detected with magnetic field perpendicular to the dominant local peak, but re-oriented with respect to the large-scale field. 
   No polarized emission is detected toward P2, likely due to sensitivity limitations. 
   The comparison with synthetic observations suggests that the contrasting morphological and polarization properties of P1 and P2 can be explained by differences in clump evolution and, potentially, by differences in the local dynamical importance of magnetic fields.
   } 
   {Fragmentation in IRDCs is shaped by the interplay of forces, whose relative importance varies from clump to clump even within the same cloud, producing different fragmentation outcomes within the same environment.
   The synthetic observations provide a novel quantitative framework for interpreting the observed sub-pc continuum and magnetic field properties.
   Moreover, they suggest that magnetic fields both shape and respond to the overall gas flows of the clump.
   }


   \maketitle

\section{Introduction}
    \begin{figure*}
        \centering
        \includegraphics[width=\textwidth]{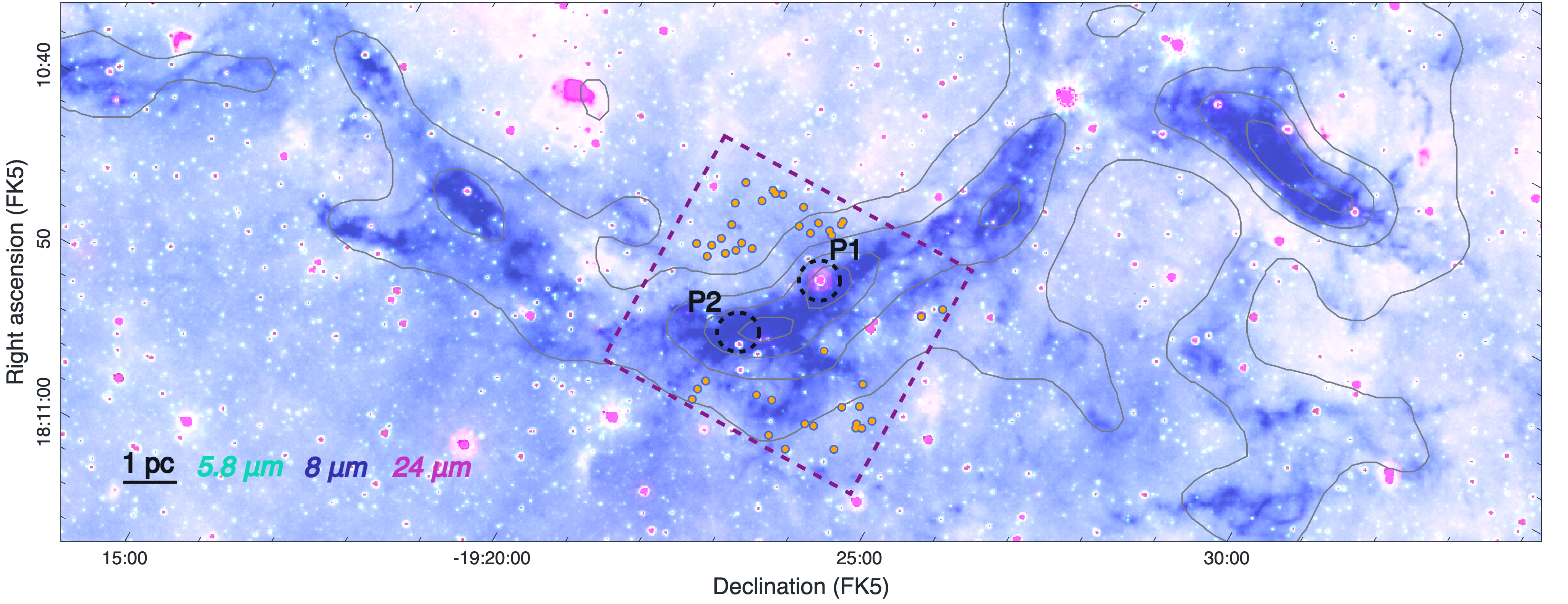}
        \caption{Infrared overview of G11 obtained by combining {\it Spitzer} Space Telescope data at 5.8, 8.0, and 24\,$\mu$m (in green, blue, and purple, respectively). 
        The dashed purple box indicates the G11 area targeted by the large-scale \textit{Herschel}, SOFIA, and SCUBA observations in Figure~\ref{fig:angle_sequence_allscales}\,(a-c).
        The dashed black circles indicate the field of view covered by the sub-pc scale ALMA observations toward the P1 and P2 location, displayed in Figure~\ref{fig:angle_sequence_allscales}.
        The orange points mark the position of the stars from the OPD-2MASS catalog derived in Section \ref{sec:Near-IR data selection}, and used to retrieve starlight near-IR polarization toward G11.
        The contours mark H$_2$ column density levels derived from the {\it Herschel} satellite observations. 
        They correspond to 2, 3, 4, and 5 $\times 10^{22}$\,cm$^{-2}$ (\citealt{2020MNRAS.492.5420S}).
        }
        \label{fig:Spitzer_overview}
    \end{figure*}

    \noindent 
    Massive infrared-dark clouds (IRDCs) are cold ($\leq$\,25\,K), dense ($>$\,$10^5$\,cm$^{-3}$) regions known to be hosting the pristine, relatively unprocessed phases of high-mass star formation (e.g., \citealt{1999ESASP.427..671E}, \citealt{2000ApJ...543L.157C}). 
    Within these environments, the interplay of gravity, turbulence, magnetic fields, and radiative feedback regulates the outcome of star formation, shaping how gas is assembled into clumps and cores ($\sim$\,1\,pc and $\sim$\,0.1\,pc, respectively; e.g., \citealt{2007prpl.conf...63B}, \citealt{2011EAS....51..133K}, \citealt{2018ARA&A..56...41M}, \citealt{2019ApJ...878...10T}, \citealt{2020AJ....160...78R}, \citealt{2020NatAs...4.1195P}, \citealt{2020MNRAS.491.4310T},  \citealt{2021A&A...647A..78A}, \citealt{2021ApJ...915L..10S}, \citealt{2024MNRAS.528.1460R},
    \citealt{2024ApJ...962..136W}). 
    In this framework, magnetic fields are believed to play a key role in regulating cloud collapse and fragmentation, eventually allowing high-mass star formation (HMSF) to occur (e.g., \citealt{2014ApJ...792..116Z}, \citealt{2014prpl.conf..149T}, \citealt{2015ApJ...799...74P}, \citealt{2016A&A...593L..14F}, \citealt{2019ApJ...884...48C},
    \citealt{2025ApJ...992..103Z}).
    Yet, observational constraints on their exact influence are still not definitive (e.g., \citealt{2018A&A...614A..64B}, \citealt{2020A&A...644A..52A}, \citealt{2021ApJ...912..159P}, \citealt{2023ASPC..534..193P}, \citealt{2024ApJ...972L...6S}). 
    
    Theoretical models and numerical simulations have provided observers with insights into the impact of cloud magnetization.
    From filament to core scales, models suggest that magnetic fields provide support against gravity, possibly influencing the direction of gas flows, favoring the formation of filamentary structures, and reducing the fragmentation in comparison to weakly magnetized or non-magnetized environments (e.g., \citealt{1978PASJ...30..671N}, \citealt{2011ApJ...729...72P}, \citealt{2013ApJ...774..128S}, \citealt{2019FrASS...6....7K}, \citealt{2019FrASS...6....5H}, \citealt{2020MNRAS.497.4196S},
    \citealt{2022ApJ...925..196I}).
    In combination with feedback mechanisms, they are also responsible for regulating the star formation efficiency (SFE) and therefore the shape of the stellar mass distribution
    (e.g., \citealt{2017ApJ...847..104O}, \citealt{2021MNRAS.507.2448M}, \citealt{2022A&A...668A.147H}). 
   
    The current lack of a complete observational understanding of magnetization motivates our study of magnetic fields at the onset of HMSF in the G11.11-0.12 (hereafter, G11) IRDC, also known as the \textit{Snake}.
    It is one of the most well-characterized clouds in the Galaxy and one of the first IRDC to be discovered (\citealt{1998ApJ...508..721C}). 
    With a previously reported distance of 3.6\,kpc (\citealt{1998ApJ...508..721C}, \citeyear{2000ApJ...543L.157C}), G11 was estimated to have a length of $\sim$\,$30$\,pc and a mass of around $10^5$\,M$_\odot$ (\citealt{2006A&A...447..929P}, \citealt{2010A&A...518L..95H}, \citealt{2013A&A...557A.120K}). 
    Most recent distance estimates, however, suggest revised values of 2.92\,kpc (\citealt{2018MNRAS.473.1059U}), or 4.1\,kpc (\citealt{2022ApJS..262...42L}, \citealt{Coude2026}) which we adopt in this work. 
    
    In the seminal work by \cite{2000ApJ...543L.157C}, compact sub-millimeter (sub-mm) sources were identified from the James Clerk Maxwell Telescope (JCMT; \citealt{2009ApJS..182..143M}) continuum imaging. 
    The brightest continuum object P1 was characterized by \cite{2000ApJ...543L.157C}, and the remaining sources numbered as P2-P7 by \cite{2003ApJ...588L..37J}. 
    The present work focuses on P1 and P2, the two sources covered by our Atacama Large Millimeter/Submillimeter Array (ALMA) observations, whose positions we take to be the respective $850\,\mu$m emission peaks.
    P1 is the best-characterized star-forming site in the cloud. 
    \cite{2014MNRAS.439.3275W} already resolved it into a chain of fragments with the Submillimeter Array (SMA), and it has recently been classified as a hub-filament system at its onset (\citealt{2024MNRAS.527.5895D}, \citealt{2025A&A...694L..18B}).
    P1 hosts the only high-mass young stellar object currently known in G11, associated with water and Class II methanol maser emission and an ionized jet (\citealt{2006A&A...447..929P}, \citealt{2014ApJ...796..130R}).  
    \textit{Herschel}-based Spectral Energy Distribution (SED) fitting by \cite{2010A&A...518L..95H} assigned to P1 the highest temperature and luminosity values among the 18 young stellar sources (YSOs) they identify along the filament, corresponding to $T_{\rm dust} = 24$\,K and $L = 1346$\,L$_\odot$, respectively. 
    However, no detectable radio emission from a developed H{\sc ii} region is associated with it.
    MeerKAT data place an upper limit of $\sim$\,$10\,\mu\mathrm{Jy/bm}$ (r.m.s. at 1.3\,GHz; \citealt{2024MNRAS.531..649G}), which does not rule out the presence of a young, deeply embedded, compact H{\sc ii} region. 
    P2, in contrast, has not been characterized individually in the literature beyond its original classification as a compact cold sub-mm source (\citealt{2006A&A...450..569P}). 
    \textit{Herschel}-based studies identify P2 to be hosting at least one significantly lower luminosity YSO ($T_{\rm dust} = 21$\,K, $L = 25$\,L$_\odot$) in its immediate vicinity (\citealt{2010A&A...518L..95H}).
    The available information suggests that internal radiative feedback has no substantial impact on the star formation process within G11.

    Findings from \cite{2004ApJ...616..925F} indicated that, at cloud scale, G11 can be modeled as a filament that is radially supported by a predominantly poloidal magnetic field. However, this conclusion was not based on direct measurements of the magnetic field morphology; rather, it resulted from theoretical modeling of the filament structure using the SCUBA continuum observations presented by \cite{2000ApJ...543L.157C}.
    Direct observational constraints on the magnetic field geometry have become available more recently through polarimetric observations. 
    Using near-infrared (near-IR) polarimetry obtained with SIRPOL, \cite{2023MNRAS.525..107C} investigated the magnetic field structure in G11 and argued that a strong magnetic field may have promoted preferential collapse along the field lines, leading to the formation of the main filament, which is preferentially perpendicular to the magnetic field. 
    Independent measurements of the preferentially perpendicular magnetic field were obtained through sub-mm observations with SCUPOL on the JCMT analyzed by \cite{2015ApJ...799...74P} and far-IR polarimetry with SOFIA  (\citealt{2023ApJ...953...66N}, \citealt{2025ApJ...995..181S}). 
    In particular, they found that the magnetic field strength increases toward the dense spine of the cloud and that the relative orientation between the field and the filament changes with density, from nearly parallel in the lower-density regions of the filament to predominantly perpendicular in its denser parts.
    The dynamical importance of the magnetic field has also been assessed in several studies. 
    \cite{2025ApJ...995..181S} reported virial parameters below unity, indicating that the cloud would be expected to undergo collapse in the absence of magnetic support.
    Instead, the magnetic field appears sufficiently strong to provide support against collapse, also likely reducing fragmentation and thus promoting HMSF, as discussed by \cite{2015ApJ...799...74P} and \cite{2023MNRAS.525..107C}.
    Further analysis also revealed that magnetic fields in G11 likely dominate over turbulence at the cloud scale (\citealt{2023ApJ...953...66N}).

    To improve our understanding of the magnetic field structure across G11, we combine multi-scale and multi-wavelength polarization observations with synthetic observations. 
    The polarization data allow us to trace the magnetic field topology from the large-scale cloud down to the scales of clumps and, eventually, cores.
    In parallel, synthetic observations are used to investigate the observational signatures associated with different levels of clump magnetization and their impact on fragmentation. 
    By comparing the synthetic dataset with the observed continuum emission and magnetic field morphology, we constrain the magnetic field properties of G11 and examine their connection to the local fragmentation of the cloud.
    
    The paper is structured as follows. 
    In Section \ref{sec:Observations}, we describe the observational datasets used in this work.
    In Section \ref{sec:Methods}, we provide an overview of the methodologies employed for the computation of polarization parameters and the multi-scale continuum characterization.
    The obtained results are presented in Section \ref{sec:Multi-wavelength and multi-scale continuum} and \ref{sec:Multi-wavelength and multi-scale polarization data}.
    In Section \ref{sec:Comparison with synthetic observations of clump collapse}, we report on ALMA-like synthetic observations of clump collapse obtained from radiative magneto-hydrodynamic simulations (RMHD), which we use to interpret the observational data.
    Section \ref{sec:Discussion} is dedicated to a broader discussion of our results in comparison with the literature.
    Finally, in Section \ref{sec:Conclusions} we draw the most relevant conclusions from this work.
    
\section{Observations}\label{sec:Observations}

    We present here the collection of observational datasets obtained for this work,
    spanning from the near-IR to mm wavelengths. 
    Altogether, these observations cover a region with a $\sim$\,$3^{\prime}$ (or $\sim$\,3.6\,pc) radius, centered at coordinates RA 18:10:30.608, Dec -19:22:23.638, down to a resolution of $\sim$\,$1.3^{\prime\prime}$ ($\sim$\,0.025\,pc). 
    The new observations are described in order from large to small spatial scales.
    The relative beam size and equivalent spatial scales are displayed in the overview in Table~\ref{tab:overview}. 

    Dust grains are expected to align with their major axis perpendicular to the local magnetic field (\citealt{1951ApJ...114..206D}).
    Throughout this work, the polarization angles of the OPD-2MASS near-IR starlight data are presented unrotated, since extincted starlight is polarized parallel to the plane-of-sky magnetic field and the measured angles therefore directly trace the magnetic field position angles. 
    In contrast, the SOFIA/HAWC+ far-IR and ALMA mm dust emission polarization angles are rotated by $90^\circ$, as thermal dust emission is polarized perpendicular to the field. 
    After this rotation, all polarization angles consistently represent the inferred plane-of-sky magnetic field orientations.

    \subsection{Observatório do Pico dos Dias starlight near-IR polarization data}

    Starlight near-IR polarization data toward G11 were taken on the nights 2016 July 25 and 26 at the 1.6 m telescope of the Observatório do Pico dos Dias (OPD, Brazil). 
    The instrumental set was composed of the IAGPOL polarimeter (\citealt{1996ASPC...97..118M}), together with a near-IR detector (HAWAII 1024 $\times$ 1024 pixels, CamIV). 
    The polarimeter consists of a rotating achromatic half-wave plate followed by a calcite Savart prism, and a spectral band filter (H-band). 
    
    A set of eight positions of the half-wave plate, positioned at intervals of $22.5^{\circ}$, was obtained. 
    Sixty images of 10\,s each were acquired for each position of the half-wave plate, while the telescope was dithering to remove the thermal background signal, adding up to a total exposure of 600\,s per half-wave plate position. 
    By rotating the half-wave plate in discrete and successive angles of $\phi = 22.5^\circ$, the orientation of linear polarization of the incident light changes in steps of $45^\circ$. 
    The analyzer splits the light beam into two orthogonally polarized components, which are simultaneously collected by the detector. 
    Consecutive rotations of the half-wave plate produce relative intensity variations between the two components, defining an oscillating modulation function proportional to $\cos 4\phi_i$. 
    
    The flux-normalized Stokes $Q$ and $U$ (identified by $q$ and $u$) are determined through a least-squares fitting of the oscillating modulation function, using the relative intensity for all targets at each position of the half-wave plate. 
    Thereafter, this allows calculation of the degree of polarization (or polarized fraction, $PF$) and the orientation in the plane of the sky ($\theta$). 
    In this way, $PF$ and $\theta$ were found for the majority of the point-like 2MASS sources, for which near-IR reddening is characterized (\citealt{2006AJ....131.1163S}) in the observing fields of view.
    Hereafter, we refer to this sample as OPD-2MASS combined catalog.

    \subsection{SOFIA far-IR polarization data}
    SOFIA was an airborne observatory jointly operated by the National Aeronautics and Space Administration (NASA) and the German Aerospace Center (DLR) from 2010 to 2022. 
    G11 was observed with the HAWC+ instrument in Band E (centered at $214\ \mu\mathrm{m}$) at an angular resolution of $18.2^{\prime\prime}$, equivalent to $\sim$\,0.36\,pc \citep{Harper2018}, sampled on a finer grid of $4.5^{\prime\prime}$\,$\times$\,$4.5^{\prime\prime}$. 
    The data were acquired under two separate programs in Chop–Node mode: Program 05-0206 on Flight 394 (PI: T. Pillai; 2017/05/12) and Program 06-0027 on Flight 486 (PI: I. Stephens; 2018/07/13). 
    We retrieved the final Level 4 products from the IRSA archive\footnote{\url{https://irsa.ipac.caltech.edu/applications/sofia/}.} that was a mosaic of seven overlapping pointings from the two programs (AORs \#1, 2 and AORs \#1, 2, 3, 4, and 5, respectively). 
    These products are identical to the FIELDMAPS data products for this cloud \footnote{\url{https://doi.org/10.7910/DVN/SMDSBB}}.

    For our analysis, we extracted a $\sim$\,$5'\times5'$ map centered on the P1 position, from which we extracted Stokes $I$, polarization angle, and debiased polarization‐fraction ($PF_{\rm deb}$) maps, together with the corresponding uncertainty maps ($\sigma_I$ and $\sigma_{PF_{\rm{deb}}}$, respectively). 
    We applied the following quality cuts:\\
    \[
      \quad \quad \quad \quad \quad \quad \quad \quad \quad \quad PF_{\rm{deb}} < 25\%\,, 
    \]
    \[
      \quad \quad \quad \mathrm{SNR}(I)\equiv\frac{I}{\sigma_I} > 100\,, \quad \mathrm{SNR}(PF_{\rm{deb}})\equiv\frac{PF_{\rm{deb}}}{\sigma_{PF_{\rm{deb}}}} \geq 3\,.
    \]
    
    SOFIA/HAWC+ data across the full extent of G11 have been independently analyzed by \cite{2023ApJ...953...66N}, \cite{2025ApJ...995..181S} and \cite{Coude2026}, focusing in particular on the study of dust polarization fraction as a function of the total intensity. 
    \cite{2023ApJ...953...66N} also analyzed the properties of dust grains using the radiative torque alignment theory and discussed potential evidence for grain growth in G11.

    \subsection{ALMA mm data}\label{sec:ALMA mm data}

    To target the densest structures in G11, we analyzed calibrated polarization data obtained for ALMA project \textit{2016.1.00985.S} (PI: Pillai). 
    Band 6 (reference frequency 224\,GHz, corresponding to 1.3\,mm) ALMA observations were conducted on 2018 July 13 toward the P1 clump containing the high-mass protostar MM1 (RA 18:10:28.250, Dec -19:22:30.40) and the P2 clump (RA 18:10:33.741, Dec -19:21:49.04). 
    The observations targeted four continuum spectral windows, spanning frequencies in the range from 223.013 to 242.981 GHz, with a 2 GHz bandwidth per window, each containing 64 channels. 
    Using the C43-2 ALMA array configuration, the achieved angular resolution was $1.27^{\prime\prime}$ (0.025\,pc), with a synthesized beam having a major axis of $1.43^{\prime\prime}$ and a minor axis of $1.12^{\prime\prime}$. 
    The field of view (FOV) expressed in terms of the full-width-at-half-maximum (FWHM) of the primary beam is $\sim$\,$25^{\prime\prime}$ and the maximum recoverable scale (MRS) is $\sim$\,$10^{\prime\prime}$ ($\sim$\,0.5 and 0.2\,pc, respectively).

    Two execution blocks (EBs), Xae73 and Xb55b, were successfully calibrated in both total intensity and polarization. 
    Data reduction and calibration were performed using the Common Astronomy Software Application package (CASA version 5.1.1-5) following standard ALMA procedures, with band-pass calibration performed using J1924-2914, phase calibration with J1832-2039, and polarization calibration with J1733-1304. 
    The polarization calibrator, J1733-1304, showed a polarization fraction of 2.27\%, and the obtained polarization solutions were consistent with typical calibration values. 
    Minor issues were encountered in EB Xb55b, where phase noise affected four antennas during scan 15, resulting in $<$\,$1\%$ of the calibration data being flagged. 
    Two additional QA0\_SEMIPASS EBs from 2018 June 2 are available in the archive, but were discarded from the analysis due to the low polarization fraction of the calibrator.
    
    The total on-source integration time toward P1 was $\sim$\,$20$\,minutes.
    P2, instead, was originally observed as two different pointings toward P2a and P2b targets, which were combined into a single mosaic, yielding a total integration time of $\sim$\,$40$\,minutes.
    The observed precipitable water vapor (PWV) at the time of the observations was 2.53\,mm, yielding uncertainties ($\sigma$) on the $I$, $Q$, and $U$ Stokes parameters of $\sim$\,($0.19,\,0.022,\,0.035$)\,mJy/bm for P1 and $\sim$\,($0.13,\,0.016,\,0.018$)\,mJy/bm for P2, respectively.
    While Stokes $Q$ and $U$ maps meet the sensitivity request of 0.04\,mJy/bm, Stokes $I$ maps exhibited a higher r.m.s. due to the presence of extended emission in the field, combined with missing short-spacing information.
    Stokes $I$ self-calibration on P1 did not significantly improve the imaging, which we performed using the Hogbom deconvolution algorithm and the natural weighting scheme.
    The true thermal noise level of the Stokes $I$ maps is estimated to be $\sim$\,0.04 and $\sim$\,0.02\,mJy/bm, respectively.

    \subsection{Complementary ancillary data}
    To place the new continuum and polarization observations in context, in this work we make use of ancillary datasets that provide information on the continuum emission and magnetic field structure of G11. 
    Specifically, continuum data from the Hi-GAL survey provide the 250\,$\mu$m emission on the cloud scale (\citealp{2017MNRAS.471..100E}) and the column density map derived by \cite{2020MNRAS.492.5420S}.
    Both the column density and the temperature maps were obtained by a pixel-by-pixel fitting of the single-temperature gray-body function toward photometrically calibrated Hi-GAL 160--500\,$\mu$m mosaics (as described in \citealt{2013ApJ...772...45E}), rebinned to the 500\,$\mu$m resolution.
    They adopted $\kappa_{1000\,\rm GHz}=0.1$\,cm$^2$/g, which takes into account a gas-to-dust ratio of 100, as opacity value and a fixed spectral index $\beta= 2$ (\citealt{2020MNRAS.492.5420S}).
    
    SCUBA 850\,$\mu$m continuum and SCUPOL polarized dust emission data from \cite{2015ApJ...799...74P} provide a sub-mm emission and cloud-scale magnetic field reference.
    {\it Spitzer} Space Telescope data at 5.8, 8.0, and 24\,$\mu$m provide the infrared overview of the cloud displayed in Figure~\ref{fig:Spitzer_overview}.
    
\section{Methods}\label{sec:Methods}    
    \subsection{Near-IR data selection}\label{sec:Near-IR data selection}
    
    \begin{figure*}[ht]
        \centering
        \includegraphics[width=\textwidth]{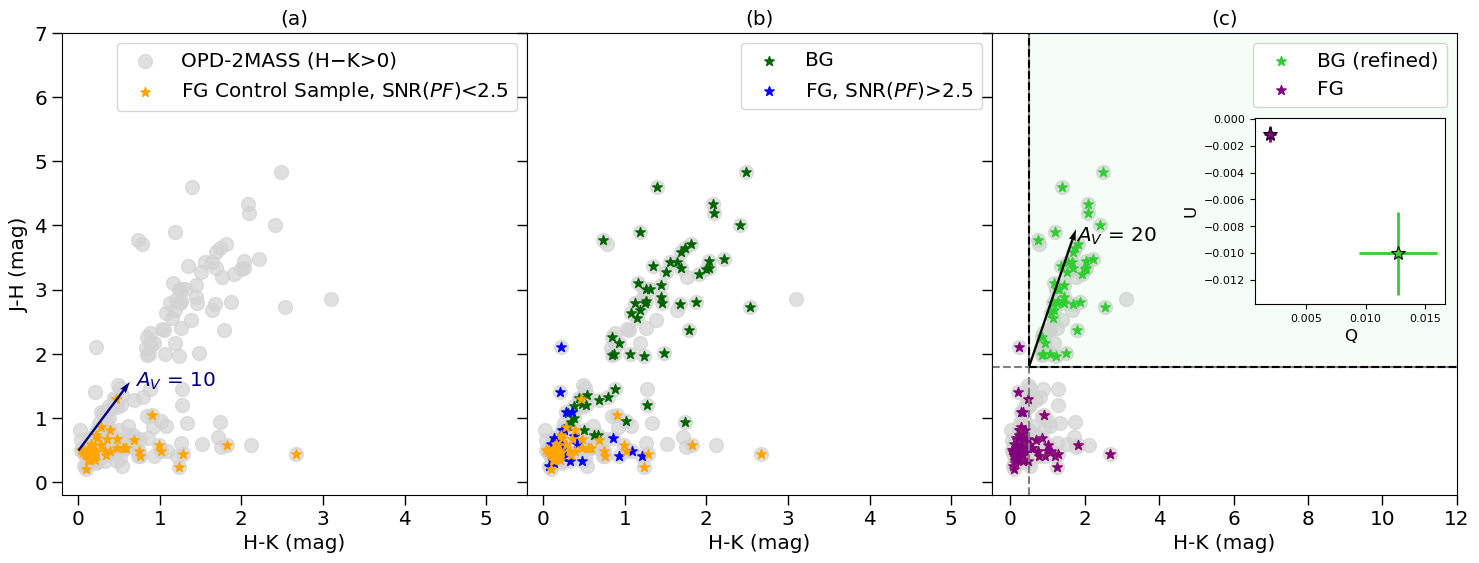}
        \caption{Identification of a robust sample of BG stars from the OPD-2MASS combined catalog.
        Color--color diagrams are shown for all OPD-2MASS stars with \(H-K > 0\) (gray data points).
        a) FG control sample made of stars with StarHorse distances $< 3$\,kpc and no significant polarization detections (yellow; $\mathrm{SNR}(PF)$\,$<$\,$2.5$). 
        The overplotted reddening vector corresponds to $A_V = 10$\,mag. 
        This control sample shows minimal extinction. 
        b) FG stars with significant polarization detections (blue; $\mathrm{SNR}(PF)$\,$>$\,$2.5$, distance $< 3$\,kpc) separated from potential BG stars (dark green; $\mathrm{SNR}(PF)$\,$>$\,$2.5$, distance $\geq 4$\,kpc or with indeterminate distances). 
        c) Final segregation into total FG stars (purple) and refined BG stars (light green), with the refined-selection region ($J-H > 1.8$, $H-K > 0.5$) outlined. 
        A reddening vector corresponding to $A_V = 20$\,mag is overplotted. 
        In the inset plot, we display the variance-weighted mean $Q$ and $U$ for our refined BG (light green) and total FG stars (purple) with their corresponding uncertainties.
        }
        \label{fig:NearIR_selection}
    \end{figure*}
    
    \noindent Our primary objective was to identify a robust sample of background (BG) stars from the OPD-2MASS combined catalog for which the polarization angle can be reliably used to trace the magnetic field geometry in the cloud. 
    Our analysis combined photometric, astrometric, and polarimetric data, including distances from the StarHorse catalog \citep{2022yCat.1354....0A}. 
    Specifically, the StarHorse catalog provides photo-astrometric distance estimates: it combines the fitting of stellar isochrones and Gaia EDR3 parallaxes with multi-band photometry and Galactic density priors, to jointly infer distances, extinction ($A_{V}$), and stellar parameters. 
    This distinction is particularly relevant for inner-galaxy $\sim4$\,kpc-distant clouds like G11, where the parallaxes of faint stars can be poorly constrained (0.25\,mas).
    
    In Figure~\ref{fig:NearIR_selection}\,(a) we present the raw color--color diagram for all OPD-2MASS stars with $H$\,$-$\,$K$\,$>$\,0. 
    First, we defined a control sample of foreground (FG) sources satisfying both a StarHorse distance $<3$\,kpc and no significant polarization detection, i.e., sources exhibiting $\mathrm{SNR}(PF)<2.5$.
    Given the most recent distance estimate for G11 of 4.1\,kpc \citep{2022ApJS..262...42L}, the 3\,kpc cutoff provides a conservative threshold to discriminate between foreground stars and sources potentially associated with, or located behind, the cloud.
    The 45 sources identified as FG control sample are highlighted with yellow markers in Figure~\ref{fig:NearIR_selection}.
    A reddening vector corresponding to $A_V$\,=\,10\,mag, calculated using the extinction coefficients from \citet{Rieke1985}, is also overplotted. 
    Notably, we do not observe any evidence for nearby stars ($<$\,3\,kpc) showing extinctions greater than a few magnitudes in \(A_V\). 

    Second, to isolate the stellar populations of truly BG stars, we identified FG stars with $\mathrm{SNR}(PF)$\,$>2.5$ and distances less than 3\,kpc, which are expected to be located in front of the cloud. 
    The 31 sources with significant polarization detections identified as FG are highlighted with blue markers in Figure~\ref{fig:NearIR_selection}\,(b).
    We then selected as potential BG stars those with $\mathrm{SNR}(PF)>2.5$ and distances $\geq4$\,kpc or with indeterminate distances. 
    This initial classification is shown in Figure~\ref{fig:NearIR_selection}\,(b), with the potential 62 BG stars highlighted with dark green markers.

    The inspection of the color--color diagram revealed that a subset of the putative BG stars overlapped with the region occupied by the total FG population, obtained by considering together the FG control sample and the FG stars with significant polarization.
    The total FG population counts 76 stars and is highlighted with purple markers in Figure~\ref{fig:NearIR_selection}\,(c). 
    To further refine our selection, we introduced an additional criterion based on extinction, following a similar approach to \cite{2023MNRAS.525..107C}.
    A reddening vector corresponding to $A_V = 20$\,mag is shown as a visual reference for the expected displacement of stellar colors due to extinction. 
    Eventually, we required BG stars to exhibit high-extinction characteristics, namely $J-H>1.8$ and $H-K > 0.5$.
    These criteria selected 43 stars that show high line-of-sight extinction and are thus more likely to be located behind the cloud.
    They are highlighted with light green markers in Figure~\ref{fig:NearIR_selection}\,(c).

    We then computed inverse-variance-weighted mean Stokes parameters. 
    The 31 FG stars with $\mathrm{SNR}(PF)>2.5$ contribute $\sim74\%$ of the total weight, dominating the FG means: $\langle q\rangle_{\rm FG}$\,$=$\,$0.00193$ and $\langle u\rangle_{\rm FG}=-0.00114$. For the 43 refined BG stars, $\langle q\rangle_{\rm BG}=0.01273$ and $\langle u\rangle_{\rm BG}=-0.01003$, yielding $\Delta q=0.01080$ and $\Delta u=-0.00889$.
    
    Since the observed scatter exceeded the individual measurement uncertainties, we estimated the uncertainties on the means from the sample dispersion, to account for the dominant source of variability. 
    With $\mathrm{std}(q,u)_{\rm FG}=(0.00450,0.00534)$ and $\mathrm{std}(q,u)_{\rm BG}=(0.02143,0.02044)$, quadrature propagation gives $\sigma_{\Delta q}=0.00331$ and $\sigma_{\Delta u}=0.00318$, corresponding to component-wise significances of $3.3\sigma$ and $2.8\sigma$, respectively. Assuming independent $q$ and $u$ uncertainties, the joint statistic is
    $
    \chi^2=\left(\frac{\Delta q}{\sigma_{\Delta q}}\right)^2+
    \left(\frac{\Delta u}{\sigma_{\Delta u}}\right)^2
    =18.47,
    $
    with two degrees of freedom. This yields $p\simeq9.7\times10^{-5}$, equivalent to approximately $3.9\sigma$ for a two-sided Gaussian test.
    
    As also shown in the inset plot in Figure~\ref{fig:NearIR_selection}\,(c), 
    the BG and FG stars are distinct in $q$ and $u$ at high significance, demonstrating that we have a robust BG sample of 43 stars. 
    To correct for the residual FG polarization, we subtracted the FG mean $q$ and $u$ from the BG measurements.
    Figure~\ref{fig:NearIR_selection}\,(c) displays the final color--color diagram with our refined BG selection. 
    The demarcated region, defined by $J-H$\,$>$\,$1.8$ and $H-K$\,$>$\,$0.5$, is highlighted with dashed lines and a semi-transparent rectangle. 
    The final, FG-corrected BG polarization angles are then overplotted as white vectors in Figure~\ref{fig:angle_sequence_allscales}\,(a), providing a visual confirmation of our refined BG star selection.
    The thresholds used for this near-IR data selection were determined through a series of tests aimed at balancing the reliability of the selected background sample against the need to preserve sufficient statistics. 

    \subsection{Computation of polarization parameters from ALMA data}\label{sec:Computation of polarization parameters from ALMA data}
    Using the available Stokes $I$, $Q$, and $U$ (see Section \ref{sec:ALMA mm data}), we computed the polarization intensity, its fraction with respect to the total intensity, the polarization angle and its projection on the plane of the sky. 
    We then performed a debiasing strategy to correct for the intrinsic positive bias in the polarization measurements (\citealt{2006PASP..118.1340V}), obtaining the debiased polarization intensity and its uncertainty:
    \begin{align}
        PI_{\rm{deb}} &= \sqrt{Q^{2} + U^{2} - 0.5\,(\sigma_Q^2 + \sigma_U^2)}\,, %&
    \end{align}
    \begin{align}
        \sigma_{PI_{\rm{deb}}} &= \frac{\sqrt{Q^{2}\sigma_Q^2 + U^{2}\sigma_U^2}}{PI_{\rm{deb}}}\,, 
    \end{align}
    \noindent as well as the debiased polarization fraction and its uncertainty:
    \begin{align}
        PF_{\rm{deb}} &= \frac{PI_{\rm{deb}}}{I}, 
    \end{align}
    \begin{align}
        \sigma_{PF_{\rm{deb}}} &= PF_{\rm{deb}} \sqrt{\frac{\sigma_{PI_{\rm{deb}}}^2}{{PI_{\rm{deb}}^2}}+\frac{\sigma_{I}^2}{{I^2}}}\,.
    \end{align}

    \noindent Finally, we applied the following standard quality cuts: \\
    \[
      \quad \quad \quad \quad \quad \quad \quad \quad \quad \quad PF_{\rm{deb}} < 20\%\,, 
    \]
    \[
      \quad \quad \quad \mathrm{SNR}(I)\equiv\frac{I}{\sigma_I} \geq 9\,, \quad \mathrm{SNR}(PF_{\rm{deb}})\equiv\frac{PF_{\rm{deb}}}{\sigma_{PF_{\rm{deb}}}} \geq 3\,.
    \]
    
\begin{figure*}[t!]
        \centering
        \includegraphics[width=\textwidth]{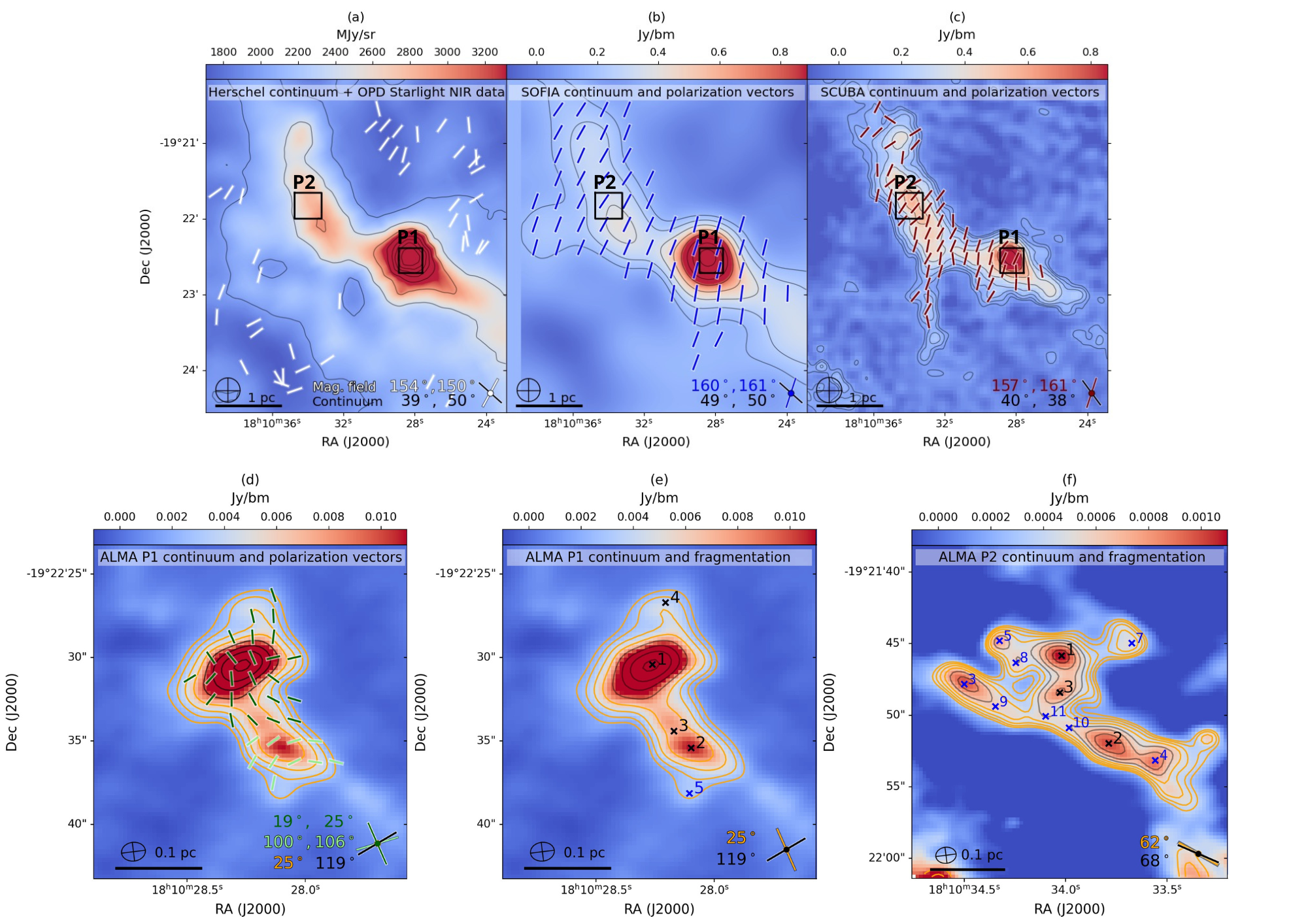}
        \caption{(a-d): Multi-scale continuum and polarimetric observations of G11 and P1. 
        (a) {\it Herschel} 250\,$\mu$m emission with near-IR starlight magnetic field vectors (white; OPD-2MASS); 
        (b) SOFIA 214\,$\mu$m emission with far-IR magnetic field vectors (blue). 
        (c) SCUBA 850\,$\mu$m emission with sub-mm magnetic field vectors (maroon; \citealt{2015ApJ...799...74P}). 
        (d) ALMA 1.3\,mm emission with mm magnetic field vectors (green inside and light green outside 1/3 of the primary beam). 
        Continuum contours trace axial median orientations of $\sim$50$^\circ$ (\textit{Herschel}, SOFIA), $\sim$38$^\circ$ (SCUBA), $\sim$25$^\circ$ (ALMA P1 envelope), $\sim$119$^\circ$ (ALMA P1-core). 
        Magnetic field vectors show axial median orientations of $\sim$150$^\circ$, $\sim$161$^\circ$, $\sim$161$^\circ$, $\sim$106$^\circ$, and $\sim$25$^\circ$, respectively. 
        Mean and axial median angles are reported for both continuum (black) and plane-of-the-sky magnetic field (color-coded by dataset).  
        (e-f): Source extraction performed with \textit{Hyper-py} toward the P1 and P2 regions.
        Black crosses mark the major peaks identified at the $5\sigma$ level above the local r.m.s. of the map, while blue crosses indicate minor peaks detected at $3\sigma$ that do not survive the $5\sigma$ threshold.
        Vectors in the bottom-right indicate axial median orientations.
        The representative beam and the scale of 1\,pc (or 0.1\,pc) at 4.1\,kpc distance are in the bottom-left corner.}
        \label{fig:angle_sequence_allscales}
    \end{figure*}

    \noindent We then computed the average magnetic field position angle for blocks of 5 pixels by 5 pixels, with a single pixel (0.25$^{\prime\prime}$) being $\sim$\,1/5 of the synthesized beam ($1.27^{\prime\prime}$).
    We did so by separately averaging over the Stokes $Q$ and $U$ maps, and then deriving the polarization angle map.
    All vectors that fulfill the quality cuts are displayed in Figure~\ref{fig:angle_sequence_allscales}\,(d), with a color code to indicate vectors that fall within the 1/3 of the primary beam (in green), or outside (in light green).

    \subsection{Multi-scale continuum characterization}\label{sec:Multi-scale structure identification and characterization}
    We identified structures across the spatial scales probed by our datasets using two complementary approaches, designed to capture both extended emission morphology and sub-pc fragmentation.
    On scales from $\sim$10\,pc down to $\sim$1\,pc, continuum emission in the \textit{Herschel}, SOFIA, and SCUBA maps was characterized through a set of progressively brighter contours. 
    For each map, we adopted eight logarithmically spaced levels, covering the range [0.2–0.8]\,$\times I_{\mathrm{peak}}$ for {\it Herschel} data and [0.05–0.8]\,$\times I_{\mathrm{peak}}$ for SOFIA and SCUBA data, reflecting the different brightness distribution in these maps. 
    To mitigate the impact of small-scale irregularities, the contour profiles for our analysis were derived by smoothing our maps with a Gaussian kernel of $\sigma$\,=\,2 pixels.

    We estimated the orientation of multi-scale features in G11 by performing a principal component analysis (PCA) on the 2D coordinates of the contour points. 
    Using PCA, we measured the dominant orientation (i.e., the position angle) of each structure on the sky, east of north, as well as its elongation.
    The dominant orientation was obtained using circular statistics to handle the 180$^\circ$ ambiguity and using a weighting scheme based on weights corresponding to the normalized flux of the i-th contour, i.e., its flux divided by the sum of the fluxes across all contours (see Appendix~\ref{sect:PCA_proof_of_concept}). 
    A demonstration of the PCA application to our maps is provided in Appendix \ref{sect:PCA_proof_of_concept}.

    On pc scales, the compact clumps P1 and P2, previously identified in the literature (e.g., \citealt{2003ApJ...588L..37J}, \citealt{2010A&A...518L..95H}), were analyzed using the same contour-based approach described before. 
    We adopted contour ranges of [0.05–0.8]\,$\times I_{\mathrm{peak}}$ for P1 and [0.2–0.8]\,$\times I_{\mathrm{peak}}$ for P2, respectively.
    To further investigate sub-pc fragmentation within these clumps, we employed the \textit{Hyper-py} software package (\citealt{2025arXiv250922453T}; see Section~\ref{sec:Hyper-py photometry}), which is optimized for the detection and characterization of compact structures (\citealt{2015A&A...574A.119T}). 
    Together, these methods provided a consistent view of the hierarchical structure of G11, from the global cloud down to the smallest resolved fragments (see Figures~\ref{fig:angle_sequence_allscales} and \ref{fig:source_hierarchy}).
    
\section{Multi-wavelength and multi-scale continuum}\label{sec:Multi-wavelength and multi-scale continuum}
    \noindent In this section we present results from the analysis of the continuum emission in \textit{Herschel}, SOFIA, SCUBA, and ALMA maps, which establish the continuum framework later referenced in the presentation of the magnetic field results (see Section \ref{sec:Multi-wavelength and multi-scale polarization data}).
    The comparison between datasets allows us to trace the global filamentary structure, quantify the fragmentation into clumps and cores, and compare orientations across the covered spatial scales.

    \subsection{Continuum morphology on $\sim$\,0.1-10\,pc scales}
    The G11 cloud exhibits a coherent filamentary morphology from $\sim$\,10\,pc down to a few parsecs. 
    Over this range, the lower-intensity contours consistently trace the large-scale filament elongated structure. 
    Only at scales of $\sim$\,1\,pc, the morphology transitions toward more compact, clump-like features, as illustrated in Figure~\ref{fig:angle_sequence_allscales}.  
    
    Two prominent peaks, P1 and P2, emerge as previously observed with SCUBA (\citealt{2003ApJ...588L..37J}) and {\it Herschel} (\citealt{2010A&A...518L..95H}).
    While the position of P1 remains broadly consistent across wavelengths, P2 shows a systematic shift with wavelength: its emission peak extends northward at longer wavelengths, as seen in the SCUBA maps. 
    This displacement likely reflects the increased sensitivity of longer-wavelength emission to the bulk column density of the colder dust, possibly tracing denser material on small scales with respect to shorter wavelengths.
    For our high-resolution ALMA observations, we targeted the peak location highlighted in the 850\,$\mu$m SCUBA map in Figure~\ref{fig:angle_sequence_allscales}\,(c). 

\begin{figure}[t]
        \centering
        \includegraphics[width=\linewidth]{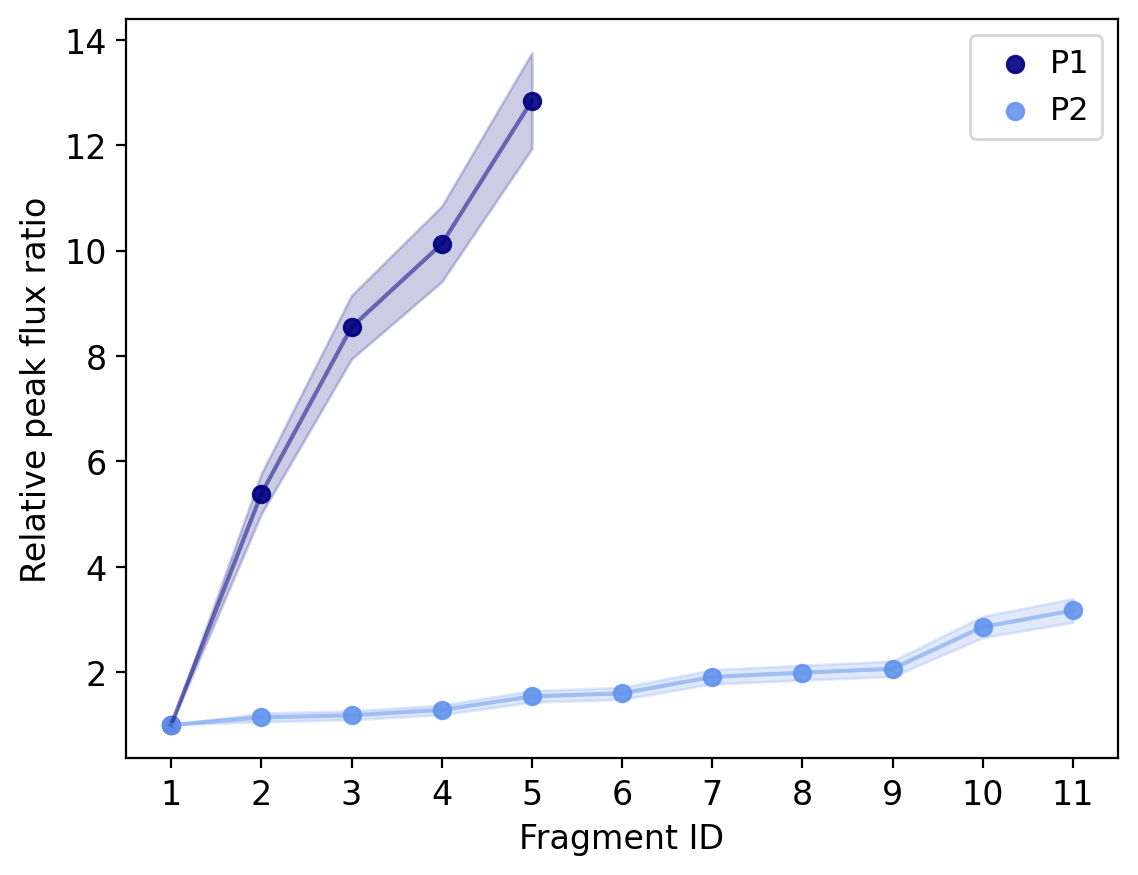}
        \caption{Ratio between the brightest peak in each ALMA map and the peak fluxes of the individual fragments P1-1 to P1-5 (in blue) and P2-1 to P2-11 (in light blue). 
        The shaded areas represent the uncertainties on the ratios obtained assuming a 5\% error on the estimate of peak flux and propagating the uncertainties.
        }
    \label{fig:source_hierarchy}
    \end{figure}

    Applying the strategy described in Section \ref{sec:Multi-scale structure identification and characterization} and Appendix \ref{sect:PCA_proof_of_concept}, we derived the orientation and the aspect ratio for the different contour levels.
    The smallest {\it Herschel} contour enclosing both P1 and P2 has an aspect ratio of 3.1, indicating a highly elongated feature. 
    From SOFIA and SCUBA data we obtain aspect ratios of 3, in agreement with evidence from {\it Herschel} data. 
    At higher resolution, ALMA resolves P1 and P2 into distinct structures with markedly different fragmentation properties (see Section~\ref{sec:Fragmentation on sub-pc scales revealed with Hyper-py} and Figure~\ref{fig:source_hierarchy}). 
    P1 is dominated by a main peak (hereafter, P1-core), which is known to be hosting a high-mass protostar (\citealt{1998ApJ...508..721C}, \citeyear{2000ApJ...543L.157C}, \citealt{2003ApJ...588L..37J}, \citealt{2006A&A...447..929P}, \citealt{2010A&A...518L..95H}, \citealt{2013A&A...557A.120K}, \citealt{2014ApJ...796..130R}, \citealt{2015ApJ...799...74P}, \citealt{2023MNRAS.525..107C}, \citealt{2024MNRAS.527.5895D}), and by a secondary structure (hereafter, P1-south) that appears to merge into P1 from the southwest direction. 
    The smallest contour enclosing both P1-core and P1-south has an aspect ratio of 1.6, while the core alone is slightly less elongated, exhibiting an aspect ratio 1.4.
    In contrast, P2 exhibits a more complex morphology, consisting of multiple elongated substructures embedded within a common, highly elongated envelope with 2.5 aspect ratio.

    \begin{figure*}[t!]
        \centering
        \includegraphics[width=\linewidth]{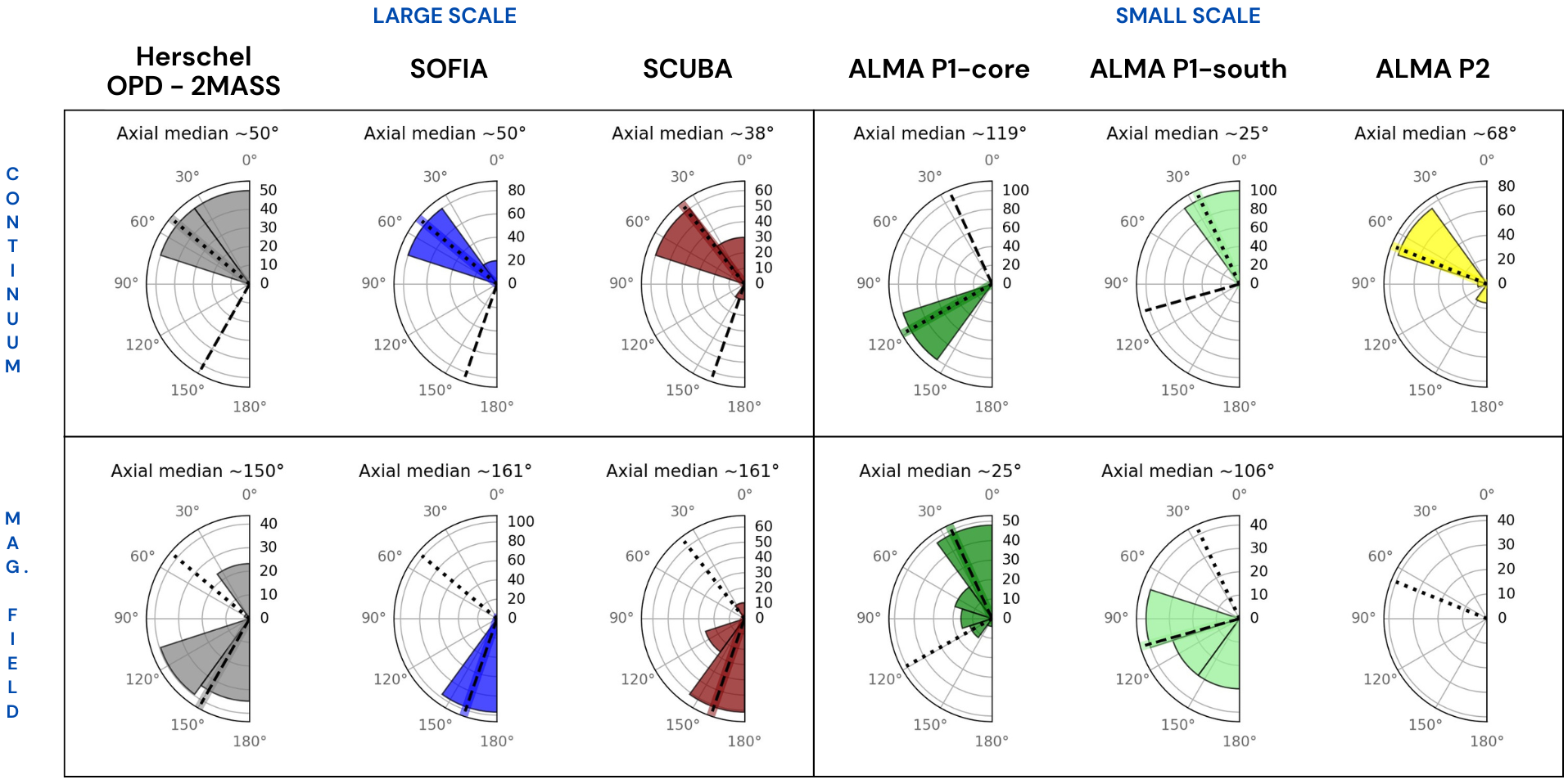}
        \caption{Polar histograms of continuum orientations derived using PCA (top) and magnetic field vectors orientation (bottom). The counts axis provides the percentage of the dataset relative to each bin. 
        Colored dotted (dashed) lines represent the axial median angles of each dataset, weighted by contour level (flux).
        Black dashed (dotted) lines represent the weighted  magnetic field angles (continuum) axial median orientation of each dataset.}
        \label{fig:angle_distr_all}
    \end{figure*}

    \subsection{Fragmentation on sub-pc scales revealed with Hyper-py}\label{sec:Fragmentation on sub-pc scales revealed with Hyper-py}
    We report in Figure~\ref{fig:angle_sequence_allscales}\,(e-f) and Table~\ref{tab:hyperpy} the results of the source identification and photometry performed with \textit{Hyper-py} (see also Appendix~\ref{sec:Hyper-py photometry}).
    Toward the P1 region, the source extraction reveals $4$ major peaks (which we label P1-1 through P1-4) at 5$\sigma$ above the local r.m.s. and a minor peak (P1-5) at 3$\sigma$.
    The identified fragments appear to correspond to both $\sim$\,$5000$\,AU compact structures and to more diffuse material that might be hosting fainter compact sources on smaller scales.
    P1-1 and P1-(2-3) are the main peaks corresponding to the P1-core and P1-south structures identified through the PCA approach. 
    These fragments were already detected by lower-resolution SMA observations at 880\,$\mu$m and 1.3\,mm (\citealt{2014MNRAS.439.3275W}), while the fainter P1-4 and 5 were not previously identified.
    The P1-4 feature appears to emanate from or connect to the main peak, suggesting complex dynamical interactions or potential accretion flows toward the P1-core.
    The presence of such a structure is in agreement with the classification of P1 as an hub-filament-system at its onset (\citealt{2025A&A...694L..18B}).
    The source extraction toward the P2 region reveals different fragmentation properties with respect to P1: no dominant condensation is found.
    While only $3$ major peaks (which we label P2-1 through P2-3) are identified at 5$\sigma$ above the local r.m.s., a population of $8$ minor peaks (which we label P2-4 through P2-11) are identified above 3$\sigma$.

    From a photometric perspective, the P1-1 fragment clearly stands out from the rest of the fragment population, with a peak flux of 37.5\,mJy/bm, compared to the 1.2\,mJy/bm peak of P2-1. 
    This contrast is further illustrated in Figure~\ref{fig:source_hierarchy}, where we show the ratio between the peak flux of the brightest fragment and that of each individual fragment within the same ALMA map, i.e., for P1-1 to P1-5 and P2-1 to P2-11. 
    In the determination of peak fluxes, we consider a 5\% error to account for uncertainties associated with fitting individual sources in the presence of noise, possible extended emission in the local background, and, where applicable, nearby sources that are simultaneously fitted and deblended.
    Taking this uncertainty into account, P1-1 exhibits a peak flux that is $\sim$\,5 to 13 times higher than that of the other fragments in the same region.
    In contrast, P2 hosts a larger number of fragments ($6$ more than P1) which exhibit comparable brightness: the brightest one (P2-1) has a peak flux only up to $\sim$\,3 times higher than that of the other fragments.
    Moreover, all peaks in P2 are $\sim$\,1 order of magnitude less bright with respect to P1-1.
    For comparison, the lowest contour level identified for P1 corresponds to $\sim$\,1.5\,mJy/bm, while the peak of the P2 map corresponds to $\sim$\,1.1\,mJy/bm.

    \subsection{Structure position angles}
    The orientation of the continuum emission in the \textit{Herschel}, SOFIA, and SCUBA maps is characterized by means of the PCA analysis described in Section~\ref{sec:Multi-scale structure identification and characterization} and Appendix~\ref{sect:PCA_proof_of_concept}, using eight logarithmically spaced contour levels for each map. 
    The resulting distributions of orientations are shown in Figure~\ref{fig:angle_distr_all} (top row) as polar histograms. 
    These histograms provide the amount of measurements falling within each angular bin through the radial extension of the bin (the vertical radial axis shows the relative percentage), while the angular coordinates provide the orientation east of north, consistently with the reference frame adopted in Figure~\ref{fig:angle_sequence_allscales}. 
    For each dataset, the contour-level-weighted axial median is indicated by the colored dashed line in each. 
    For comparison, the black dotted line marks the flux-weighted axial median orientation derived from the magnetic field angle distributions shown in the bottom row of Figure~\ref{fig:angle_distr_all}, which are in turn discussed in Section~\ref{sec:Multi-wavelength and multi-scale polarization data}.
    
    Continuum emission from \textit{Herschel}, SOFIA, and SCUBA maps exhibits axial mean (median) orientation of 39$^\circ$ (50$^\circ$), 49$^\circ$ (50$^\circ$), and 40$^\circ$ (38$^\circ$) in the NE direction, respectively. 
    As also emerging from Figure~\ref{fig:angle_sequence_allscales}, the angle distributions are broadly consistent across the envelope and the spine of G11, indicating a coherent orientation across $\sim$\,10\,pc scales down to $\sim$\,1\,pc.
    Overall, the large-scale datasets exhibit axial mean (median) continuum orientations of 40$^\circ$ (49$^\circ$), and a standard deviation of 23$^\circ$.
    
    At higher resolution, ALMA observations reveal a more complex behavior. 
    Toward P1, the envelope enclosing both the main peak and the P1-south extension shows a median orientation of 25$^\circ$, while the contours enclosing the central peak alone are almost perpendicular, with a median orientation of 119$^\circ$. 
    In contrast, P2 orientations of common envelope and individual substructures show larger agreement:
    the envelope enclosing all substructures exhibits a median orientation of 62$^\circ$ and the substructures themselves exhibit a median orientation of 68$^\circ$.
    
    While P2 presents an overall alignment which is consistent with the large-scale cloud orientation, P1 exhibits a peculiar re-orientation at core scales, with the main P1-core peak misaligned with respect to both its immediate envelope and the cloud global orientation.
    The different trends emerge in Figure~\ref{fig:angle_distr_all} (top row), where data from large scale, ALMA P1-envelope (including P1-south), and ALMA P2 occupy the first quadrant of the polar histograms, while P1-core occupies the second quadrant.
    Results from the continuum orientation analysis, including the dispersion computed across individual datasets, are reported in Table~\ref{tab:Continuum orientation}, for both contour-weighted and non-weighted statistics.

\section{Multi-wavelength and multi-scale polarization data}\label{sec:Multi-wavelength and multi-scale polarization data}

    Having displayed the global structure of G11, we now examine how the magnetic field morphology is organized toward the cloud and its envelope.
    In Figure~\ref{fig:angle_distr_all} (bottom row) we display the distribution of magnetic field orientation across our datasets, with the relative flux-weighted axial median shown as a dashed colored line.
    As in the top row of Figure~\ref{fig:angle_distr_all}, the radial extent of each bin is proportional to the percentage of measurements it contains, providing a visual representation of the relative contribution of each orientation range. 
    For comparison, the axial median of the continuum emission is shown as a black dotted line.

    \begin{figure*}[t!]
        \centering
        \includegraphics[width=\linewidth]{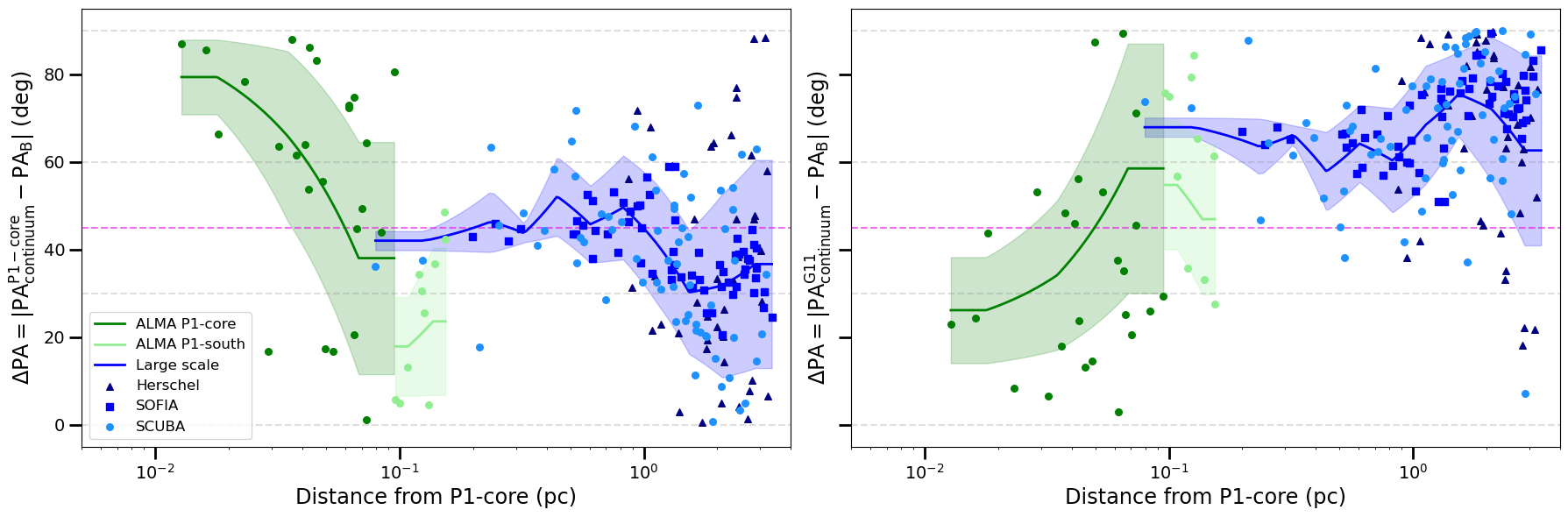}
        \caption{Relative orientation between magnetic field and continuum orientation. The reference continuum orientation is the P1-core 119$^\circ$ east-of-north orientation in the first panel and the large-scale continuum 49$^\circ$ east-of-north orientation in the second panel. Dark (light) green data points correspond to the ALMA P1-core (-south) dataset, while blue data points correspond to the large-scale measurements, i.e., near-IR OPD-2MASS, SOFIA, and SCUBA datasets together (color- and marker-coded to be distinguished).
        The shaded areas represent the uncertainties derived as standard deviation of the relative distributions.
        Dashed lines correspond to 0$^\circ$, 30$^\circ$, 45$^\circ$, 60$^\circ$, and 90$^\circ$.}
        \label{fig:DeltaTheta}
    \end{figure*}

    \subsection{Magnetic field topology on $\sim$\,0.1-10\,pc scales}
    On the G11 cloud scale, OPD-2MASS, SOFIA, and SCUBA observations exhibit flux-weighted axial mean (median) field orientations of 154$^\circ$ (150$^\circ$), 160$^\circ$ (161$^\circ$), and 157$^\circ$ (161$^\circ$) east of north, respectively. 
    As observed for the continuum position angles, these values are broadly consistent across both the cloud envelope and spine, indicating an ordered large-scale magnetic field.
    Specifically, the polarization angle distributions are characterized by a lower dispersion along the spine, with an axial standard deviation of 9$^\circ$ and 19$^\circ$ for SOFIA and SCUBA, respectively.
    A larger dispersion is instead observed toward the cloud envelope, with a standard deviation of 29$^\circ$ derived from the near-IR data.
    Overall, the large-scale datasets exhibit axial mean (median) magnetic field orientations of 157$^\circ$ (159$^\circ$), and a standard deviation of 20$^\circ$.
    Across the SOFIA and SCUBA large-scale data, the polarization fraction goes from few percent toward the dense spine, up to $\sim$\,10\% toward the envelope.
    The maps of polarization fraction are displayed in Appendix \ref{sec:Pfrac_check} together with a version of Figures~\ref{fig:angle_sequence_allscales}\,(b) and~(c) with magnetic field vectors scaled according to the corresponding polarization fraction. 

    At sub-pc scales, ALMA only detects polarized signal toward P1. 
    The core-scale field exhibits a distinct re-orientation with respect to the large-scale field (see Figures~\ref{fig:angle_distr_all} and~\ref{fig:DeltaTheta}). 
    It appears to be organized, although in a nontrivial way.
    Vectors which are closer to the peak are organized perpendicular to it. 
    Then, a sort of transition layer connects the vectors toward the P1-core location with the bow-shaped ones toward P1-south, bridging the relative bending.
    Toward the main peak the plane-of-the-sky magnetic field shows a mean (median) orientation of 19$^\circ$ (25$^\circ$), while toward the fainter filamentary extension the magnetic field is oriented at 100$^\circ$ (106$^\circ$). 
    The debiased polarization fraction across P1-core ranges from 0.1\% to $\sim$\,$4\%$.
    Up to $\sim$\,$10\%$ polarization is detected toward P1-south.
    The debiased polarization fraction map is displayed in Appendix~\ref{sec:Pfrac_check}.
    
    \subsection{Non-detection at P2 \label{sec:multi_p2_nondet}}
    As aforementioned, the bulk of the continuum emission from P2 is roughly an order of magnitude fainter than that of P1.
    Assuming a polarization fraction comparable to that observed across P1 with SCUBA (up to $\sim$\,2\%) or ALMA (up to $\sim$\,4\% toward P1-core), or even adopting the higher polarization fraction suggested by SOFIA observations (up to $\leq$\,5\%), the expected polarized intensity would likely remain below the detection limit at our current sensitivity (see Appendix~\ref{sec:Pfrac_check} for details on the retrieved polarization fraction). 
    Taking into account a mean P2 brightness of $\sim$\,0.4\,mJy/bm and assuming $\sim$\,5\% as the polarization fraction, we obtain a polarized emission of $\sim$\,0.02\,mJy/bm, which lies at the level of the noise of the map.
    The lack of detectable polarized emission in P2 is therefore consistent with its lower surface brightness and does not necessarily require a different magnetic field strength to be explained. 

    \subsection{Relative orientation analysis}\label{sec:Relative orientation analysis}
    Since the continuum emission directly traces the dense structures associated with star formation, its orientation provides a natural reference against which magnetic field orientations across different spatial scales can be compared. 
    In particular, we seek to determine whether the magnetic field maintains a consistent orientation relative to the dense gas morphology, or whether a progressive re-orientation occurs from cloud to core scales as the dominant density structure changes.

    Identifying $\mathrm{PA}_{\rm continuum}$ as the position angle of a given cloud feature and \(\mathrm{PA}_{B}\) as the magnetic field position angle,
    we define their relative orientation angle as: 
    \begin{align}
    \Delta {\rm PA} = \bigl|\,\mathrm{PA}_{\rm continuum} - \mathrm{PA}_{B}\bigr|\,.
    \end{align}
    This quantity is defined in the [0, 90]$^\circ$ range, with 0$^\circ$ corresponding to the alignment between magnetic field and the reference continuum feature, whereas a difference of 90$^\circ$ corresponds to a perpendicular relative orientation.
    In Figure~\ref{fig:DeltaTheta}, we plot \(\Delta {\rm PA}\) as a function of distance from the P1-core position, which can be used as a proxy for the probed spatial scales. 
    In particular, we focus on three populations of data points corresponding to ALMA P1-core and P1-south datasets (in dark and light green, respectively), and to the large-scale measurements, i.e., near-IR, SOFIA, and SCUBA datasets together (in shades of blue).
    
    To quantify the radial evolution of the relative orientation, the measurements were grouped according to their projected distance from the P1-core using logarithmically spaced radial bins. 
    We initially adopted 12 bins for the combined large-scale sample (174 measurements), 3 bins for the P1-core sample (25 measurements), and 2 bins for the P1-south sample (10 measurements). 
    A minimum of three measurements was required in each bin, providing a compromise between resolving the radial variation and retaining a minimum number of measurements per bin.
    Whenever this criterion was not met, the corresponding bin was merged with the following bin. 
    Eventually, this approach reduced to 10 bins the large-scale sample, while the initially adopted number of bins was unchanged for the two ALMA samples.
    Within each bin, we calculated the weighted mean relative orientation angle (solid lines) and the corresponding standard deviation (shaded area), using the same measurement weights adopted for the individual magnetic field orientations.
    
    Using the 119$^\circ$ east-of-north orientation of the P1-core and the 49$^\circ$ east-of-north orientation of the G11 cloud (both derived with the PCA method as discussed in Section~\ref{sec:Multi-wavelength and multi-scale continuum} and in Appendix \ref{sect:PCA_proof_of_concept}) as reference continuum orientation in the two panels allows us to investigate whether the magnetic field maintains a similar orientation relative to the dominant continuum structure as the spatial scale changes. 
    We identify three distinct orientation regimes associated to the magnetic fields across P1-core, P1-south, and the large-scale magnetic field.
    Overall, a broad scatter is associated to the small-scale measurements, up to $\sim$\,30$^\circ$ of standard deviation toward P1-core, while a smaller dispersion of the large-scale datasets (mean of $\sim$\,15$^\circ$ of standard deviation) reflects the broadly consistent nature of the near-IR, SOFIA, and SCUBA data.
    
    The left panel of Figure~\ref{fig:DeltaTheta} reveals that at scales \(\lesssim0.05\)\,pc, most of the points are in the [60, 90]$^\circ$ $\Delta {\rm PA}$ range, i.e., the magnetic field is predominantly perpendicular to the P1-core structure.
    Between 0.05 and 0.1\,pc, a bridge between the P1-core orientation and the large-scale orientation is in place.
    Between 0.1 and 0.2\,pc, the vectors across P1-south exhibit an approximate alignment with the P1-core structure, with a mean $\Delta {\rm PA}$\,$\sim$\,$23^\circ$.
    The large-scale magnetic field instead has a mean $\Delta {\rm PA}$\,$\sim$\,$\,42^\circ$, meaning no preferential parallel or perpendicular orientation with respect to the P1-core orientation.
    Specifically, in the 0.1\,-\,1\,pc range, $\Delta {\rm PA}$\,$\sim$\,$\,45^\circ$.
    The right panel reveals that at scales \(\lesssim0.2\)\,pc, there is no consistent preferred magnetic field orientation with respect to the overall orientation of G11.
    At scales \(\gtrsim0.2\)\,pc, $\Delta {\rm PA}$\,$\sim$\,$66^\circ$ for the large-scale dataset.
    As also observed in Figure~\ref{fig:angle_sequence_allscales}, at large scales, the plane-of-the-sky magnetic field is oriented roughly perpendicular to the filament, both toward the cloud spine (as traced by SOFIA and SCUBA data) and toward the cloud envelope (as traced by the near-IR polarimetry).
    Overall, despite local variations in orientation, the magnetic field tends to remain approximately perpendicular to the dominant continuum structures at the spatial scale being probed. This behavior is observed both on cloud scales and toward the compact structures resolved by ALMA, suggesting that magnetic fields continue to influence the morphology of dense gas over a broad range of scales.
    
    Exploring the \(\Delta {\rm PA}\) behavior as a function of column density (with column density obtained from \citealt{2020MNRAS.492.5420S}) with respect to the orientation of the G11 cloud, we find that $\Delta {\rm PA}$\,$\sim$\,$68^\circ$ consistently across the range $\sim$\,(1\,--\,5.8)\,$\times$\,$ 10^{22}$\,cm$^{-2}$. 
    At higher column densities ($\gtrsim$\,5.8\,$\times$\,$ 10^{22}$\,cm$^{-2}$), 
    the vectors across P1-core and south regions correspond to a broad distribution of polarization angles that prevents the identification of a single representative orientation.
    While the $\Delta {\rm PA}$–column density is a commonly used metrics, in our case the limited range of column density relative to the ALMA measurements prevents it from providing a clear view of how the distribution of magnetic field orientations evolves across spatial scales.

\section{Comparison with synthetic observations of clump collapse: the Rosetta Stone approach}\label{sec:Comparison with synthetic observations of clump collapse}
    Although the observational analysis reveals clear differences between P1 and P2 in both fragmentation and polarization properties, the observations alone cannot uniquely determine whether these differences arise primarily from magnetic support. To investigate these possibilities in the context of clump-collapse models, we perform a direct comparison between the discussed ALMA observations and synthetic ALMA observations derived from RMHD simulations.
    To this end, we use the models developed within the framework of the Rosetta Stone project (\citealt{2025A&A...701A.217L}, \citealt{2025A&A...701A.218T}, \citealt{2025A&A...701A.219N}), specifically designed to provide synthetic maps tailored on reference observations, allowing a direct and quantitative comparison with the observational datasets.
    These models, computed using the adaptive mesh refinement finite-volume code RAMSES (\citealt{2002A&A...385..337T}, \citealt{2006A&A...457..371F}), include radiative feedback from stars which are represented as sink particles (\citealt{2014MNRAS.445.4015B}).
    These are created self-consistently above a volume threshold of $n_{thre}$\,=\,$10^9$\,cm$^{-3}$ (\citealt{2025A&A...701A.217L}).

    In the \cite{2025A&A...701A.217L}, \cite{2025A&A...701A.218T}, and \cite{2025A&A...701A.219N} series, a collection of 24 RMHD simulations of massive clump collapse with different initial conditions for clumps and environments was developed to be compared with ALMA Band 6 observations.
    Within this library, we identified three models for which clump shape and fragmentation properties resemble those of the G11 clumps.
    Specifically, for the comparison with P1 and P2, we considered three pc-box 1000\,M$_\odot$ clump-collapse models initialized with Seed 1, Mach number $\mathcal{M}=7$ and normalized mass-to-magnetic flux ratios $\mu=$\,100, 10, and 3, corresponding to increasing magnetic field strength.
    The magnetic field is initialized along the $z$ axis and is vertically oriented with respect to the projection selected for our analysis.
    This allows us to observe the main component projected on the plane of the sky and match our G11 observations.
    The choice of the $1000$\,M$_\odot$ clump model is motivated by the mass reservoir estimate that can be obtained from the column density map by \cite{2020MNRAS.492.5420S}.
    Within a radius of $0.5$\,pc, both P1 and P2 are indeed associated with a reservoir of $\sim900$\,M$_\odot$, comparable to the clump mass adopted in our simulations.
    
    For each clump model, we present in this work two evolutionary stages (the relative $L/M$ were computed in \citealt{2025A&A...701A.218T}), an early phase ($L/M$\,$\leq$\,$1$\,L$_\odot$/M$_\odot$) and a later phase, for a total of 6 synthetic maps. 
    The later stage is selected such that $L/M$\,$>$\,$10$\,L$_\odot$/M$_\odot$ in the quasi-hydro model ($\mu=$\,100), while $L/M \sim  5$\,L$_\odot$/M$_\odot$ for the magnetized models. 
    The different choice for the later stage reflects the longer time required for the quasi-hydro model to develop structures with a compactness comparable to that of the $\mu$\,=\,$3$ and 10 cases.
    
    Synthetic images matching the ALMA Band 6 recovered emission were produced and are described in detail below.
    For this work we used the POLARIS software (\citealt{2018ascl.soft07001R}) to retrieve both the continuum and the polarized dust emission, relying on the dust temperature calculated in the RAMSES simulations. 
    The dust model chosen was the 62.5\% silicate and 37.5\% graphite mix of \citet{2001ApJ...548..296W}, matching the canonical ISM, with the ratio of dust mass to gas mass of 1\%, as assumed in the RAMSES simulations. 
    The minimum grain size ($a$) is 5\,nm, and the maximum grain size 250\,nm, with the size distribution following a power-law of $N_{dust}(a) \propto a^{-3.5}$ \citep{1977ApJ...217..425M}. We performed ray-tracing in the wavelength of 1.3\,mm, assuming a perfect grain alignment for the silicate grains and no alignment for the graphite grains. 
    The silicate grains were oblate with a ratio of 2:1. 
    The ray-traced maps are done along each of the three cardinal axes of the MHD simulation, using the highest level of resolution in the model, 38\,au. 
    An outer layer of the simulated cube is excluded to avoid initial-condition artifacts in the early-stage polarization maps and ensure consistent ray-tracing throughout the evolution.
    The inner $\sim$\,0.75\,pc cubed covers all the star formation sites in the clump.
    
\begin{figure}[t]
        \centering
        \includegraphics[width=\linewidth]{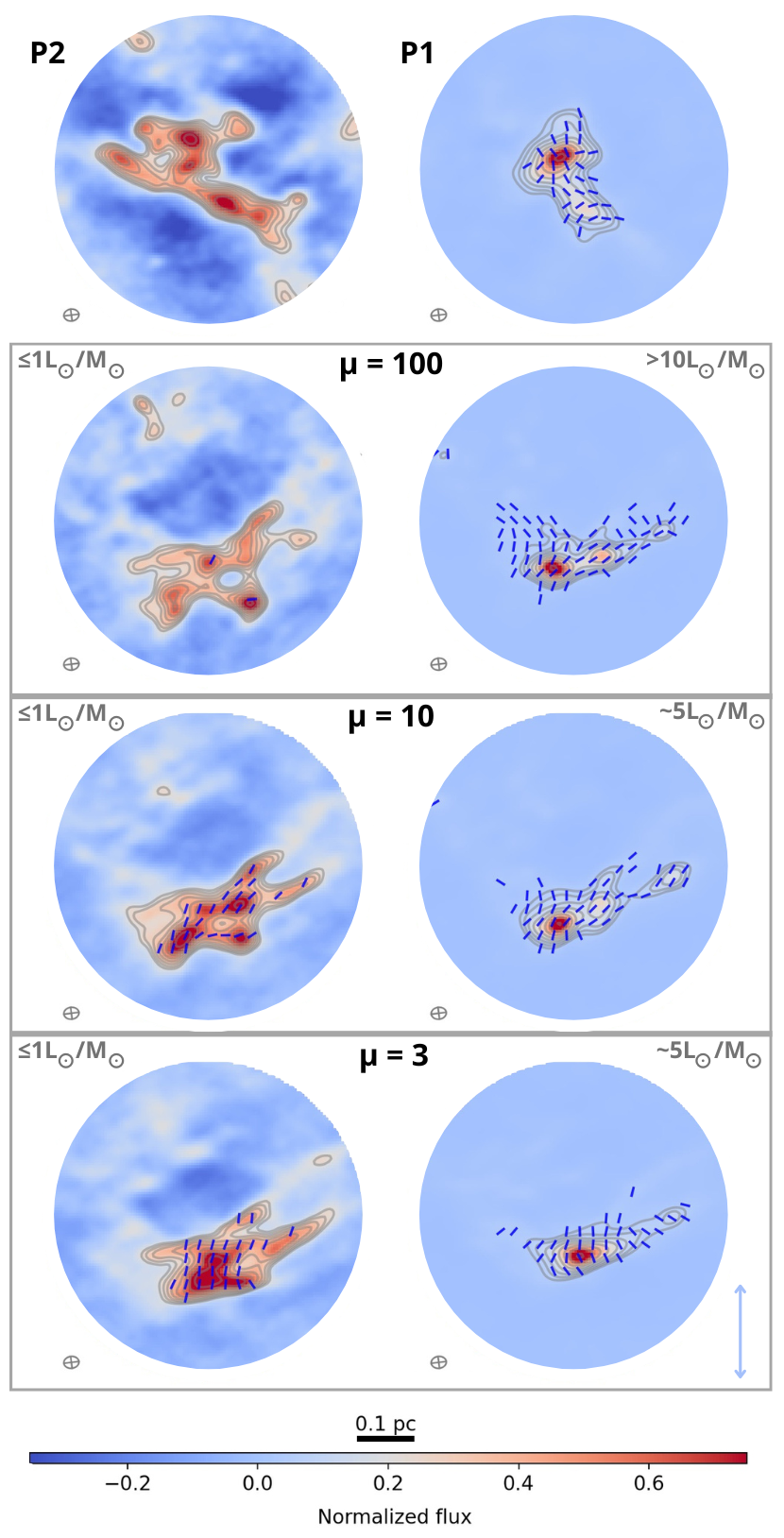}
        \caption{Comparison of real data (top panels) and synthetic observations of continuum and polarized dust emission. 
        The synthetic images are optimized to reproduce the ALMA observations presented in this work
        and reproduce the case of a 1000\,M$_\odot$ clump collapse initialized with $\mathcal{M}=7$ and $\mu=$\,100,\,10, and 3 (increasing magnetic field strength). 
        For each model we display two distinct evolutionary steps.
        The large-scale magnetic field orientation is displayed on the bottom-right corner.
        The representative scale of 0.1\,pc and the synthetic beam are provided for reference.}
        \label{fig:synth_obs}
    \end{figure}

    The ray-tracing was then followed by a tailored CASA (\citealt{2022PASP..134k4501C}) post-processing, using the \texttt{simobserve} and the \texttt{tclean} tasks to match the observing strategy, antenna configuration, integration time, weather conditions, and cleaning parameters of ALMA project \textit{2016.1.00985.S} described in Section \ref{sec:ALMA mm data}.
    Specifically, we followed the strategy described by \cite{2025A&A...701A.219N}.
    To our knowledge, this paper presents the first synthetic ALMA observations of polarized dust emission (under perfect grain alignment prescription) that include noise from both atmospheric and instrumental effects.
    The synthetic continuum dust emission maps, normalized to their relative peak flux, are displayed in Figure~\ref{fig:synth_obs}, alongside P1 and P2 maps.
    In the synthetic observations we achieved a sensitivity comparable to the reference observations and the same polarization quality cuts applied to the observations were also applied to the synthetic Stokes parameters, obtaining the magnetic field vectors represented by the blue vectors.

    \subsection{Fragmentation and continuum morphology}\label{sec:Fragmentation and continuum morphology}

    To characterize fragmentation and continuum morphology, we performed the PCA analysis on the synthetic maps following the same procedure adopted for the real observations. 
    The representative contours used in the PCA routine are drawn at [0.2–0.8]\,$\times$\,$I_{\mathrm{peak}}$ for the earlier evolutionary stages, and at [0.05–0.8]\,$\times$\,$I_{\mathrm{peak}}$ for the later stages and correspond to the solid gray lines in Figure~\ref{fig:synth_obs}.
    The dominant continuum orientations are derived by weighting the orientation of each contour by its relative level and are found to be preferentially perpendicular to the initial clump-scale magnetic field (0$^\circ$), exhibiting an axial median orientation in the range [86-116]$^\circ$ (see Figure~\ref{fig:synth_obs_polar_hist}). 
    
    Overall, the synthetic observations show that both the evolutionary stage and the initial clump magnetization affect how the emission is distributed.
    In the earlier evolutionary stages, especially in the clumps where magnetic support is weaker ($\mu$\,=\,100), the emission is more extended and the outer contour levels enclose distinct substructures. 
    In contrast, in the later evolutionary stages, and in particular in magnetized models ($\mu$\,=\,10 and $3$), the emission becomes increasingly concentrated and exhibits a more compact morphology. 
    Indeed, with clump evolution and increasing magnetization, the initially spherical gas reservoir is more efficiently channeled toward a dense sheet perpendicular to the initial magnetic field.  
    When projected onto the plane of the sky, this three-dimensional structure appears as an almost horizontal, elongated feature in the synthetic maps, reducing the number of resolved structures.

\begin{figure}[t]
        \centering
        \includegraphics[width=\linewidth]{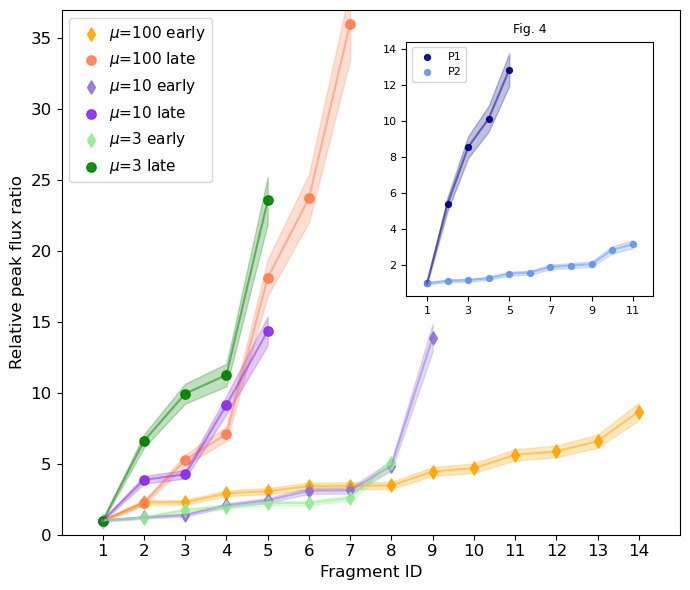}
        \caption{Ratio between the brightest peak and the peak fluxes of individual fragments in each map color-coded by clump magnetization and marker-coded by evolutionary stage. Peak flux values are obtained performing source identification above 3\,$\sigma$ and photometry onto the synthetic observations.
        In the inset plot, we display for comparison the trends for P1 and P2 from Figure~\ref{fig:source_hierarchy}.
        Shaded areas represent the uncertainties and are defined as in Figure~\ref{fig:source_hierarchy}.}
        \label{fig:SO_Hyper_flux_comparison}
    \end{figure}

    The results from the photometric analysis displayed in Figure~\ref{fig:SO_Hyper_flux_comparison} further support this evidence.
    Performing source identification and photometry on the synthetic maps, we find that in
    the early evolutionary stages, multiple peaks with comparable brightness are present, largely independent of the magnetization.
    In the more evolved models, the number of detected fragments goes from a mean of $\sim$\,10 to $\sim$\,6.
    This reduction results both from the physical merging of previously distinct fragments and from observational limits, where the separation between structures becomes smaller than the ALMA beam size.
    Moreover, a clear hierarchy among the identified fragments emerges: a dominant peak is followed by progressively fainter secondary peaks. 
    The contrast between the brightest and second-brightest peaks appears to depend on the clump magnetization: 
    in the strongly magnetized case ($\mu = 3$), the primary peak is about a factor of $\sim$\,7 brighter than the second. 
    This contrast decreases for $\mu$\,=\,10 (down to a factor of $\sim$\,5) and becomes the smallest for $\mu$\,=\,100, where the two peaks differ by only a factor of $\sim$\,2.
    We note that the different peak flux distribution between early and late evolutionary stages is robust against changes in the line of sight (i.e., considering three available orthogonal projections). 
    In contrast, the hierarchy in peak brightness associated with the clump magnetization is not consistently preserved across projections and is therefore regarded as tentative.
    We note that this result is obtained within the specific evolutionary sequence considered here, where the evolved $\mu$\,=\,100 model corresponds to a later evolutionary stage than the evolved $\mu$\,=\,3 and 10 models.
    In the main text, we adopted the projection that best reproduces the reference observations in terms of  clump-scale magnetic field orientation and continuum morphology. 
    For completeness, the results obtained from the two other projections are presented in Appendix~\ref{sec:Photometric analysis: the impact of the line of sight}.

    Our synthetic maps also allow us to quantify the impact of spatial filtering on the emission recovered by the interferometric observations. 
    By reproducing the ALMA main-array observing setup, the synthetic data are subject to the same filtering of extended emission as the real observations. 
    We recover $\sim40\%$ of the clump continuum flux in the early evolutionary stages, increasing to $\sim70\%$ in the more evolved clumps, consistently with the progressive concentration of the emission into more compact structures during the evolution. 
    The impact of spatial filtering is instead relatively smaller for the identified compact sources. 
    Already in the early stage we recover flux ranges, on average, from $\sim50\%$ in the quasi-hydrodynamical case to $\sim90\%$ in the magnetized models. 
    The larger flux losses in the young, weakly magnetized clumps are consistent with their more diffuse emission.

    \subsection{Polarization properties and magnetic field morphology}\label{sec:Polarization properties and magnetic field morphology}
    
    \noindent Our ability to detect polarized dust emission depends strongly on the level of magnetization, though not in a simple linear way. 
    In the early stage of the quasi-hydro model, almost no polarization survives the quality cuts, with only two vectors detected toward the brightest peaks. 
    This result is primarily driven by the combination of spatial filtering of the extended emission and the limited compactness of the fragments forming in this weakly magnetized clump, while the more disordered magnetic field morphology may contribute to, but in this case does not dominate, the reduced detectability.
    For models with higher initial magnetization instead, the polarized emission can be probed with a collection of retrieved polarization vectors.
    At the same time, the magnetic field morphology retains memory of the initial orientation more effectively in the more strongly magnetized cases, where the flow is more strongly influenced by the clump-scale magnetic field and is forced to follow the global field line direction.
    
    As material is being channeled along the large-scale field toward a dense sheet, the gas can also undergo a secondary longitudinal collapse within the developing structure (e.g., toward already formed fragments).
    As displayed in the schematic illustration in Figure~\ref{fig:mu10_20_annotated}, in the $\mu=100$ and $10$ models a large subset of magnetic field vectors deviates from the initial clump-scale field direction and appears to roughly align with the elongated inter-fragment filaments. 
    This behavior may reflect the response of the magnetic field to the converging gas flows, suggesting that, in hub-like forming systems, mass accumulation can proceed along multiple directions rather than only toward a preferred plane, as confirmed by the simulations (\citealt{2025A&A...701A.217L}). 
    Furthermore, when departing from the large-scale orientation, the magnetic field in the $\mu$\,$=$\,$10$ case appears to remain more organized than in the $\mu$\,$=$\,$100$ case, which instead shows a lower degree of coherence among field vectors.
    In contrast, the $\mu$\,$=$\,$3$ case shows little evidence of re-orientation.
    The magnetic field largely preserves its initial configuration, not in terms of a fixed absolute position angle, but by maintaining an approximately perpendicular alignment with respect to the local continuum morphology.
    This points to mass accretion predominantly occurring toward the dense sheet, rather than along it.
    
    Overall, our synthetic observations suggest that magnetic fields both shape and respond to the overall gas flows of the clump.
    Consistent with this picture, $\mu$ locally evolves during the clump collapse, with models initialized at higher $\mu$ systematically extending toward larger values. 
    In this work, we do not interpret or translate these values into absolute magnetic field strengths or attempt to reproduce the subcritical $\mu$ inferred for G11 (\citealt{2015ApJ...799...74P}, \citealt{2025ApJ...995..181S}).
    Such a comparison is beyond the scope of our isolated-box framework, which does not characterize the large-scale magnetic field structure that may anchor the clump continuously supplying magnetized inflow.
    This hypothesis will be tested in forthcoming simulations exploring clump evolution within 5\,pc-scale molecular clouds and larger-scale environments.
    
\section{Discussion}\label{sec:Discussion} 
    We now discuss our results and we compare them with the dedicated ALMA synthetic observations presented in Section \ref{sec:Comparison with synthetic observations of clump collapse} and with evidence from the literature. 
    
    \subsection{Interpretation of P1 and P2 properties \label{sec:disc_p1-p2}}
    To interpret the properties of P1 and P2 in the context of the ALMA-like synthetic observations, we focus on three diagnostics: fragmentation morphology, detectability of polarized emission, and distribution of magnetic field vectors. 
    These allow us to assess whether:
    i) the high level of substructure in P2 reflects a different evolutionary stage or formation pathway relative to P1;
    ii) the magnetic field re-orientation observed toward P1 can be explained by the initial magnetization of the clump;
    iii) the non-detection of polarization toward P2 is driven by physical conditions or by observational limitations.
    
    Considering first the continuum morphology, the fragmentation properties of P1 are consistent with the more evolved stages of the synthetic maps in Figure~\ref{fig:synth_obs}.
    Its spatial coincidence with the brightest YSO identified in G11, with $L=1346$\,L$_\odot$ (\citealt{2010A&A...518L..95H}), further supports this interpretation.
    The presence of a dominant peak and secondary sources arranged in a chain-like configuration (already observed by \citealt{2024ApJ...962..136W}) are more closely reproduced by the $\mu$\,=\,3 and 10 cases. 
    Having identified the evolutionary stage suggested by the continuum morphology, we next examine the magnetic field orientation to constrain the clump magnetization.
    The magnetic field morphology in P1 shows clear re-orientation relative to the large-scale field, which is inconsistent with the stiffness of the $\mu$\,=\,3 case. 
    The pattern better resembles the $\mu$\,=\,10 model where the field is coherent but shows local deviations with respect to the initial magnetic field direction, potentially tracing longitudinal flows toward the peaks. 
    This case provides a balanced scenario between field coherence and re-orientation. 
    However, while in the $\mu$\,=\,10 case vectors run parallel to inter-fragments structures, a pinched morphology is observed toward P1-south. 

    \begin{figure}
        \centering
        \includegraphics[width=0.95\linewidth]{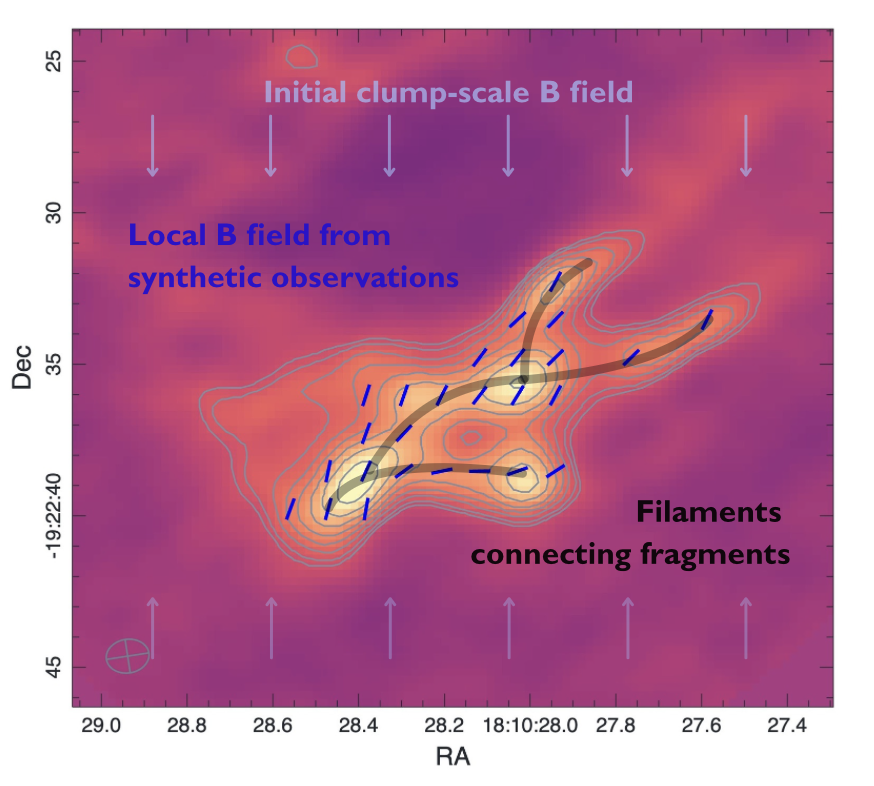}
        \caption{Synthetic observation of an intermediately magnetized ($\mu$\,=\,$10$) clump in the early stage of evolution.
        The magnetic field vectors (in blue) retrieved with the post-processing depart from the initial clump-scale magnetic field (in light blue) following the elongated structures (in black) connecting the fragments.
        The representative beam is provided for reference.}
        \label{fig:mu10_20_annotated}
    \end{figure}

    We now apply the same diagnostics to P2 to determine whether its properties can be explained within the same framework.
    We find that the properties of P2 are most consistent with an earlier evolutionary stage, likely $L/M<5$\,L$_\odot$/M$_\odot$, in agreement with previous {\it Herschel} studies which identified a low-luminosity YSO ($L=25$\,L$_\odot$ ) only in the proximity of P2.
    The early stage of the synthetic models, characterized by multiple fragments of comparable brightness, well match the morphology of P2.
    The evolutionary stage of P2 can be constrained not only by its morphology, but also by the absence of detected polarization vectors. 
    In the synthetic observations, the early stage of the low-magnetization case ($\mu$\,$=$\,$100$) produces very few vectors (in contrast to higher magnetization or later stages which have many) that survive the same sensitivity and quality cuts applied to our data.
    This implies that the lack of detected polarization in P2 can be explained by the synthetic models.
    Either the P2 case corresponds to a low-magnetization scenario, or to a magnetized scenario where the polarization is intrinsically present but falls below the detection threshold.  
    We emphasize that, since in our radiative transfer we assume perfect grain alignment, the predicted polarization (in the 0.2--20\% range and anti-correlated with the total intensity) should be considered as an upper limit, meaning that even an ordered (thus strong) field could remain undetected under less ideal alignment conditions.
    
    \subsubsection{Evolution or impact of the local environment?}
    Taken together, the synthetic observations support two (non mutually exclusive) plausible interpretations of P1 and P2 within the same filamentary structure. 
    According to evidence from the post-processing, in an evolutionary framework, P1 and P2 represent different stages along a common evolutionary sequence, with P1 being more evolved. 
    P1 is indeed more compact and exhibits coherent polarization, whereas P2 is more extended, faint, and lacks detectable polarization vectors. 
    The first has a dominant peak, the latter does not (yet).
    A single magnetization level, roughly in the range $\mu$\,$=$\,$3$–10, would be consistent with these differences.
    Under this interpretation, the non-detection of polarization toward P2 would be primarily driven by observational limitations, with potential local variations in the energy budget (e.g., same absolute magnetic field strength but stronger turbulence and/or external feedback) further limiting the detectability of polarized signal.

    Alternatively, the clumps may have formed under distinct local magnetized scenarios. 
    In this framework, P1 would have been more strongly magnetized at formation, closer to $\mu=3-10$, naturally producing stronger polarized emission with vectors preferentially perpendicular to continuum features and a more compact morphology. 
    Even under this interpretation, P1 and P2 would correspond to different evolutionary stages, but in this case, the non-detection of polarization toward P2 would be mainly driven by the clump physical conditions.     
    Large-scale estimates of the mass-to-flux ratio and Alfvénic Mach number toward G11 were produced by \cite{2023MNRAS.525..107C} using the near-IR data and by \cite{2023ApJ...953...66N} and \cite{2025ApJ...995..181S} using SOFIA/HAWC+ data.
    However, because of depolarization toward P1 and the low-resolution information, these data do not allow a conclusive distinction between the evolution and the impact of the local environment scenarios.
    
    \subsection{G11 and magnetically-regulated star formation \label{sec:Comparison with previous literature}}
    The multi-scale analysis of G11 reveal three key features that need to be reconciled within the framework of a single physical picture: (i) a large-scale magnetic field perpendicular to the spine that persists from the large scale envelope down to pc scales; (ii) a local re-orientation of the field at sub-pc scales toward P1, where the field becomes perpendicular to the core-scale continuum structure rather than to the cloud-scale filament, and (iii) contrasting fragmentation properties within P1 and P2, within the same magnetically threaded filament.
    We now discuss each of these in turn, drawing on both theoretical expectations and observational comparisons.

    \subsubsection{Perpendicular field--filament geometry and mass accretion}
    The most robust result from our multi-wavelength polarimetry is that the magnetic field in G11 is perpendicular to the filament spine across all the spatial scales probed by: near-IR starlight polarimetry of the cloud envelope, SOFIA far-IR dust emission, and SCUBA sub-mm dust emission. 
    The perpendicular field–spine geometry was previously established individually by \citet{2015ApJ...799...74P} using SCUBA polarimetry, by \citet{2023MNRAS.525..107C} using independent near-IR data, and by \citet{2023ApJ...953...66N} and \cite{2025ApJ...995..181S} using SOFIA/HAWC+. 
    \cite{2025ApJ...995..181S} also took in account projection effects, strengthening the robustness of the perpendicular alignment evidence.
    Our new OPD near-IR polarimetry confirms the envelope-scale result of \citet{2023MNRAS.525..107C} with an independent dataset. By combining all these tracers for the first time, we are able to establish that the perpendicular field-spine geometry persists continuously from the diffuse envelope down to pc-scales. 
    Previous SOFIA/HAWC+ polarimetry across the full extent of G11 by \citet{2023ApJ...953...66N} provided quantitative constraints on the field strength (100--600\,$\mu$G, strongest along the spine) and dynamical state (sub-Alfv\'enic, mostly magnetically sub-critical in the central region). 
    Together with the finding by \citet{2023MNRAS.525..107C} that the field dominates over turbulence at the cloud-scale, these results indicate that the magnetic field is dynamically significant throughout G11, providing support against radial collapse while allowing material to flow along field lines onto the filament. 
    
    This perpendicular alignment is a natural outcome of magnetically regulated cloud formation. 
    When the field is dynamically important, gas contracts preferentially along field lines, building elongated structures perpendicular to the mean field direction (e.g., \citealt{1976ApJ...206..753M, 1976ApJ...207..141M,2013A&A...556A.153H}). 
    It is also consistent with the density-dependent relative orientation seen in \textit{Planck} observations and numerical simulations, where dense filamentary structures are preferentially perpendicular to the field because their density gradients are oriented across the field lines (\citealt{2013ApJ...774..128S}, \citealt{2016A&A...586A.138P}).
    Within this framework, the perpendicular geometry has direct implications for how P1 and P2 are assembled. 
    Gas flowing along field lines converges onto the spine from both sides, feeding the clumps. 
    
    \subsubsection{Core-scale field re-orientation}\label{sec:core_scale_reorientation}
    The large-scale magnetic field is perpendicular to the filament spine, but the ALMA polarimetry toward P1 shows a change in field orientation at sub-pc scales. 
    As shown in Section~\ref{sec:Relative orientation analysis}, the field is perpendicular to the P1-core continuum at scales $\lesssim 0.05$\,pc, changes orientation across the P1-south region at intermediate scales, and becomes perpendicular again to the filament spine at $\gtrsim 0.2$\,pc. 
    The field therefore remains ordered, but its orientation changes with the dominant local density structure.
    
    The observations alone do not distinguish whether this change is driven by gravity, accretion flows, or initial conditions. 
    The synthetic observations narrow this interpretation. 
    Field re-orientation near the main mass concentration appears only in the intermediate-magnetization case ($\mu$\,$=$\,$10$), where magnetic and gravitational energies are comparable (Section~\ref{sec:Comparison with synthetic observations of clump collapse}). 
    For $\mu$\,$=$\,$3$, magnetic tension suppresses re-orientation and the field remains perpendicular at all scales. For $\mu$\,$=$\,$100$, the field loses coherence instead of producing an ordered change in orientation.
    The combination of re-orientation and     ordered field morphology in P1 therefore favors an intermediate magnetization regime.
    
    Among IRDCs with comparable multi-scale magnetic field data, G28.34 (the Dragon cloud; \citealt{2024ApJ...966..120L}) is the closest analogue. Like G11, G28.34 is a filamentary IRDC studied from cloud to core scales with Planck, JCMT, and ALMA polarimetry. 
    \citet{2024ApJ...966..120L} found that the large-scale gas is trans- to sub-Alfv\'enic, with the field resisting collapse in diffuse regions but becoming distorted in denser, star-forming zones. 
    The normalized mass-to-flux ratio also increases with density.
    This is consistent with the interpretation for G11: the field is globally coherent and dynamically important on large scales, but becomes locally distorted where collapse is active.
    
    A multi-scale study of IRDC SDC18.624-0.070 (SDC18) by \citet{2024A&A...686A.281B}, using JCMT and SMA polarimetry, also found a change in field orientation from filament to core scales, attributed to local collapse.
    A distortion of the field orientation toward the most massive condensations was also observed by \cite{2026A&A...707A.165A} in the northern hub of the G14.225-0.506 (G14.2) IRDC, by comparing Caltech Submillimeter Observatory and ALMA observations.
    Together, these results suggest that the behavior seen in G11 is not unusual: a coherent large-scale field can be modified locally in dense regions as gravity becomes more important.
    
    \subsubsection{Fragmentation under magnetic regulation}
    In Section~\ref{sec:disc_p1-p2}, we established that the fragmentation properties of P1 and P2 are consistent with different evolutionary stages of magnetized clump collapse, with P1 resembling a more evolved, intermediately magnetized ($\mu$\,$ \sim$\,3--10) clump and P2 an earlier stage. 
    Here we place these results in the broader context of the fragmentation--magnetization connection observed in other star-forming regions, and highlight what the peak flux ratio diagnostic (Figure~\ref{fig:SO_Hyper_flux_comparison}) adds to this picture.
    The peak flux ratio provides a more robust characterization of the fragmentation morphology than fragment counts alone. 
    As shown in Figure~\ref{fig:SO_Hyper_flux_comparison}, early-stage synthetic models produce flat peak flux ratio curves implying that multiple fragments of comparable brightness signpost the early phase, regardless of the initial magnetization. 
    In contrast, late-stage models develop steep curves, indicating the emergence of a dominant peak. 
    This separation between early and late evolutionary stages is preserved across all three orthogonal projections Appendix~\ref{sec:Photometric analysis: the impact of the line of sight}, making it a robust diagnostic of the evolutionary state. 
    The degree of steepening in the late-stage curves does depend on magnetization, with more strongly magnetized models producing larger contrasts between the brightest and secondary peaks. 
    However, this magnetization-dependent hierarchy is not consistently preserved across projections, and should therefore be interpreted with caution.
    
    In this framework, the observational contrast between P1 and P2 is unambiguous in one respect: P1 exhibits a steep peak flux ratio curve characteristic of evolved clumps, while P2 exhibits a flat curve consistent with an early evolutionary stage. 
    Whether the steepness of the P1 curve additionally constrains its magnetization is less certain, given the projection dependence identified in the synthetic analysis. 
    Observational support for a connection between magnetic fields and fragmentation has been growing, though projection effects of the kind quantified in the present work are rarely accounted for. 
    \citet{2021ApJ...912..159P} studied 18 massive clumps with SMA polarimetry and found a tentative correlation between stronger fields and fewer fragments. 
    Within the G14.2 IRDC, 
    \citet{2020A&A...644A..52A} compared two hubs with similar masses, densities, and turbulence levels but different fragmentation properties. 
    The less fragmented hub was inferred to have a magnetic field 4--7 times stronger than the more fragmented one, providing direct evidence that magnetic fields can regulate the degree of fragmentation when other physical parameters are comparable. 
    The peak flux ratio diagnostic applied here offers a complementary perspective: rather than relying on fragment counts, which are sensitive to detection thresholds, it characterizes how the flux is distributed among the detected fragments. 
    Applying this diagnostic to large ALMA samples with uniform mass sensitivity could help disentangle sensitivity effects from genuine differences in fragmentation morphology.
    
    The P1--P2 contrast in G11 is suggestive of a similar fragmentation--magnetization connection: P1, where polarized emission is detected and the field is organized, is centrally dominated, while P2, where no polarization is detected, hosts multiple fragments of comparable brightness. 
    However, the field strength in P2 cannot be measured due to the polarization non-detection, which is consistent with the sensitivity limitations discussed in Section~\ref{sec:multi_p2_nondet} and does not by itself imply a weak field. 
    The available data therefore do not distinguish whether the fragmentation contrast is driven by differences in magnetization, evolutionary stage, or both.
    
    Our conclusion is that fragmentation is not uniform even within a single IRDC at a given epoch. 
    In G11, the relative roles of magnetic fields, gravity, and turbulence vary from clump to clump, producing different fragmentation outcomes within the same filament. 
    This clump-to-clump variation is consistent with findings in G28.34 (\citealt{2024ApJ...966..120L}), G14.2 (\citealt{2020A&A...644A..52A}, \citealt{2026A&A...707A.165A}), and SDC18 (\citealt{2024A&A...686A.281B}). 
    What the synthetic observations add is a novel quantitative framework for interpreting the observed flux distributions wherein the evolutionary stage is the primary driver of the peak flux ratio, while the magnetization could modulate the contrast at late stages, albeit with a projection-dependent uncertainty that observations alone cannot resolve.

\section{Summary and conclusions}\label{sec:Conclusions}
    In this work, we presented a multi-scale analysis of the magnetic field morphology and local fragmentation in the G11 IRDC, combining multi-wavelength polarization observations from OPD, SOFIA, and JCMT-SCUBA with high-resolution ALMA continuum and polarized dust emission data. 
    Our results were interpreted through comparison with synthetic observations of massive clump collapse. 
    Together, these observational and synthetic datasets provide new insight into the interplay of magnetic field morphology and clump evolution in regulating fragmentation. Our main findings concern:
    \vspace{1pt}
    
    \begin{itemize}
    \item The large-scale magnetic field and filament morphology. Across \textit{Herschel}, SOFIA, and SCUBA datasets, the G11 cloud exhibits a coherent magnetic field roughly perpendicular to the main filament spine. 
    The low dispersion of polarization angles along the spine indicates an ordered field that likely regulates the collapse, favoring the formation of the G11 dense filamentary structure. 
    Continuum emission at pc scales shows that the envelopes of P1 and P2 clumps are aligned approximately perpendicular to this large-scale field, consistent with theoretical expectations that strong magnetic fields channel material along field lines.
    \item The clump and core-scale continuum and polarization properties. At the sub-pc scales probed by ALMA, P1 hosts a dominant peak identified as P1-core with secondary structures which appear to merge into it. 
    It shows a relatively low fragmentation level, and detectable polarized emission: up to $\sim$\,4\% toward the brightest emission levels in P1-core, and up to $\sim$\,10\% toward P1-south. 
    The magnetic field toward P1 is locally re-oriented relative to the large-scale field, potentially reflecting gas flows and ongoing accretion along preferential pathways. 
    In contrast, P2 is fainter and exhibits no dominant peak nor detectable polarization at the current sensitivity.
    \item The interpretation through Rosetta Stone synthetic observations. Comparison with ALMA-like synthetic observations of clump collapse suggests that the observed differences between P1 and P2 can be explained by differences in clump evolution and, potentially, by variations in the local dynamical importance of magnetic fields. 
    The magnetic field morphology toward P1 is consistent with a magnetized scenario ($\mu$\,$\sim$\,3–10), where the field is strong enough to maintain overall coherence but allows local re-orientation with ongoing mass flow. 
    P2 instead appears to represent an earlier evolutionary stage, characterized by multiple faint fragments and polarized emission below the detection threshold, potentially due to sensitivity limitations. However, weaker magnetization cannot be ruled out.
    \item The multi-scale view. Across scales, the relative orientation between magnetic fields and corresponding continuum structures remains roughly perpendicular, with the magnetic field orientation changing according to the dominant local density structure.
    This behavior is consistent with theoretical predictions and observations in other high-mass star-forming regions, where magnetic fields regulate filament and cloud collapse, but are locally re-organized according to gravity and accretion flows.
    \item The implications for star formation in IRDCs. Our study reinforces the view that fragmentation in IRDCs is not governed by a single factor. 
    Instead, the interplay of magnetic fields, gravity, turbulence, and evolutionary stage determines the formation and growth of clumps and cores.  
    Overall, our synthetic observations suggest that magnetic fields both shape and respond to the overall gas flows of the clump.
    \end{itemize}
    
    G11 exemplifies a magnetically regulated star-forming environment, where clump evolution and local field morphology shape the fragmentation and accretion processes. 
    Future higher-sensitivity polarization observations of fainter clumps like P2, along with kinematic studies, will be critical to disentangle the relative roles of magnetization and evolution in determining the star formation outcomes within IRDCs, and to understand which force dominates the re-organization of magnetic fields at sub-pc scales with respect to the large-scale field.

\begin{acknowledgements}
    This work was carried out in part at the Haystack Observatory of the Massachusetts Institute of Technology (MIT).
    The project was funded by the European Research Council via the ERC Synergy Grant ``ECOGAL'' (project ID 855130).
    AN gratefully acknowledges the researchers and the staff of the Haystack Observatory for their help and the valuable discussions.
    AN also acknowledges the CASA Helpdesk team for the support and close collaboration in making synthetic observations of polarized dust emission with noise available. 
    TGSP gratefully acknowledges support by NASA award \#09-0215 issued by USRA and awards from National Science Foundation under grant no.\ AST-2009842 and AST-2108989.
    JDS acknowledges the support by the Austrian Science Fund (FWF) through the ``Neutral Atomic Hydrogen in the solar neighborhood'' (NeAtHood) project, Grant DOI 10.55776/PAT6169824. 
    SM gratefully acknowledges support from the UK ALMA Regional Centre (ARC) Node, which is supported by the Science and Technology Facilities Council grant number ST/Y004108/1.
    We gratefully acknowledge PRACE for awarding us access to the JUWELS supercomputer. This work was also granted access to HPC resources of CINES and CCRT under the allocation A0130407023 made by GENCI (Grand Equipement National de Calcul Intensif).
    This paper presents results from observations carried out with the following facilities: 
    the Observat\'orio do Pico dos Dias (OPD), operated by Laborat\'orio Nacional de Astrof\'{\i}sica (LNA/MCTI -- Brazil);
    the SOFIA airborne observatory jointly operated by the National Aeronautics and Space Administration (NASA) and the German Aerospace Center (DLR). Data were taken under Program 05-0206 on Flight 394 and Program 06-0027 on Flight 486;
    the Atacama Large Millimeter/Submillimeter Array (ALMA), a partnership of ESO (representing its member states), NSF (USA) and NINS (Japan), together with NRC (Canada), MOST and ASIAA (Taiwan), and KASI (Republic of Korea), in cooperation with the Republic of Chile.
    The Joint ALMA Observatory is operated by ESO, AUI/NRAO, and NAOJ. Data were taken under Project ADS/JAO.ALMA\#2016.1.00985.S.
    This paper also includes previously derived results from observations with JCMT (SCUBA, SCUPOL), {\it Herschel} Space Observatory, and {\it Spitzer} Space Telescope.
    The James Clerk Maxwell Telescope is operated by the East Asian Observatory on behalf of Academia Sinica Institute of Astronomy and Astrophysics and the National Astronomical Research Institute of Thailand. Additional funding support is provided by the Science and Technology Facilities Council of the United Kingdom and participating universities and organizations in the United Kingdom and Canada.
    {\it Herschel} is an ESA space observatory with science instruments provided by European-led Principal Investigator consortia and with important participation from NASA.
    The {\it Spitzer} Space Telescope, which was operated by the Jet Propulsion Laboratory, California Institute of Technology under a contract with NASA. Support for this work was provided by an award issued by JPL/Caltech.
\end{acknowledgements}

\bibliographystyle{aa_url}
\bibliography{G11_Bib}

@dataset{2022yCat.1354....0A,
       author = {{Anders}, F. and {Khalatyan}, A. and {Queiroz}, A.~B.~A. and {Chiappini}, C. and {Ardevol}, J. and {Casamiquela}, L. and {Figueras}, F. and {Jimenez-Arranz}, O. and {Jordi}, C. and {Monguio}, M. and {Romero-Gomez}, M. and {Altamirano}, D. and {Antoja}, T. and {Assaad}, R. and {Cantat-Gaudin}, T. and {Castro-Ginard}, A. and {Enke}, H. and {Girardi}, L. and {Guiglion}, G. and {Khan}, S. and {Luri}, X. and {Miglio}, A. and {Minchev}, I. and {Ramos}, P. and {Santiago}, B.~X. and {Steinmetz}, M.},
        title = "{VizieR Online Data Catalog: StarHorse2, Gaia EDR3 photo-astrometric distances (Anders+, 2022)}",
 howpublished = {VizieR On-line Data Catalog: I/354.  Originally published in: 2022A\&A...658A..91A},
         year = 2022,
        month = jan,
          eid = {I/354},
       adsurl = {https://ui.adsabs.harvard.edu/abs/2022yCat.1354....0A}
}

@ARTICLE{2020A&A...644A..52A,
       author = {{A{\~n}ez-L{\'o}pez}, N. and {Busquet}, G. and {Koch}, P.~M. and {Girart}, J.~M. and {Liu}, H.~B. and {Santos}, F. and {Chapman}, N.~L. and {Novak}, G. and {Palau}, A. and {Ho}, P.~T.~P. and {Zhang}, Q.},
        title = "{Role of the magnetic field in the fragmentation process: the case of G14.225-0.506}",
      journal = {\aap},
         year = 2020,
        month = dec,
       volume = {644},
          eid = {A52},
        pages = {A52},
          doi = {10.1051/0004-6361/202039152},
archivePrefix = {arXiv},
       eprint = {2010.13503},
 primaryClass = {astro-ph.GA},
       adsurl = {https://ui.adsabs.harvard.edu/abs/2020A&A...644A..52A}
}

@ARTICLE{2026A&A...707A.165A,
       author = {{A{\~n}ez-L{\'o}pez}, Nacho and {Busquet}, Gemma and {Girart}, Josep Miquel and {Liu}, Junhao and {Zhang}, Qizhou and {Koch}, Patrick M. and {Maury}, Ana{\"e}lle and {Liu}, Hauyu Baobab and {Li}, Zhi-Yun and {Qiu}, Keping and {Li}, Shanghuo and {Chen}, Huei-Ru Vivien and {Tang}, Ya-Wen and {Lai}, Shih-Ping and {Rao}, Ramprasad and {Ho}, Paul},
        title = "{Magnetic threads and gravity: ALMA observations of the infrared dark cloud G14.225-0.506}",
      journal = {\aap},
         year = 2026,
        month = mar,
       volume = {707},
          eid = {A165},
        pages = {A165},
          doi = {10.1051/0004-6361/202556889},
archivePrefix = {arXiv},
       eprint = {2601.16810},
 primaryClass = {astro-ph.GA},
       adsurl = {https://ui.adsabs.harvard.edu/abs/2026A&A...707A.165A}
}

@ARTICLE{2021A&A...647A..78A,
       author = {{Arzoumanian}, D. and {Furuya}, R.~S. and {Hasegawa}, T. and {Tahani}, M. and {Sadavoy}, S. and {Hull}, C.~L.~H. and {Johnstone}, D. and {Koch}, P.~M. and {Inutsuka}, S. and {Doi}, Y. and {Hoang}, T. and {Onaka}, T. and {Iwasaki}, K. and {Shimajiri}, Y. and {Inoue}, T. and {Peretto}, N. and {Andr{\'e}}, P. and {Bastien}, P. and {Berry}, D. and {Chen}, H. -R.~V. and {Di Francesco}, J. and {Eswaraiah}, C. and {Fanciullo}, L. and {Fissel}, L.~M. and {Hwang}, J. and {Kang}, J. -h. and {Kim}, G. and {Kim}, K. -T. and {Kirchschlager}, F. and {Kwon}, W. and {Lee}, C.~W. and {Liu}, H. -L. and {Lyo}, A. -R. and {Pattle}, K. and {Soam}, A. and {Tang}, X. and {Whitworth}, A. and {Ching}, T. -C. and {Coud{\'e}}, S. and {Wang}, J. -W. and {Ward-Thompson}, D. and {Lai}, S. -P. and {Qiu}, K. and {Bourke}, T.~L. and {Byun}, D. -Y. and {Chen}, M. and {Chen}, Z. and {Chen}, W.~P. and {Cho}, J. and {Choi}, Y. and {Choi}, M. and {Chrysostomou}, A. and {Chung}, E.~J. and {Dai}, S. and {Diep}, P.~N. and {Duan}, H. -Y. and {Duan}, Y. and {Eden}, D. and {Fiege}, J. and {Franzmann}, E. and {Friberg}, P. and {Fuller}, G. and {Gledhill}, T. and {Graves}, S. and {Greaves}, J. and {Griffin}, M. and {Gu}, Q. and {Han}, I. and {Hatchell}, J. and {Hayashi}, S. and {Houde}, M. and {Jeong}, I. -G. and {Kang}, M. and {Kang}, S. -j. and {Kataoka}, A. and {Kawabata}, K. and {Kemper}, F. and {Kim}, M. -R. and {Kim}, K.~H. and {Kim}, J. and {Kim}, S. and {Kirk}, J. and {Kobayashi}, M.~I.~N. and {K{\"o}nyves}, V. and {Kusune}, T. and {Kwon}, J. and {Lacaille}, K. and {Law}, C. -Y. and {Lee}, C. -F. and {Lee}, Y. -H. and {Lee}, S. -S. and {Lee}, H. and {Lee}, J. -E. and {Li}, H. -b. and {Li}, D. and {Li}, D.~L. and {Liu}, J. and {Liu}, T. and {Liu}, S. -Y. and {Lu}, X. and {Mairs}, S. and {Matsumura}, M. and {Matthews}, B. and {Moriarty-Schieven}, G. and {Nagata}, T. and {Nakamura}, F. and {Nakanishi}, H. and {Ngoc}, N.~B. and {Ohashi}, N. and {Park}, G. and {Parsons}, H. and {Pyo}, T. -S. and {Qian}, L. and {Rao}, R. and {Rawlings}, J. and {Rawlings}, M. and {Retter}, B. and {Richer}, J. and {Rigby}, A. and {Saito}, H. and {Savini}, G. and {Scaife}, A. and {Seta}, M. and {Shinnaga}, H. and {Tamura}, M. and {Tang}, Y. -W. and {Tomisaka}, K. and {Tram}, L.~N. and {Tsukamoto}, Y. and {Viti}, S. and {Wang}, H. and {Xie}, J. and {Yen}, H. -W. and {Yoo}, H. and {Yuan}, J. and {Yun}, H. -S. and {Zenko}, T. and {Zhang}, G. and {Zhang}, C. -P. and {Zhang}, Y. and {Zhou}, J. and {Zhu}, L. and {de Looze}, I. and {Dowell}, C.~D. and {Eyres}, S. and {Falle}, S. and {Friesen}, R. and {Robitaille}, J. -F. and {van Loo}, S.},
        title = "{Dust polarized emission observations of NGC 6334. BISTRO reveals the details of the complex but organized magnetic field structure of the high-mass star-forming hub-filament network}",
      journal = {\aap},
         year = 2021,
        month = mar,
       volume = {647},
          eid = {A78},
        pages = {A78},
          doi = {10.1051/0004-6361/202038624},
archivePrefix = {arXiv},
       eprint = {2012.13060},
 primaryClass = {astro-ph.GA},
       adsurl = {https://ui.adsabs.harvard.edu/abs/2021A&A...647A..78A}
}

@ARTICLE{2025A&A...694L..18B,
       author = {{Bhadari}, N.~K. and {Dewangan}, L.~K. and {Jadhav}, O.~R. and {Hoque}, A. and {Pirogov}, L.~E. and {Goldsmith}, P.~F. and {Maity}, A.~K. and {Sharma}, S. and {Haj Ismail}, A. and {Baug}, T.},
        title = "{JWST-ALMA study of a hub-filament system in the nascent phase}",
      journal = {\aap},
         year = 2025,
        month = feb,
       volume = {694},
          eid = {L18},
        pages = {L18},
          doi = {10.1051/0004-6361/202452189},
archivePrefix = {arXiv},
       eprint = {2501.00506},
 primaryClass = {astro-ph.GA},
       adsurl = {https://ui.adsabs.harvard.edu/abs/2025A&A...694L..18B}
}

@INPROCEEDINGS{2007prpl.conf...63B,
       author = {{Ballesteros-Paredes}, J. and {Klessen}, R.~S. and {Mac Low}, M. -M. and {Vazquez-Semadeni}, E.},
        title = "{Molecular Cloud Turbulence and Star Formation}",
    booktitle = {Protostars and Planets V},
         year = 2007,
       editor = {{Reipurth}, Bo and {Jewitt}, David and {Keil}, Klaus},
        month = jan,
        pages = {63},
          doi = {10.48550/arXiv.astro-ph/0603357},
archivePrefix = {arXiv},
       eprint = {astro-ph/0603357},
 primaryClass = {astro-ph},
       adsurl = {https://ui.adsabs.harvard.edu/abs/2007prpl.conf...63B}
}

@ARTICLE{2024A&A...686A.281B,
       author = {{Beltr{\'a}n}, M.~T. and {Padovani}, M. and {Galli}, D. and {{\'A}{\~n}ez-L{\'o}pez}, N. and {Girart}, J.~M. and {Cesaroni}, R. and {Dall'Olio}, D. and {Anglada}, G. and {Law}, C.~Y. and {Lorenzani}, A. and {Moscadelli}, L. and {S{\'a}nchez-Monge}, {\'A}. and {Osorio}, M. and {Zhang}, Q.},
        title = "{Self-similarity of the magnetic field at different scales: The case of G31.41+0.31}",
      journal = {\aap},
         year = 2024,
        month = jun,
       volume = {686},
          eid = {A281},
        pages = {A281},
          doi = {10.1051/0004-6361/202348927},
archivePrefix = {arXiv},
       eprint = {2404.10347},
 primaryClass = {astro-ph.GA},
       adsurl = {https://ui.adsabs.harvard.edu/abs/2024A&A...686A.281B}
}

@ARTICLE{2018A&A...614A..64B,
       author = {{Beuther}, H. and {Soler}, J.~D. and {Vlemmings}, W. and {Linz}, H. and {Henning}, Th. and {Kuiper}, R. and {Rao}, R. and {Smith}, R. and {Sakai}, T. and {Johnston}, K. and {Walsh}, A. and {Feng}, S.},
        title = "{Magnetic fields at the onset of high-mass star formation}",
      journal = {\aap},
         year = 2018,
        month = jun,
       volume = {614},
          eid = {A64},
        pages = {A64},
          doi = {10.1051/0004-6361/201732378},
archivePrefix = {arXiv},
       eprint = {1802.00005},
 primaryClass = {astro-ph.GA},
       adsurl = {https://ui.adsabs.harvard.edu/abs/2018A&A...614A..64B}
}

@ARTICLE{2014MNRAS.445.4015B,
       author = {{Bleuler}, Andreas and {Teyssier}, Romain},
        title = "{Towards a more realistic sink particle algorithm for the RAMSES CODE}",
      journal = {\mnras},
         year = 2014,
        month = dec,
       volume = {445},
       number = {4},
        pages = {4015-4036},
          doi = {10.1093/mnras/stu2005},
archivePrefix = {arXiv},
       eprint = {1409.6528},
 primaryClass = {astro-ph.SR},
       adsurl = {https://ui.adsabs.harvard.edu/abs/2014MNRAS.445.4015B}
}

@ARTICLE{1998ApJ...508..721C,
       author = {{Carey}, Sean J. and {Clark}, F.~O. and {Egan}, M.~P. and {Price}, S.~D. and {Shipman}, R.~F. and {Kuchar}, T.~A.},
        title = "{The Physical Properties of the Midcourse Space Experiment Galactic Infrared-dark Clouds}",
      journal = {\apj},
         year = 1998,
        month = dec,
       volume = {508},
       number = {2},
        pages = {721-728},
          doi = {10.1086/306438},
       adsurl = {https://ui.adsabs.harvard.edu/abs/1998ApJ...508..721C}
}

@ARTICLE{2000ApJ...543L.157C,
       author = {{Carey}, Sean J. and {Feldman}, P.~A. and {Redman}, R.~O. and {Egan}, M.~P. and {MacLeod}, J.~M. and {Price}, S.~D.},
        title = "{Submillimeter Observations of Midcourse Space Experiment Galactic Infrared-Dark Clouds}",
      journal = {\apjl},
         year = 2000,
        month = nov,
       volume = {543},
       number = {2},
        pages = {L157-L161},
          doi = {10.1086/317270},
       adsurl = {https://ui.adsabs.harvard.edu/abs/2000ApJ...543L.157C}
}

@ARTICLE{2022PASP..134k4501C,
       author = {{CASA Team} and {Bean}, Ben and {Bhatnagar}, Sanjay and {Castro}, Sandra and {Donovan Meyer}, Jennifer and {Emonts}, Bjorn and {Garcia}, Enrique and {Garwood}, Robert and {Golap}, Kumar and {Gonzalez Villalba}, Justo and {Harris}, Pamela and {Hayashi}, Yohei and {Hoskins}, Josh and {Hsieh}, Mingyu and {Jagannathan}, Preshanth and {Kawasaki}, Wataru and {Keimpema}, Aard and {Kettenis}, Mark and {Lopez}, Jorge and {Marvil}, Joshua and {Masters}, Joseph and {McNichols}, Andrew and {Mehringer}, David and {Miel}, Renaud and {Moellenbrock}, George and {Montesino}, Federico and {Nakazato}, Takeshi and {Ott}, Juergen and {Petry}, Dirk and {Pokorny}, Martin and {Raba}, Ryan and {Rau}, Urvashi and {Schiebel}, Darrell and {Schweighart}, Neal and {Sekhar}, Srikrishna and {Shimada}, Kazuhiko and {Small}, Des and {Steeb}, Jan-Willem and {Sugimoto}, Kanako and {Suoranta}, Ville and {Tsutsumi}, Takahiro and {van Bemmel}, Ilse M. and {Verkouter}, Marjolein and {Wells}, Akeem and {Xiong}, Wei and {Szomoru}, Arpad and {Griffith}, Morgan and {Glendenning}, Brian and {Kern}, Jeff},
        title = "{CASA, the Common Astronomy Software Applications for Radio Astronomy}",
      journal = {\pasp},
         year = 2022,
        month = nov,
       volume = {134},
       number = {1041},
          eid = {114501},
        pages = {114501},
          doi = {10.1088/1538-3873/ac9642},
archivePrefix = {arXiv},
       eprint = {2210.02276},
 primaryClass = {astro-ph.IM},
       adsurl = {https://ui.adsabs.harvard.edu/abs/2022PASP..134k4501C}
}

@ARTICLE{2023MNRAS.525..107C,
       author = {{Chen}, Zhiwei and {Sefako}, Ramotholo and {Yang}, Yang and {Jiang}, Zhibo and {Su}, Yang and {Zhang}, Shaobo and {Zhou}, Xin},
        title = "{The role of magnetic fields in the formation of the filamentary infrared dark cloud G11.11-0.12}",
      journal = {\mnras},
         year = 2023,
        month = oct,
       volume = {525},
       number = {1},
        pages = {107-122},
          doi = {10.1093/mnras/stad2259},
archivePrefix = {arXiv},
       eprint = {2207.03695},
 primaryClass = {astro-ph.GA},
       adsurl = {https://ui.adsabs.harvard.edu/abs/2023MNRAS.525..107C}
}

@ARTICLE{2019ApJ...884...48C,
       author = {{Cortes}, Paulo C. and {Hull}, Charles L.~H. and {Girart}, Josep M. and {Orquera-Rojas}, Carlos and {Sridharan}, Tirupati K. and {Li}, Zhi-Yun and {Louvet}, Fabien and {Cortes}, Juan R. and {Le Gouellec}, Valentin J.~M. and {Crutcher}, Richard M. and {Lai}, Shih-Ping},
        title = "{The Seven Most Massive Clumps in W43-Main as Seen by ALMA: Dynamical Equilibrium and Magnetic Fields}",
      journal = {\apj},
         year = 2019,
        month = oct,
       volume = {884},
       number = {1},
          eid = {48},
        pages = {48},
          doi = {10.3847/1538-4357/ab378d},
archivePrefix = {arXiv},
       eprint = {1907.12994},
 primaryClass = {astro-ph.GA},
       adsurl = {https://ui.adsabs.harvard.edu/abs/2019ApJ...884...48C}
}

@ARTICLE{1951ApJ...114..206D,
       author = {{Davis}, Jr., Leverett and {Greenstein}, Jesse L.},
        title = "{The Polarization of Starlight by Aligned Dust Grains.}",
      journal = {\apj},
         year = 1951,
        month = sep,
       volume = {114},
        pages = {206},
          doi = {10.1086/145464},
       adsurl = {https://ui.adsabs.harvard.edu/abs/1951ApJ...114..206D}
}

@ARTICLE{2024MNRAS.527.5895D,
       author = {{Dewangan}, L.~K. and {Bhadari}, N.~K. and {Maity}, A.~K. and {Eswaraiah}, C. and {Sharma}, Saurabh and {Jadhav}, O.~R.},
        title = "{Galactic 'Snake' IRDC G11.11-0.12: a site of multiple hub-filament systems and colliding filamentary clouds}",
      journal = {\mnras},
         year = 2024,
        month = jan,
       volume = {527},
       number = {3},
        pages = {5895-5915},
          doi = {10.1093/mnras/stad3384},
archivePrefix = {arXiv},
       eprint = {2310.20404},
 primaryClass = {astro-ph.GA},
       adsurl = {https://ui.adsabs.harvard.edu/abs/2024MNRAS.527.5895D}
}

@INPROCEEDINGS{1999ESASP.427..671E,
       author = {{Egan}, M.~P. and {Carey}, S.~J. and {Price}, S.~D. and {Shipman}, R.~F. and {Feldman}, P. and {Redman}, R.},
        title = "{The distribution of galactic infrared dark clouds from MSX survey maps}",
    booktitle = {The Universe as Seen by ISO},
         year = 1999,
       editor = {{Cox}, P. and {Kessler}, Martin},
       series = {ESA Special Publication},
       volume = {427},
        month = mar,
        pages = {671},
       adsurl = {https://ui.adsabs.harvard.edu/abs/1999ESASP.427..671E}
}

@ARTICLE{2013ApJ...772...45E,
       author = {{Elia}, D. and {Molinari}, S. and {Fukui}, Y. and {Schisano}, E. and {Olmi}, L. and {Veneziani}, M. and {Hayakawa}, T. and {Pestalozzi}, M. and {Schneider}, N. and {Benedettini}, M. and {di Giorgio}, A.~M. and {Ikhenaode}, D. and {Mizuno}, A. and {Onishi}, T. and {Pezzuto}, S. and {Piazzo}, L. and {Polychroni}, D. and {Rygl}, K.~L.~J. and {Yamamoto}, H. and {Maruccia}, Y.},
        title = "{The First Hi-GAL Observations of the Outer Galaxy: A Look at Star Formation in the Third Galactic Quadrant in the Longitude Range 216.{\textdegree}5 <\raisebox{-0.5ex}\textasciitilde l <\raisebox{-0.5ex}\textasciitilde 225.{\textdegree}5}",
      journal = {\apj},
         year = 2013,
        month = jul,
       volume = {772},
       number = {1},
          eid = {45},
        pages = {45},
          doi = {10.1088/0004-637X/772/1/45},
archivePrefix = {arXiv},
       eprint = {1304.7358},
 primaryClass = {astro-ph.GA},
       adsurl = {https://ui.adsabs.harvard.edu/abs/2013ApJ...772...45E}
}

@ARTICLE{2017MNRAS.471..100E,
       author = {{Elia}, Davide and {Molinari}, S. and {Schisano}, E. and {Pestalozzi}, M. and {Pezzuto}, S. and {Merello}, M. and {Noriega-Crespo}, A. and {Moore}, T.~J.~T. and {Russeil}, D. and {Mottram}, J.~C. and {Paladini}, R. and {Strafella}, F. and {Benedettini}, M. and {Bernard}, J.~P. and {Di Giorgio}, A. and {Eden}, D.~J. and {Fukui}, Y. and {Plume}, R. and {Bally}, J. and {Martin}, P.~G. and {Ragan}, S.~E. and {Jaffa}, S.~E. and {Motte}, F. and {Olmi}, L. and {Schneider}, N. and {Testi}, L. and {Wyrowski}, F. and {Zavagno}, A. and {Calzoletti}, L. and {Faustini}, F. and {Natoli}, P. and {Palmeirim}, P. and {Piacentini}, F. and {Piazzo}, L. and {Pilbratt}, G.~L. and {Polychroni}, D. and {Baldeschi}, A. and {Beltr{\'a}n}, M.~T. and {Billot}, N. and {Cambr{\'e}sy}, L. and {Cesaroni}, R. and {Garc{\'\i}a-Lario}, P. and {Hoare}, M.~G. and {Huang}, M. and {Joncas}, G. and {Liu}, S.~J. and {Maiolo}, B.~M.~T. and {Marsh}, K.~A. and {Maruccia}, Y. and {M{\`e}ge}, P. and {Peretto}, N. and {Rygl}, K.~L.~J. and {Schilke}, P. and {Thompson}, M.~A. and {Traficante}, A. and {Umana}, G. and {Veneziani}, M. and {Ward-Thompson}, D. and {Whitworth}, A.~P. and {Arab}, H. and {Bandieramonte}, M. and {Becciani}, U. and {Brescia}, M. and {Buemi}, C. and {Bufano}, F. and {Butora}, R. and {Cavuoti}, S. and {Costa}, A. and {Fiorellino}, E. and {Hajnal}, A. and {Hayakawa}, T. and {Kacsuk}, P. and {Leto}, P. and {Li Causi}, G. and {Marchili}, N. and {Martinavarro-Armengol}, S. and {Mercurio}, A. and {Molinaro}, M. and {Riccio}, G. and {Sano}, H. and {Sciacca}, E. and {Tachihara}, K. and {Torii}, K. and {Trigilio}, C. and {Vitello}, F. and {Yamamoto}, H.},
        title = "{The Hi-GAL compact source catalogue - I. The physical properties of the clumps in the inner Galaxy (-71.0{\textdegree} < {\ensuremath{\ell}} < 67.0{\textdegree})}",
      journal = {\mnras},
         year = 2017,
        month = oct,
       volume = {471},
       number = {1},
        pages = {100-143},
          doi = {10.1093/mnras/stx1357},
archivePrefix = {arXiv},
       eprint = {1706.01046},
 primaryClass = {astro-ph.GA},
       adsurl = {https://ui.adsabs.harvard.edu/abs/2017MNRAS.471..100E}
}

@ARTICLE{2004ApJ...616..925F,
       author = {{Fiege}, Jason D. and {Johnstone}, Doug and {Redman}, Russell O. and {Feldman}, Paul A.},
        title = "{A Genetic Algorithm-based Exploration of Three Filament Models: A Case for the Magnetic Support of the G11.11-0.12 Infrared-dark Cloud}",
      journal = {\apj},
         year = 2004,
        month = dec,
       volume = {616},
       number = {2},
        pages = {925-942},
          doi = {10.1086/424956},
archivePrefix = {arXiv},
       eprint = {astro-ph/0410474},
 primaryClass = {astro-ph},
       adsurl = {https://ui.adsabs.harvard.edu/abs/2004ApJ...616..925F}
}

@ARTICLE{2016A&A...593L..14F,
       author = {{Fontani}, F. and {Commer{\c{c}}on}, B. and {Giannetti}, A. and {Beltr{\'a}n}, M.~T. and {S{\'a}nchez-Monge}, A. and {Testi}, L. and {Brand}, J. and {Caselli}, P. and {Cesaroni}, R. and {Dodson}, R. and {Longmore}, S. and {Rioja}, M. and {Tan}, J.~C. and {Walmsley}, C.~M.},
        title = "{Magnetically regulated fragmentation of a massive, dense, and turbulent clump}",
      journal = {\aap},
         year = 2016,
        month = sep,
       volume = {593},
          eid = {L14},
        pages = {L14},
          doi = {10.1051/0004-6361/201629442},
archivePrefix = {arXiv},
       eprint = {1608.08083},
 primaryClass = {astro-ph.GA},
       adsurl = {https://ui.adsabs.harvard.edu/abs/2016A&A...593L..14F}
}

@ARTICLE{2006A&A...457..371F,
       author = {{Fromang}, S. and {Hennebelle}, P. and {Teyssier}, R.},
        title = "{A high order Godunov scheme with constrained transport and adaptive mesh refinement for astrophysical magnetohydrodynamics}",
      journal = {\aap},
         year = 2006,
        month = oct,
       volume = {457},
       number = {2},
        pages = {371-384},
          doi = {10.1051/0004-6361:20065371},
archivePrefix = {arXiv},
       eprint = {astro-ph/0607230},
 primaryClass = {astro-ph},
       adsurl = {https://ui.adsabs.harvard.edu/abs/2006A&A...457..371F}
}

@ARTICLE{2024MNRAS.531..649G,
       author = {{Goedhart}, S. and {Cotton}, W.~D. and {Camilo}, F. and {Thompson}, M.~A. and {Umana}, G. and {Bietenholz}, M. and {Woudt}, P.~A. and {Anderson}, L.~D. and {Bordiu}, C. and {Buckley}, D.~A.~H. and {Buemi}, C.~S. and {Bufano}, F. and {Cavallaro}, F. and {Chen}, H. and {Chibueze}, J.~O. and {Egbo}, D. and {Frank}, B.~S. and {Hoare}, M.~G. and {Ingallinera}, A. and {Irabor}, T. and {Kraan-Korteweg}, R.~C. and {Kurapati}, S. and {Leto}, P. and {Loru}, S. and {Mutale}, M. and {Obonyo}, W.~O. and {Plavin}, A. and {Rajohnson}, S.~H.~A. and {Rigby}, A. and {Riggi}, S. and {Seidu}, M. and {Serra}, P. and {Smart}, B.~M. and {Stappers}, B.~W. and {Steyn}, N. and {Surnis}, M. and {Trigilio}, C. and {Williams}, G.~M. and {Abbott}, T.~D. and {Adam}, R.~M. and {Asad}, K.~M.~B. and {Baloyi}, T. and {Bauermeister}, E.~F. and {Bennet}, T.~G.~H. and {Bester}, H. and {Botha}, A.~G. and {Brederode}, L.~R.~S. and {Buchner}, S. and {Burger}, J.~P. and {Cheetham}, T. and {Cloete}, K. and {de Villiers}, M.~S. and {de Villiers}, D.~I.~L. and {du Toit}, L.~J. and {Esterhuyse}, S.~W.~P. and {Fanaroff}, B.~L. and {Fourie}, D.~J. and {Gamatham}, R.~R.~G. and {Gatsi}, T.~G. and {Geyer}, M. and {Gouws}, M. and {Gumede}, S.~C. and {Heywood}, I. and {Hokwana}, A. and {Hoosen}, S.~W. and {Horn}, D.~M. and {Horrell}, L.~M.~G. and {Hugo}, B.~V. and {Isaacson}, A.~I. and {J{\'o}zsa}, G.~I.~G. and {Jonas}, J.~L. and {Jordaan}, J.~D.~B.~L. and {Joubert}, A.~F. and {Julie}, R.~P.~M. and {Kapp}, F.~B. and {Kriek}, N. and {Kriel}, H. and {Krishnan}, V.~K. and {Kusel}, T.~W. and {Legodi}, L.~S. and {Lehmensiek}, R. and {Lord}, R.~T. and {Macfarlane}, P.~S. and {Magnus}, L.~G. and {Magozore}, C. and {Main}, J.~P.~L. and {Malan}, J.~A. and {Manley}, J.~R. and {Marais}, S.~J. and {Maree}, M.~D.~J. and {Martens}, A. and {Maruping}, P. and {McAlpine}, K. and {Merry}, B.~C. and {Mgodeli}, M. and {Millenaar}, R.~P. and {Mokone}, O.~J. and {Monama}, T.~E. and {New}, W.~S. and {Ngcebetsha}, B. and {Ngoasheng}, K.~J. and {Nicolson}, G.~D. and {Ockards}, M.~T. and {Oozeer}, N. and {Passmoor}, S.~S. and {Patel}, A.~A. and {Peens-Hough}, A. and {Perkins}, S.~J. and {Ramaila}, A.~J.~T. and {Ratcliffe}, S.~M. and {Renil}, R. and {Richter}, L.~L. and {Salie}, S. and {Sambu}, N. and {Schollar}, C.~T.~G. and {Schwardt}, L.~C. and {Schwartz}, R.~L. and {Serylak}, M. and {Siebrits}, R. and {Sirothia}, S.~K. and {Slabber}, M.~J. and {Smirnov}, O.~M. and {Tiplady}, A.~J. and {van Balla}, T.~J. and {van der Byl}, A. and {Van Tonder}, V. and {Venter}, A.~J. and {Venter}, M. and {Welz}, M.~G. and {Williams}, L.~P.},
        title = "{The SARAO MeerKAT 1.3 GHz Galactic Plane Survey}",
      journal = {\mnras},
         year = 2024,
        month = jun,
       volume = {531},
       number = {1},
        pages = {649-681},
          doi = {10.1093/mnras/stae1166},
archivePrefix = {arXiv},
       eprint = {2312.07275},
 primaryClass = {astro-ph.GA},
       adsurl = {https://ui.adsabs.harvard.edu/abs/2024MNRAS.531..649G}
}

@ARTICLE{2013A&A...556A.153H,
       author = {{Hennebelle}, Patrick},
        title = "{On the origin of non-self-gravitating filaments in the ISM}",
      journal = {\aap},
         year = 2013,
        month = aug,
       volume = {556},
          eid = {A153},
        pages = {A153},
          doi = {10.1051/0004-6361/201321292},
archivePrefix = {arXiv},
       eprint = {1306.5452},
 primaryClass = {astro-ph.GA},
       adsurl = {https://ui.adsabs.harvard.edu/abs/2013A&A...556A.153H}
}

@ARTICLE{2019FrASS...6....5H,
       author = {{Hennebelle}, Patrick and {Inutsuka}, Shu-ichiro},
        title = "{The role of magnetic field in molecular cloud formation and evolution}",
      journal = {Frontiers in Astronomy and Space Sciences},
         year = 2019,
        month = mar,
       volume = {6},
          eid = {5},
        pages = {5},
          doi = {10.3389/fspas.2019.00005},
archivePrefix = {arXiv},
       eprint = {1902.00798},
 primaryClass = {astro-ph.GA},
       adsurl = {https://ui.adsabs.harvard.edu/abs/2019FrASS...6....5H}
}

@ARTICLE{2022A&A...668A.147H,
       author = {{Hennebelle}, Patrick and {Lebreuilly}, Ugo and {Colman}, Tine and {Elia}, Davide and {Fuller}, Gary and {Leurini}, Silvia and {Nony}, Thomas and {Schisano}, Eugenio and {Soler}, Juan D. and {Traficante}, Alessio and {Klessen}, Ralf S. and {Molinari}, Sergio and {Testi}, Leonardo},
        title = "{Influence of magnetic field and stellar radiative feedback on the collapse and the stellar mass spectrum of a massive star-forming clump}",
      journal = {\aap},
         year = 2022,
        month = dec,
       volume = {668},
          eid = {A147},
        pages = {A147},
          doi = {10.1051/0004-6361/202243803},
archivePrefix = {arXiv},
       eprint = {2210.12475},
 primaryClass = {astro-ph.GA},
       adsurl = {https://ui.adsabs.harvard.edu/abs/2022A&A...668A.147H}
}

@ARTICLE{2010A&A...518L..95H,
       author = {{Henning}, Th. and {Linz}, H. and {Krause}, O. and {Ragan}, S. and {Beuther}, H. and {Launhardt}, R. and {Nielbock}, M. and {Vasyunina}, T.},
        title = "{The seeds of star formation in the filamentary infrared-dark cloud G011.11-0.12}",
      journal = {\aap},
         year = 2010,
        month = jul,
       volume = {518},
          eid = {L95},
        pages = {L95},
          doi = {10.1051/0004-6361/201014635},
archivePrefix = {arXiv},
       eprint = {1005.1939},
 primaryClass = {astro-ph.GA},
       adsurl = {https://ui.adsabs.harvard.edu/abs/2010A&A...518L..95H}
}

@ARTICLE{2022ApJ...925..196I,
       author = {{Ib{\'a}{\~n}ez-Mej{\'\i}a}, Juan C. and {Mac Low}, Mordecai-Mark and {Klessen}, Ralf S.},
        title = "{Gravity versus Magnetic Fields in Forming Molecular Clouds}",
      journal = {\apj},
         year = 2022,
        month = feb,
       volume = {925},
       number = {2},
          eid = {196},
        pages = {196},
          doi = {10.3847/1538-4357/ac3b58},
archivePrefix = {arXiv},
       eprint = {2108.04967},
 primaryClass = {astro-ph.GA},
       adsurl = {https://ui.adsabs.harvard.edu/abs/2022ApJ...925..196I}
}

@ARTICLE{2003ApJ...588L..37J,
       author = {{Johnstone}, Doug and {Fiege}, Jason D. and {Redman}, R.~O. and {Feldman}, P.~A. and {Carey}, Sean J.},
        title = "{The G11.11-0.12 Infrared-dark Cloud: Anomalous Dust and a Nonmagnetic Isothermal Model}",
      journal = {\apjl},
         year = 2003,
        month = may,
       volume = {588},
       number = {1},
        pages = {L37-L40},
          doi = {10.1086/375524},
archivePrefix = {arXiv},
       eprint = {astro-ph/0303651},
 primaryClass = {astro-ph},
       adsurl = {https://ui.adsabs.harvard.edu/abs/2003ApJ...588L..37J}
}

@ARTICLE{2013A&A...557A.120K,
       author = {{Kainulainen}, J. and {Ragan}, S.~E. and {Henning}, T. and {Stutz}, A.},
        title = "{High-fidelity view of the structure and fragmentation of the high-mass, filamentary IRDC G11.11-0.12}",
      journal = {\aap},
         year = 2013,
        month = sep,
       volume = {557},
          eid = {A120},
        pages = {A120},
          doi = {10.1051/0004-6361/201321760},
archivePrefix = {arXiv},
       eprint = {1305.6383},
 primaryClass = {astro-ph.GA},
       adsurl = {https://ui.adsabs.harvard.edu/abs/2013A&A...557A.120K}
}

@INPROCEEDINGS{2011EAS....51..133K,
       author = {{Klessen}, R.~S.},
        title = "{Star Formation in Molecular Clouds}",
    booktitle = {EAS Publications Series},
         year = 2011,
       editor = {{Charbonnel}, Corinne and {Montmerle}, Thierry},
       series = {EAS Publications Series},
       volume = {51},
        month = nov,
        pages = {133-167},
          doi = {10.1051/eas/1151009},
archivePrefix = {arXiv},
       eprint = {1109.0467},
 primaryClass = {astro-ph.GA},
       adsurl = {https://ui.adsabs.harvard.edu/abs/2011EAS....51..133K}
}

@ARTICLE{2019FrASS...6....7K,
       author = {{Krumholz}, Mark R. and {Federrath}, Christoph},
        title = "{The Role of Magnetic Fields in Setting the Star Formation Rate and the Initial Mass Function}",
      journal = {Frontiers in Astronomy and Space Sciences},
         year = 2019,
        month = feb,
       volume = {6},
          eid = {7},
        pages = {7},
          doi = {10.3389/fspas.2019.00007},
archivePrefix = {arXiv},
       eprint = {1902.02557},
 primaryClass = {astro-ph.GA},
       adsurl = {https://ui.adsabs.harvard.edu/abs/2019FrASS...6....7K}
}

@ARTICLE{2022ApJS..262...42L,
       author = {{Li}, J.~J. and {Immer}, K. and {Reid}, M.~J. and {Sanna}, A. and {Rygl}, K.~L.~J. and {Xu}, Y. and {Zhang}, B. and {Brunthaler}, A. and {Menten}, K.~M.},
        title = "{Accurate Distances of Massive Young Stars in the Scutum Spiral Arm}",
      journal = {\apjs},
         year = 2022,
        month = oct,
       volume = {262},
       number = {2},
          eid = {42},
        pages = {42},
          doi = {10.3847/1538-4365/ac8791},
       adsurl = {https://ui.adsabs.harvard.edu/abs/2022ApJS..262...42L}
}

@ARTICLE{2025A&A...701A.217L,
       author = {{Lebreuilly}, Ugo and {Traficante}, Alessio and {Nucara}, Alice and {Tung}, Ngo-Duy and {Hennebelle}, Patrick and {Molinari}, Sergio and {Klessen}, Ralf S. and {Testi}, Leonardo and {Pelkonen}, Veli-Matti and {Benedettini}, Milena and {Coletta}, Alessandro and {Elia}, Davide and {Mininni}, Chiara and {Pezzuto}, Stefania and {Soler}, Juan D. and {Suin}, Paolo and {Toci}, Claudia},
        title = "{The Rosetta Stone Project: I. A suite of radiative magnetohydrodynamics simulations of high-mass star-forming clumps}",
      journal = {\aap},
         year = 2025,
        month = sep,
       volume = {701},
          eid = {A217},
        pages = {A217},
          doi = {10.1051/0004-6361/202554774},
archivePrefix = {arXiv},
       eprint = {2507.08436},
 primaryClass = {astro-ph.SR},
       adsurl = {https://ui.adsabs.harvard.edu/abs/2025A&A...701A.217L}
}

@ARTICLE{2021MNRAS.507.2448M,
       author = {{Mathew}, Sajay Sunny and {Federrath}, Christoph},
        title = "{The IMF and multiplicity of stars from gravity, turbulence, magnetic fields, radiation, and outflow feedback}",
      journal = {\mnras},
         year = 2021,
        month = oct,
       volume = {507},
       number = {2},
        pages = {2448-2467},
          doi = {10.1093/mnras/stab2338},
archivePrefix = {arXiv},
       eprint = {2106.06521},
 primaryClass = {astro-ph.GA},
       adsurl = {https://ui.adsabs.harvard.edu/abs/2021MNRAS.507.2448M}
}

@INPROCEEDINGS{1996ASPC...97..118M,
       author = {{Magalhaes}, A.~M. and {Rodrigues}, C.~V. and {Margoniner}, V.~E. and {Pereyra}, A. and {Heathcote}, S.},
        title = "{High Precision CCD Imaging Polarimetry}",
    booktitle = {Polarimetry of the Interstellar Medium},
         year = 1996,
       editor = {{Roberge}, Wayne G. and {Whittet}, Doug C.~B.},
       series = {Astronomical Society of the Pacific Conference Series},
       volume = {97},
        month = jan,
        pages = {118},
       adsurl = {https://ui.adsabs.harvard.edu/abs/1996ASPC...97..118M}
}

@ARTICLE{2009ApJS..182..143M,
       author = {{Matthews}, Brenda C. and {McPhee}, Christie A. and {Fissel}, Laura M. and {Curran}, Rachel L.},
        title = "{The Legacy of SCUPOL: 850 {\ensuremath{\mu}}m Imaging Polarimetry from 1997 to 2005}",
      journal = {\apjs},
         year = 2009,
        month = may,
       volume = {182},
       number = {1},
        pages = {143-204},
          doi = {10.1088/0067-0049/182/1/143},
       adsurl = {https://ui.adsabs.harvard.edu/abs/2009ApJS..182..143M}
}

@ARTICLE{2018ARA&A..56...41M,
       author = {{Motte}, Fr{\'e}d{\'e}rique and {Bontemps}, Sylvain and {Louvet}, Fabien},
        title = "{High-Mass Star and Massive Cluster Formation in the Milky Way}",
      journal = {\araa},
         year = 2018,
        month = sep,
       volume = {56},
        pages = {41-82},
          doi = {10.1146/annurev-astro-091916-055235},
archivePrefix = {arXiv},
       eprint = {1706.00118},
 primaryClass = {astro-ph.GA},
       adsurl = {https://ui.adsabs.harvard.edu/abs/2018ARA&A..56...41M}
}

@ARTICLE{1976ApJ...206..753M,
       author = {{Mouschovias}, T. Ch.},
        title = "{Nonhomologous contraction and equilibria of self-gravitating, magnetic interstellar clouds embedded in an intercloud medium: star formation. I. Formulation of the problem and method of solution.}",
      journal = {\apj},
         year = 1976,
        month = jun,
       volume = {206},
        pages = {753-767},
          doi = {10.1086/154436},
       adsurl = {https://ui.adsabs.harvard.edu/abs/1976ApJ...206..753M}
}

@ARTICLE{1976ApJ...207..141M,
       author = {{Mouschovias}, T.~C.},
        title = "{Nonhomologous contraction and equilibria of self-gravitating, magnetic interstellar clouds embedded in an intercloud medium: star formation. II. Results.}",
      journal = {\apj},
         year = 1976,
        month = jul,
       volume = {207},
        pages = {141-158},
          doi = {10.1086/154478},
       adsurl = {https://ui.adsabs.harvard.edu/abs/1976ApJ...207..141M}
}

@ARTICLE{1978PASJ...30..671N,
       author = {{Nakano}, T. and {Nakamura}, T.},
        title = "{Gravitational Instability of Magnetized Gaseous Disks 6}",
      journal = {\pasj},
         year = 1978,
        month = jan,
       volume = {30},
        pages = {671-680},
       adsurl = {https://ui.adsabs.harvard.edu/abs/1978PASJ...30..671N}
}

@ARTICLE{2023ApJ...953...66N,
       author = {{Ngoc}, Nguyen Bich and {Diep}, Pham Ngoc and {Hoang}, Thiem and {Tram}, Le Ngoc and {Giang}, Nguyen Chau and {L{\^e}}, Ng{\^a}n and {Hoang}, Thuong D. and {Phuong}, Nguyen Thi and {Khang}, Nguyen Minh and {Nguyen}, Dieu D. and {Truong}, Bao},
        title = "{B-fields and Dust in Interstellar Filaments Using Dust Polarization (BALLAD-POL). I. The Massive Filament G11.11-0.12 Observed by SOFIA/HAWC+}",
      journal = {\apj},
         year = 2023,
        month = aug,
       volume = {953},
       number = {1},
          eid = {66},
        pages = {66},
          doi = {10.3847/1538-4357/acdb6e},
archivePrefix = {arXiv},
       eprint = {2302.10543},
 primaryClass = {astro-ph.GA},
       adsurl = {https://ui.adsabs.harvard.edu/abs/2023ApJ...953...66N}
}

@ARTICLE{2025A&A...701A.219N,
       author = {{Nucara}, Alice and {Traficante}, Alessio and {Lebreuilly}, Ugo and {Tung}, Ngo-Duy and {Molinari}, Sergio and {Hennebelle}, Patrick and {Testi}, Leonardo and {Klessen}, Ralf S. and {Pelkonen}, Veli-Matti and {Avison}, Adam and {Benedettini}, Milena and {Coletta}, Alessandro and {De Angelis}, Fabrizio and {Elia}, Davide and {Fuller}, Gary A. and {Jones}, Bethany M. and {Mercimek}, Seyma and {Mininni}, Chiara and {Pezzuto}, Stefania and {Pillai}, Thushara and {Roccatagliata}, Veronica and {Schisano}, Eugenio and {Soler}, Juan D. and {Suin}, Paolo and {Toci}, Claudia and {Walker}, Daniel},
        title = "{The Rosetta Stone project: III. ALMA synthetic observations of fragmentation in high-mass star-forming clumps}",
      journal = {\aap},
         year = 2025,
        month = sep,
       volume = {701},
          eid = {A219},
        pages = {A219},
          doi = {10.1051/0004-6361/202554775},
archivePrefix = {arXiv},
       eprint = {2507.11032},
 primaryClass = {astro-ph.SR},
       adsurl = {https://ui.adsabs.harvard.edu/abs/2025A&A...701A.219N}
}

@ARTICLE{2017ApJ...847..104O,
       author = {{Offner}, Stella S.~R. and {Chaban}, Jonah},
        title = "{Impact of Protostellar Outflows on Turbulence and Star Formation Efficiency in Magnetized Dense Cores}",
      journal = {\apj},
         year = 2017,
        month = oct,
       volume = {847},
       number = {2},
          eid = {104},
        pages = {104},
          doi = {10.3847/1538-4357/aa8996},
archivePrefix = {arXiv},
       eprint = {1709.01086},
 primaryClass = {astro-ph.GA},
       adsurl = {https://ui.adsabs.harvard.edu/abs/2017ApJ...847..104O}
}

@ARTICLE{2021ApJ...912..159P,
       author = {{Palau}, Aina and {Zhang}, Qizhou and {Girart}, Josep M. and {Liu}, Junhao and {Rao}, Ramprasad and {Koch}, Patrick M. and {Estalella}, Robert and {Chen}, Huei-Ru Vivien and {Liu}, Hauyu Baobab and {Qiu}, Keping and {Li}, Zhi-Yun and {Zapata}, Luis A. and {Bontemps}, Sylvain and {Ho}, Paul T.~P. and {Beuther}, Henrik and {Ching}, Tao-Chung and {Shinnaga}, Hiroko and {Ahmadi}, Aida},
        title = "{Does the Magnetic Field Suppress Fragmentation in Massive Dense Cores?}",
      journal = {\apj},
         year = 2021,
        month = may,
       volume = {912},
       number = {2},
          eid = {159},
        pages = {159},
          doi = {10.3847/1538-4357/abee1e},
archivePrefix = {arXiv},
       eprint = {2010.12099},
 primaryClass = {astro-ph.GA},
       adsurl = {https://ui.adsabs.harvard.edu/abs/2021ApJ...912..159P}
}

@INPROCEEDINGS{2023ASPC..534..193P,
       author = {{Pattle}, K. and {Fissel}, L. and {Tahani}, M. and {Liu}, T. and {Ntormousi}, E.},
        title = "{Magnetic Fields in Star Formation: from Clouds to Cores}",
    booktitle = {Protostars and Planets VII},
         year = 2023,
       editor = {{Inutsuka}, S. and {Aikawa}, Y. and {Muto}, T. and {Tomida}, K. and {Tamura}, M.},
       series = {Astronomical Society of the Pacific Conference Series},
       volume = {534},
        month = jul,
        pages = {193},
          doi = {10.48550/arXiv.2203.11179},
archivePrefix = {arXiv},
       eprint = {2203.11179},
 primaryClass = {astro-ph.GA},
       adsurl = {https://ui.adsabs.harvard.edu/abs/2023ASPC..534..193P}
}

@ARTICLE{2011ApJ...729...72P,
       author = {{Peters}, Thomas and {Banerjee}, Robi and {Klessen}, Ralf S. and {Mac Low}, Mordecai-Mark},
        title = "{The Interplay of Magnetic Fields, Fragmentation, and Ionization Feedback in High-mass Star Formation}",
      journal = {\apj},
         year = 2011,
        month = mar,
       volume = {729},
       number = {1},
          eid = {72},
        pages = {72},
          doi = {10.1088/0004-637X/729/1/72},
archivePrefix = {arXiv},
       eprint = {1010.5905},
 primaryClass = {astro-ph.SR},
       adsurl = {https://ui.adsabs.harvard.edu/abs/2011ApJ...729...72P}
}

@ARTICLE{2006A&A...447..929P,
       author = {{Pillai}, T. and {Wyrowski}, F. and {Menten}, K.~M. and {Kr{\"u}gel}, E.},
        title = "{High mass star formation in the infrared dark cloud G11.11-0.12}",
      journal = {\aap},
         year = 2006,
        month = mar,
       volume = {447},
       number = {3},
        pages = {929-936},
          doi = {10.1051/0004-6361:20042145},
archivePrefix = {arXiv},
       eprint = {astro-ph/0510622},
 primaryClass = {astro-ph},
       adsurl = {https://ui.adsabs.harvard.edu/abs/2006A&A...447..929P}
}

@ARTICLE{2006A&A...450..569P,
       author = {{Pillai}, T. and {Wyrowski}, F. and {Carey}, S.~J. and {Menten}, K.~M.},
        title = "{Ammonia in infrared dark clouds}",
      journal = {\aap},
         year = 2006,
        month = may,
       volume = {450},
       number = {2},
        pages = {569-583},
          doi = {10.1051/0004-6361:20054128},
archivePrefix = {arXiv},
       eprint = {astro-ph/0601078},
 primaryClass = {astro-ph},
       adsurl = {https://ui.adsabs.harvard.edu/abs/2006A&A...450..569P}
}

@ARTICLE{2015ApJ...799...74P,
       author = {{Pillai}, T. and {Kauffmann}, J. and {Tan}, J.~C. and {Goldsmith}, P.~F. and {Carey}, S.~J. and {Menten}, K.~M.},
        title = "{Magnetic Fields in High-mass Infrared Dark Clouds}",
      journal = {\apj},
         year = 2015,
        month = jan,
       volume = {799},
       number = {1},
          eid = {74},
        pages = {74},
          doi = {10.1088/0004-637X/799/1/74},
archivePrefix = {arXiv},
       eprint = {1410.7390},
 primaryClass = {astro-ph.GA},
       adsurl = {https://ui.adsabs.harvard.edu/abs/2015ApJ...799...74P}
}

@ARTICLE{2020NatAs...4.1195P,
       author = {{Pillai}, Thushara G.~S. and {Clemens}, Dan P. and {Reissl}, Stefan and {Myers}, Philip C. and {Kauffmann}, Jens and {Lopez-Rodriguez}, Enrique and {Alves}, F.~O. and {Franco}, G.~A.~P. and {Henshaw}, Jonathan and {Menten}, Karl M. and {Nakamura}, Fumitaka and {Seifried}, Daniel and {Sugitani}, Koji and {Wiesemeyer}, Helmut},
        title = "{Magnetized filamentary gas flows feeding the young embedded cluster in Serpens South}",
      journal = {Nature Astronomy},
         year = 2020,
        month = jan,
       volume = {4},
        pages = {1195-1201},
          doi = {10.1038/s41550-020-1172-6},
archivePrefix = {arXiv},
       eprint = {2009.14100},
 primaryClass = {astro-ph.GA},
       adsurl = {https://ui.adsabs.harvard.edu/abs/2020NatAs...4.1195P}
}

@ARTICLE{2016A&A...586A.138P,
       author = {{Planck Collaboration} and {Ade}, P.~A.~R. and {Aghanim}, N. and {Alves}, M.~I.~R. and {Arnaud}, M. and {Arzoumanian}, D. and {Ashdown}, M. and {Aumont}, J. and {Baccigalupi}, C. and {Banday}, A.~J. and {Barreiro}, R.~B. and {Bartolo}, N. and {Battaner}, E. and {Benabed}, K. and {Beno{\^\i}t}, A. and {Benoit-L{\'e}vy}, A. and {Bernard}, J.-P. and {Bersanelli}, M. and {Bielewicz}, P. and {Bock}, J.~J. and {Bonavera}, L. and {Bond}, J.~R. and {Borrill}, J. and {Bouchet}, F.~R. and {Boulanger}, F. and {Bracco}, A. and {Burigana}, C. and {Calabrese}, E. and {Cardoso}, J.-F. and {Catalano}, A. and {Chiang}, H.~C. and {Christensen}, P.~R. and {Colombo}, L.~P.~L. and {Combet}, C. and {Couchot}, F. and {Crill}, B.~P. and {Curto}, A. and {Cuttaia}, F. and {Danese}, L. and {Davies}, R.~D. and {Davis}, R.~J. and {de Bernardis}, P. and {de Rosa}, A. and {de Zotti}, G. and {Delabrouille}, J. and {Dickinson}, C. and {Diego}, J.~M. and {Dole}, H. and {Donzelli}, S. and {Dor{\'e}}, O. and {Douspis}, M. and {Ducout}, A. and {Dupac}, X. and {Efstathiou}, G. and {Elsner}, F. and {En{\ss}lin}, T.~A. and {Eriksen}, H.~K. and {Falceta-Gon{\c{c}}alves}, D. and {Falgarone}, E. and {Ferri{\`e}re}, K. and {Finelli}, F. and {Forni}, O. and {Frailis}, M. and {Fraisse}, A.~A. and {Franceschi}, E. and {Frejsel}, A. and {Galeotta}, S. and {Galli}, S. and {Ganga}, K. and {Ghosh}, T. and {Giard}, M. and {Gjerl{\o}w}, E. and {Gonz{\'a}lez-Nuevo}, J. and {G{\'o}rski}, K.~M. and {Gregorio}, A. and {Gruppuso}, A. and {Gudmundsson}, J.~E. and {Guillet}, V. and {Harrison}, D.~L. and {Helou}, G. and {Hennebelle}, P. and {Henrot-Versill{\'e}}, S. and {Hern{\'a}ndez-Monteagudo}, C. and {Herranz}, D. and {Hildebrandt}, S.~R. and {Hivon}, E. and {Holmes}, W.~A. and {Hornstrup}, A. and {Huffenberger}, K.~M. and {Hurier}, G. and {Jaffe}, A.~H. and {Jaffe}, T.~R. and {Jones}, W.~C. and {Juvela}, M. and {Keih{\"a}nen}, E. and {Keskitalo}, R. and {Kisner}, T.~S. and {Knoche}, J. and {Kunz}, M. and {Kurki-Suonio}, H. and {Lagache}, G. and {Lamarre}, J.-M. and {Lasenby}, A. and {Lattanzi}, M. and {Lawrence}, C.~R. and {Leonardi}, R. and {Levrier}, F. and {Liguori}, M. and {Lilje}, P.~B. and {Linden-V{\o}rnle}, M. and {L{\'o}pez-Caniego}, M. and {Lubin}, P.~M. and {Mac{\'\i}as-P{\'e}rez}, J.~F. and {Maino}, D. and {Mandolesi}, N. and {Mangilli}, A. and {Maris}, M. and {Martin}, P.~G. and {Mart{\'\i}nez-Gonz{\'a}lez}, E. and {Masi}, S. and {Matarrese}, S. and {Melchiorri}, A. and {Mendes}, L. and {Mennella}, A. and {Migliaccio}, M. and {Miville-Desch{\^e}nes}, M.-A. and {Moneti}, A. and {Montier}, L. and {Morgante}, G. and {Mortlock}, D. and {Munshi}, D. and {Murphy}, J.~A. and {Naselsky}, P. and {Nati}, F. and {Netterfield}, C.~B. and {Noviello}, F. and {Novikov}, D. and {Novikov}, I. and {Oppermann}, N. and {Oxborrow}, C.~A. and {Pagano}, L. and {Pajot}, F. and {Paladini}, R. and {Paoletti}, D. and {Pasian}, F. and {Perotto}, L. and {Pettorino}, V. and {Piacentini}, F. and {Piat}, M. and {Pierpaoli}, E. and {Pietrobon}, D. and {Plaszczynski}, S. and {Pointecouteau}, E. and {Polenta}, G. and {Ponthieu}, N. and {Pratt}, G.~W. and {Prunet}, S. and {Puget}, J.-L. and {Rachen}, J.~P. and {Reinecke}, M. and {Remazeilles}, M. and {Renault}, C. and {Renzi}, A. and {Ristorcelli}, I. and {Rocha}, G. and {Rossetti}, M. and {Roudier}, G. and {Rubi{\~n}o-Mart{\'\i}n}, J.~A. and {Rusholme}, B. and {Sandri}, M. and {Santos}, D. and {Savelainen}, M. and {Savini}, G. and {Scott}, D. and {Soler}, J.~D. and {Stolyarov}, V. and {Sudiwala}, R. and {Sutton}, D. and {Suur-Uski}, A.-S. and {Sygnet}, J.-F. and {Tauber}, J.~A. and {Terenzi}, L. and {Toffolatti}, L. and {Tomasi}, M. and {Tristram}, M. and {Tucci}, M. and {Umana}, G. and {Valenziano}, L. and {Valiviita}, J. and {Van Tent}, B. and {Vielva}, P. and {Villa}, F. and {Wade}, L.~A. and {Wandelt}, B.~D. and {Wehus}, I.~K. and {Ysard}, N. and {Yvon}, D. and {Zonca}, A.},
        title = "{Planck intermediate results. XXXV. Probing the role of the magnetic field in the formation of structure in molecular clouds}",
      journal = {\aap},
         year = 2016,
        month = feb,
       volume = {586},
          eid = {A138},
        pages = {A138},
          doi = {10.1051/0004-6361/201525896},
archivePrefix = {arXiv},
       eprint = {1502.04123},
 primaryClass = {astro-ph.GA},
       adsurl = {https://ui.adsabs.harvard.edu/abs/2016A&A...586A.138P}
}

@ARTICLE{1993A&A...279..577P,
       author = {{Preibisch}, Th. and {Ossenkopf}, V. and {Yorke}, H.~W. and {Henning}, Th.},
        title = "{The influence of ice-coated grains on protostellar spectra.}",
      journal = {\aap},
         year = 1993,
        month = nov,
       volume = {279},
        pages = {577-588},
       adsurl = {https://ui.adsabs.harvard.edu/abs/1993A&A...279..577P}
}

@ARTICLE{2024MNRAS.528.1460R,
       author = {{Rawat}, Vineet and {Samal}, M.~R. and {Eswaraiah}, Chakali and {Wang}, Jia-Wei and {Elia}, Davide and {Panigrahy}, Sandhyarani and {Zavagno}, A. and {Yadav}, R.~K. and {Walker}, D.~L. and {Jose}, J. and {Ojha}, D.~K. and {Zhang}, C.~P. and {Dutta}, S.},
        title = "{Understanding the relative importance of magnetic field, gravity, and turbulence in star formation at the hub of the giant molecular cloud G148.24+00.41}",
      journal = {\mnras},
         year = 2024,
        month = feb,
       volume = {528},
       number = {2},
        pages = {1460-1475},
          doi = {10.1093/mnras/stae053},
archivePrefix = {arXiv},
       eprint = {2401.05310},
 primaryClass = {astro-ph.GA},
       adsurl = {https://ui.adsabs.harvard.edu/abs/2024MNRAS.528.1460R}
}

@software{2018ascl.soft07001R,
       author = {{Reissl}, S. and {Wolf}, S. and {Brauer}, R.},
        title = "{POLARIS: POLArized RadIation Simulator}",
 howpublished = {Astrophysics Source Code Library, record ascl:1807.001},
         year = 2018,
        month = jul,
          eid = {ascl:1807.001},
archivePrefix = {ascl},
       eprint = {1807.001},
       adsurl = {https://ui.adsabs.harvard.edu/abs/2018ascl.soft07001R}
}

@ARTICLE{2020AJ....160...78R,
       author = {{Rosen}, Anna L. and {Krumholz}, Mark R.},
        title = "{The Role of Outflows, Radiation Pressure, and Magnetic Fields in Massive Star Formation}",
      journal = {\aj},
         year = 2020,
        month = aug,
       volume = {160},
       number = {2},
          eid = {78},
        pages = {78},
          doi = {10.3847/1538-3881/ab9abf},
archivePrefix = {arXiv},
       eprint = {2006.04829},
 primaryClass = {astro-ph.SR},
       adsurl = {https://ui.adsabs.harvard.edu/abs/2020AJ....160...78R}
}

@ARTICLE{2014ApJ...796..130R,
       author = {{Rosero}, V. and {Hofner}, P. and {McCoy}, M. and {Kurtz}, S. and {Menten}, K.~M. and {Wyrowski}, F. and {Araya}, E.~D. and {Loinard}, L. and {Carrasco-Gonz{\'a}lez}, C. and {Rodr{\'\i}guez}, L.~F. and {Cesaroni}, R. and {Ellingsen}, S.~P.},
        title = "{Weak and Compact Radio Emission in Early Massive Star Formation Regions: An Ionized Jet toward G11.11-0.12P1}",
      journal = {\apj},
         year = 2014,
        month = dec,
       volume = {796},
       number = {2},
          eid = {130},
        pages = {130},
          doi = {10.1088/0004-637X/796/2/130},
archivePrefix = {arXiv},
       eprint = {1410.2558},
 primaryClass = {astro-ph.SR},
       adsurl = {https://ui.adsabs.harvard.edu/abs/2014ApJ...796..130R}
}

@ARTICLE{2024ApJ...972L...6S,
       author = {{Saha}, Piyali and {Sanhueza}, Patricio and {Padovani}, Marco and {Girart}, Josep M. and {Cort{\'e}s}, Paulo C. and {Morii}, Kaho and {Liu}, Junhao and {S{\'a}nchez-Monge}, {\'A}. and {Galli}, Daniele and {Basu}, Shantanu and {Koch}, Patrick M. and {Beltr{\'a}n}, Maria T. and {Li}, Shanghuo and {Beuther}, Henrik and {Stephens}, Ian W. and {Nakamura}, Fumitaka and {Zhang}, Qizhou and {Jiao}, Wenyu and {Fern{\'a}ndez-L{\'o}pez}, M. and {Hwang}, Jihye and {Chung}, Eun Jung and {Pattle}, Kate and {Zapata}, Luis A. and {Xu}, Fengwei and {Olguin}, Fernando A. and {Kang}, Ji-hyun and {Karoly}, Janik and {Law}, Chi-Yan and {Wang}, Jia-Wei and {Csengeri}, Timea and {Lu}, Xing and {Cheng}, Yu and {Kim}, Jongsoo and {Choudhury}, Spandan and {Chen}, Huei-Ru Vivien and {Hull}, Charles L.~H.},
        title = "{Magnetic Fields in Massive Star-forming Regions (MagMaR): Unveiling an Hourglass Magnetic Field in G333.46{\textendash}0.16 Using ALMA}",
      journal = {\apjl},
         year = 2024,
        month = sep,
       volume = {972},
       number = {1},
          eid = {L6},
        pages = {L6},
          doi = {10.3847/2041-8213/ad660c},
archivePrefix = {arXiv},
       eprint = {2407.16654},
 primaryClass = {astro-ph.GA},
       adsurl = {https://ui.adsabs.harvard.edu/abs/2024ApJ...972L...6S}
}

@ARTICLE{2021ApJ...915L..10S,
       author = {{Sanhueza}, Patricio and {Girart}, Josep Miquel and {Padovani}, Marco and {Galli}, Daniele and {Hull}, Charles L.~H. and {Zhang}, Qizhou and {Cortes}, Paulo and {Stephens}, Ian W. and {Fern{\'a}ndez-L{\'o}pez}, Manuel and {Jackson}, James M. and {Frau}, Pau and {Kock}, Patrick M. and {Wu}, Benjamin and {Zapata}, Luis A. and {Olguin}, Fernando and {Lu}, Xing and {Silva}, Andrea and {Tang}, Ya-Wen and {Sakai}, Takeshi and {Guzm{\'a}n}, Andr{\'e}s E. and {Tatematsu}, Ken'ichi and {Nakamura}, Fumitaka and {Chen}, Huei-Ru Vivien},
        title = "{Gravity-driven Magnetic Field at  1000 au Scales in High-mass Star Formation}",
      journal = {\apjl},
         year = 2021,
        month = jul,
       volume = {915},
       number = {1},
          eid = {L10},
        pages = {L10},
          doi = {10.3847/2041-8213/ac081c},
archivePrefix = {arXiv},
       eprint = {2106.03866},
 primaryClass = {astro-ph.GA},
       adsurl = {https://ui.adsabs.harvard.edu/abs/2021ApJ...915L..10S}
}

@ARTICLE{2020MNRAS.492.5420S,
       author = {{Schisano}, Eugenio and {Molinari}, S. and {Elia}, D. and {Benedettini}, M. and {Olmi}, L. and {Pezzuto}, S. and {Traficante}, A. and {Brescia}, M. and {Cavuoti}, S. and {di Giorgio}, A.~M. and {Liu}, S.~J. and {Moore}, T.~J.~T. and {Noriega-Crespo}, A. and {Riccio}, G. and {Baldeschi}, A. and {Becciani}, U. and {Peretto}, N. and {Merello}, M. and {Vitello}, F. and {Zavagno}, A. and {Beltr{\'a}n}, M.~T. and {Cambr{\'e}sy}, L. and {Eden}, D.~J. and {Li Causi}, G. and {Molinaro}, M. and {Palmeirim}, P. and {Sciacca}, E. and {Testi}, L. and {Umana}, G. and {Whitworth}, A.~P.},
        title = "{The Hi-GAL catalogue of dusty filamentary structures in the Galactic plane}",
      journal = {\mnras},
         year = 2020,
        month = mar,
       volume = {492},
       number = {4},
        pages = {5420-5456},
          doi = {10.1093/mnras/stz3466},
archivePrefix = {arXiv},
       eprint = {1912.04020},
 primaryClass = {astro-ph.GA},
       adsurl = {https://ui.adsabs.harvard.edu/abs/2020MNRAS.492.5420S}
}

@ARTICLE{2020MNRAS.497.4196S,
       author = {{Seifried}, D. and {Walch}, S. and {Weis}, M. and {Reissl}, S. and {Soler}, J.~D. and {Klessen}, R.~S. and {Joshi}, P.~R.},
        title = "{From parallel to perpendicular - On the orientation of magnetic fields in molecular clouds}",
      journal = {\mnras},
         year = 2020,
        month = oct,
       volume = {497},
       number = {4},
        pages = {4196-4212},
          doi = {10.1093/mnras/staa2231},
archivePrefix = {arXiv},
       eprint = {2003.00017},
 primaryClass = {astro-ph.GA},
       adsurl = {https://ui.adsabs.harvard.edu/abs/2020MNRAS.497.4196S}
}

@ARTICLE{2006AJ....131.1163S,
       author = {{Skrutskie}, M.~F. and {Cutri}, R.~M. and {Stiening}, R. and {Weinberg}, M.~D. and {Schneider}, S. and {Carpenter}, J.~M. and {Beichman}, C. and {Capps}, R. and {Chester}, T. and {Elias}, J. and {Huchra}, J. and {Liebert}, J. and {Lonsdale}, C. and {Monet}, D.~G. and {Price}, S. and {Seitzer}, P. and {Jarrett}, T. and {Kirkpatrick}, J.~D. and {Gizis}, J.~E. and {Howard}, E. and {Evans}, T. and {Fowler}, J. and {Fullmer}, L. and {Hurt}, R. and {Light}, R. and {Kopan}, E.~L. and {Marsh}, K.~A. and {McCallon}, H.~L. and {Tam}, R. and {Van Dyk}, S. and {Wheelock}, S.},
        title = "{The Two Micron All Sky Survey (2MASS)}",
      journal = {\aj},
         year = 2006,
        month = feb,
       volume = {131},
       number = {2},
        pages = {1163-1183},
          doi = {10.1086/498708},
       adsurl = {https://ui.adsabs.harvard.edu/abs/2006AJ....131.1163S}
}

@ARTICLE{2013ApJ...774..128S,
       author = {{Soler}, J.~D. and {Hennebelle}, P. and {Martin}, P.~G. and {Miville-Desch{\^e}nes}, M. -A. and {Netterfield}, C.~B. and {Fissel}, L.~M.},
        title = "{An Imprint of Molecular Cloud Magnetization in the Morphology of the Dust Polarized Emission}",
      journal = {\apj},
         year = 2013,
        month = sep,
       volume = {774},
       number = {2},
          eid = {128},
        pages = {128},
          doi = {10.1088/0004-637X/774/2/128},
archivePrefix = {arXiv},
       eprint = {1303.1830},
 primaryClass = {astro-ph.GA},
       adsurl = {https://ui.adsabs.harvard.edu/abs/2013ApJ...774..128S}
}

@ARTICLE{2025ApJ...995..181S,
       author = {{Stephens}, Ian W. and {Coud{\'e}}, Simon and {Myers}, Philip C. and {Zucker}, Catherine and {Jackson}, James M. and {Andersson}, B.-G. and {Smith}, Rowan and {Soam}, Archana and {Sanhueza}, Patricio and {Hogge}, Taylor and {Smith}, Howard A. and {Novak}, Giles and {Sadavoy}, Sarah and {Pillai}, Thushara and {Li}, Zhi-Yun and {Looney}, Leslie W. and {Sugitani}, Koji and {Guzm{\'a}n}, Andr{\'e}s E. and {Goodman}, Alyssa and {Kusune}, Takayoshi and {Zhang}, Miaomiao and {Karnath}, Nicole and {Marin}, Jessy},
        title = "{Magnetic Fields in the Bones of the Milky Way}",
      journal = {\apj},
         year = 2025,
        month = dec,
       volume = {995},
       number = {2},
          eid = {181},
        pages = {181},
          doi = {10.3847/1538-4357/ae08a8},
archivePrefix = {arXiv},
       eprint = {2510.05933},
 primaryClass = {astro-ph.GA},
       adsurl = {https://ui.adsabs.harvard.edu/abs/2025ApJ...995..181S}
}

@INPROCEEDINGS{2014prpl.conf..149T,
       author = {{Tan}, J.~C. and {Beltr{\'a}n}, M.~T. and {Caselli}, P. and {Fontani}, F. and {Fuente}, A. and {Krumholz}, M.~R. and {McKee}, C.~F. and {Stolte}, A.},
        title = "{Massive Star Formation}",
    booktitle = {Protostars and Planets VI},
         year = 2014,
       editor = {{Beuther}, Henrik and {Klessen}, Ralf S. and {Dullemond}, Cornelis P. and {Henning}, Thomas},
        month = jan,
        pages = {149-172},
          doi = {10.2458/azu_uapress_9780816531240-ch007},
archivePrefix = {arXiv},
       eprint = {1402.0919},
 primaryClass = {astro-ph.GA},
       adsurl = {https://ui.adsabs.harvard.edu/abs/2014prpl.conf..149T}
}

@ARTICLE{2019ApJ...878...10T,
       author = {{Tang}, Ya-Wen and {Koch}, Patrick M. and {Peretto}, Nicolas and {Novak}, Giles and {Duarte-Cabral}, Ana and {Chapman}, Nicholas L. and {Hsieh}, Pei-Ying and {Yen}, Hsi-Wei},
        title = "{Gravity, Magnetic Field, and Turbulence: Relative Importance and Impact on Fragmentation in the Infrared Dark Cloud G34.43+00.24}",
      journal = {\apj},
         year = 2019,
        month = jun,
       volume = {878},
       number = {1},
          eid = {10},
        pages = {10},
          doi = {10.3847/1538-4357/ab1484},
archivePrefix = {arXiv},
       eprint = {1903.12397},
 primaryClass = {astro-ph.GA},
       adsurl = {https://ui.adsabs.harvard.edu/abs/2019ApJ...878...10T}
}

@ARTICLE{2002A&A...385..337T,
       author = {{Teyssier}, R.},
        title = "{Cosmological hydrodynamics with adaptive mesh refinement. A new high resolution code called RAMSES}",
      journal = {\aap},
         year = 2002,
        month = apr,
       volume = {385},
        pages = {337-364},
          doi = {10.1051/0004-6361:20011817},
archivePrefix = {arXiv},
       eprint = {astro-ph/0111367},
 primaryClass = {astro-ph},
       adsurl = {https://ui.adsabs.harvard.edu/abs/2002A&A...385..337T}
}

@ARTICLE{2015A&A...574A.119T,
       author = {{Traficante}, A. and {Fuller}, G.~A. and {Pineda}, J.~E. and {Pezzuto}, S.},
        title = "{Hyper: Hybrid photometry and extraction routine}",
      journal = {\aap},
         year = 2015,
        month = feb,
       volume = {574},
          eid = {A119},
        pages = {A119},
          doi = {10.1051/0004-6361/201323254},
archivePrefix = {arXiv},
       eprint = {1410.7293},
 primaryClass = {astro-ph.IM},
       adsurl = {https://ui.adsabs.harvard.edu/abs/2015A&A...574A.119T}
}

@ARTICLE{2020MNRAS.491.4310T,
       author = {{Traficante}, A. and {Fuller}, G.~A. and {Duarte-Cabral}, A. and {Elia}, D. and {Heyer}, M.~H. and {Molinari}, S. and {Peretto}, N. and {Schisano}, E.},
        title = "{Multiscale dynamics in star-forming regions: the interplay between gravity and turbulence}",
      journal = {\mnras},
         year = 2020,
        month = jan,
       volume = {491},
       number = {3},
        pages = {4310-4324},
          doi = {10.1093/mnras/stz3344},
archivePrefix = {arXiv},
       eprint = {1912.00031},
 primaryClass = {astro-ph.GA},
       adsurl = {https://ui.adsabs.harvard.edu/abs/2020MNRAS.491.4310T}
}

@ARTICLE{2023MNRAS.520.2306T,
       author = {{Traficante}, A. and {Jones}, B.~M. and {Avison}, A. and {Fuller}, G.~A. and {Benedettini}, M. and {Elia}, D. and {Molinari}, S. and {Peretto}, N. and {Pezzuto}, S. and {Pillai}, T. and {Rygl}, K.~L.~J. and {Schisano}, E. and {Smith}, R.~J.},
        title = "{The SQUALO project (Star formation in QUiescent And Luminous Objects) I: clump-fed accretion mechanism in high-mass star-forming objects}",
      journal = {\mnras},
         year = 2023,
        month = apr,
       volume = {520},
       number = {2},
        pages = {2306-2327},
          doi = {10.1093/mnras/stad272},
archivePrefix = {arXiv},
       eprint = {2301.09917},
 primaryClass = {astro-ph.GA},
       adsurl = {https://ui.adsabs.harvard.edu/abs/2023MNRAS.520.2306T}
}

@ARTICLE{2025arXiv250922453T,
       author = {{Traficante}, Alessio and {De Angelis}, Fabrizio and {Nucara}, Alice and {Benedettini}, Milena},
        title = "{Hyper-py: HYbrid Photometry and Extraction Routine in PYthon}",
      journal = {arXiv e-prints},
         year = 2025,
        month = sep,
          eid = {arXiv:2509.22453},
        pages = {arXiv:2509.22453},
          doi = {10.48550/arXiv.2509.22453},
archivePrefix = {arXiv},
       eprint = {2509.22453},
 primaryClass = {astro-ph.IM},
       adsurl = {https://ui.adsabs.harvard.edu/abs/2025arXiv250922453T}
}

@ARTICLE{2025A&A...701A.218T,
       author = {{Tung}, Ngo-Duy and {Traficante}, Alessio and {Lebreuilly}, Ugo and {Nucara}, Alice and {Testi}, Leonardo and {Hennebelle}, Patrick and {Klessen}, Ralf S. and {Molinari}, Sergio and {Pelkonen}, Veli-Matti and {Benedettini}, Milena and {Coletta}, Alessandro and {Elia}, Davide and {Fuller}, Gary A. and {Pezzuto}, Stefania and {Soler}, Juan D. and {Toci}, Claudia},
        title = "{The Rosetta Stone Project: II. The correlation between star formation efficiency and L/M indicator for the evolutionary stages of star-forming clumps in post-processed radiative magnetohydrodynamics simulations}",
      journal = {\aap},
         year = 2025,
        month = sep,
       volume = {701},
          eid = {A218},
        pages = {A218},
          doi = {10.1051/0004-6361/202554773},
archivePrefix = {arXiv},
       eprint = {2507.09936},
 primaryClass = {astro-ph.GA},
       adsurl = {https://ui.adsabs.harvard.edu/abs/2025A&A...701A.218T}
}

@ARTICLE{2018MNRAS.473.1059U,
       author = {{Urquhart}, J.~S. and {K{\"o}nig}, C. and {Giannetti}, A. and {Leurini}, S. and {Moore}, T.~J.~T. and {Eden}, D.~J. and {Pillai}, T. and {Thompson}, M.~A. and {Braiding}, C. and {Burton}, M.~G. and {Csengeri}, T. and {Dempsey}, J.~T. and {Figura}, C. and {Froebrich}, D. and {Menten}, K.~M. and {Schuller}, F. and {Smith}, M.~D. and {Wyrowski}, F.},
        title = "{ATLASGAL - properties of a complete sample of Galactic clumps}",
      journal = {\mnras},
         year = 2018,
        month = jan,
       volume = {473},
       number = {1},
        pages = {1059-1102},
          doi = {10.1093/mnras/stx2258},
archivePrefix = {arXiv},
       eprint = {1709.00392},
 primaryClass = {astro-ph.GA},
       adsurl = {https://ui.adsabs.harvard.edu/abs/2018MNRAS.473.1059U}
}

@ARTICLE{2014MNRAS.439.3275W,
       author = {{Wang}, Ke and {Zhang}, Qizhou and {Testi}, Leonardo and {van der Tak}, Floris and {Wu}, Yuefang and {Zhang}, Huawei and {Pillai}, Thushara and {Wyrowski}, Friedrich and {Carey}, Sean and {Ragan}, Sarah E. and {Henning}, Thomas},
        title = "{Hierarchical fragmentation and differential star formation in the Galactic `Snake': infrared dark cloud G11.11-0.12}",
      journal = {\mnras},
         year = 2014,
        month = apr,
       volume = {439},
       number = {4},
        pages = {3275-3293},
          doi = {10.1093/mnras/stu127},
archivePrefix = {arXiv},
       eprint = {1401.4157},
 primaryClass = {astro-ph.GA},
       adsurl = {https://ui.adsabs.harvard.edu/abs/2014MNRAS.439.3275W}
}

@ARTICLE{2024ApJ...962..136W,
       author = {{Wang}, Jia-Wei and {Koch}, Patrick M. and {Clarke}, Seamus D. and {Fuller}, Gary and {Peretto}, Nicolas and {Tang}, Ya-Wen and {Yen}, Hsi-Wei and {Lai}, Shih-Ping and {Ohashi}, Nagayoshi and {Arzoumanian}, Doris and {Johnstone}, Doug and {Furuya}, Ray and {Inutsuka}, Shu-ichiro and {Lee}, Chang Won and {Ward-Thompson}, Derek and {Le Gouellec}, Valentin J.~M. and {Liu}, Hong-Li and {Fanciullo}, Lapo and {Hwang}, Jihye and {Pattle}, Kate and {Poidevin}, Fr{\'e}d{\'e}rick and {Tahani}, Mehrnoosh and {Onaka}, Takashi and {Rawlings}, Mark G. and {Chung}, Eun Jung and {Liu}, Junhao and {Lyo}, A. -Ran and {Priestley}, Felix and {Hoang}, Thiem and {Tamura}, Motohide and {Berry}, David and {Bastien}, Pierre and {Ching}, Tao-Chung and {Coud{\'e}}, Simon and {Kwon}, Woojin and {Chen}, Mike and {Eswaraiah}, Chakali and {Soam}, Archana and {Hasegawa}, Tetsuo and {Qiu}, Keping and {Bourke}, Tyler L. and {Byun}, Do-Young and {Chen}, Zhiwei and {Chen}, Huei-Ru Vivien and {Chen}, Wen Ping and {Cho}, Jungyeon and {Choi}, Minho and {Choi}, Yunhee and {Choi}, Youngwoo and {Chrysostomou}, Antonio and {Dai}, Sophia and {Di Francesco}, James and {Diep}, Pham Ngoc and {Doi}, Yasuo and {Duan}, Yan and {Duan}, Hao-Yuan and {Eden}, David and {Fiege}, Jason and {Fissel}, Laura M. and {Franzmann}, Erica and {Friberg}, Per and {Friesen}, Rachel and {Gledhill}, Tim and {Graves}, Sarah and {Greaves}, Jane and {Griffin}, Matt and {Gu}, Qilao and {Han}, Ilseung and {Hayashi}, Saeko and {Houde}, Martin and {Inoue}, Tsuyoshi and {Iwasaki}, Kazunari and {Jeong}, Il-Gyo and {K{\"o}nyves}, Vera and {Kang}, Ji-hyun and {Kang}, Miju and {Karoly}, Janik and {Kataoka}, Akimasa and {Kawabata}, Koji and {Khan}, Zacariyya and {Kim}, Mi-Ryang and {Kim}, Kee-Tae and {Kim}, Kyoung Hee and {Kim}, Shinyoung and {Kim}, Jongsoo and {Kim}, Hyosung and {Kim}, Gwanjeong and {Kirchschlager}, Florian and {Kirk}, Jason and {Kobayashi}, Masato I.~N. and {Kusune}, Takayoshi and {Kwon}, Jungmi and {Lacaille}, Kevin and {Law}, Chi-Yan and {Lee}, Sang-Sung and {Lee}, Hyeseung and {Lee}, Jeong-Eun and {Lee}, Chin-Fei and {Li}, Dalei and {Li}, Hua-bai and {Li}, Guangxing and {Li}, Di and {Lin}, Sheng-Jun and {Liu}, Tie and {Liu}, Sheng-Yuan and {Lu}, Xing and {Mairs}, Steve and {Matsumura}, Masafumi and {Matthews}, Brenda and {Moriarty-Schieven}, Gerald and {Nagata}, Tetsuya and {Nakamura}, Fumitaka and {Nakanishi}, Hiroyuki and {Ngoc}, Nguyen Bich and {Park}, Geumsook and {Parsons}, Harriet and {Pyo}, Tae-Soo and {Qian}, Lei and {Rao}, Ramprasad and {Rawlings}, Jonathan and {Retter}, Brendan and {Richer}, John and {Rigby}, Andrew and {Sadavoy}, Sarah and {Saito}, Hiro and {Savini}, Giorgio and {Seta}, Masumichi and {Sharma}, Ekta and {Shimajiri}, Yoshito and {Shinnaga}, Hiroko and {Tang}, Xindi and {Thuong}, Hoang Duc and {Tomisaka}, Kohji and {Tram}, Le Ngoc and {Tsukamoto}, Yusuke and {Viti}, Serena and {Wang}, Hongchi and {Whitworth}, Anthony and {Wu}, Jintai and {Xie}, Jinjin and {Yang}, Meng-Zhe and {Yoo}, Hyunju and {Yuan}, Jinghua and {Yun}, Hyeong-Sik and {Zenko}, Tetsuya and {Zhang}, Chuan-Peng and {Zhang}, Yapeng and {Zhang}, Guoyin and {Zhou}, Jianjun and {Zhu}, Lei and {de Looze}, Ilse and {Andr{\'e}}, Philippe and {Dowell}, C. Darren and {Eyres}, Stewart and {Falle}, Sam and {Robitaille}, Jean-Fran{\c{c}}ois and {van Loo}, Sven},
        title = "{Filamentary Network and Magnetic Field Structures Revealed with BISTRO in the High-mass Star-forming Region NGC 2264: Global Properties and Local Magnetogravitational Configurations}",
      journal = {\apj},
         year = 2024,
        month = feb,
       volume = {962},
       number = {2},
          eid = {136},
        pages = {136},
          doi = {10.3847/1538-4357/ad165b},
archivePrefix = {arXiv},
       eprint = {2401.12728},
 primaryClass = {astro-ph.SR},
       adsurl = {https://ui.adsabs.harvard.edu/abs/2024ApJ...962..136W}
}

@ARTICLE{2006PASP..118.1340V,
       author = {{Vaillancourt}, John E.},
        title = "{Placing Confidence Limits on Polarization Measurements}",
      journal = {\pasp},
         year = 2006,
        month = sep,
       volume = {118},
       number = {847},
        pages = {1340-1343},
          doi = {10.1086/507472},
archivePrefix = {arXiv},
       eprint = {astro-ph/0603110},
 primaryClass = {astro-ph},
       adsurl = {https://ui.adsabs.harvard.edu/abs/2006PASP..118.1340V}
}

@ARTICLE{2014ApJ...792..116Z,
       author = {{Zhang}, Qizhou and {Qiu}, Keping and {Girart}, Josep M. and {Liu}, Hauyu Baobab and {Tang}, Ya-Wen and {Koch}, Patrick M. and {Li}, Zhi-Yun and {Keto}, Eric and {Ho}, Paul T.~P. and {Rao}, Ramprasad and {Lai}, Shih-Ping and {Ching}, Tao-Chung and {Frau}, Pau and {Chen}, How-Huan and {Li}, Hua-Bai and {Padovani}, Marco and {Bontemps}, Sylvain and {Csengeri}, Timea and {Ju{\'a}rez}, Carmen},
        title = "{Magnetic Fields and Massive Star Formation}",
      journal = {\apj},
         year = 2014,
        month = sep,
       volume = {792},
       number = {2},
          eid = {116},
        pages = {116},
          doi = {10.1088/0004-637X/792/2/116},
archivePrefix = {arXiv},
       eprint = {1407.3984},
 primaryClass = {astro-ph.GA},
       adsurl = {https://ui.adsabs.harvard.edu/abs/2014ApJ...792..116Z}
}

@ARTICLE{2025ApJ...992..103Z,
       author = {{Zhang}, Qizhou and {Liu}, Junhao and {Zeng}, Lingzhen and {Soler}, J.~D. and {Chen}, Huei-Ru Vivien and {Ching}, Tao-Chung and {Ho}, Paul T.~P. and {Girart}, Josep Miquel and {Koch}, Patrick M. and {Lai}, Shih-Ping and {Li}, Shanghuo and {Li}, Zhi-Yun and {Liu}, Hauyu Baobab and {Qiu}, Keping and {Rao}, Ramprasad},
        title = "{Impact of Gravity on Changing Magnetic Field Orientations in a Sample of Massive Protostellar Clusters Observed with ALMA}",
      journal = {\apj},
         year = 2025,
        month = oct,
       volume = {992},
       number = {1},
          eid = {103},
        pages = {103},
          doi = {10.3847/1538-4357/adfdcb},
archivePrefix = {arXiv},
       eprint = {2508.18538},
 primaryClass = {astro-ph.GA},
       adsurl = {https://ui.adsabs.harvard.edu/abs/2025ApJ...992..103Z}
}

@ARTICLE{Rieke1985,
       author = {{Rieke}, G.~H. and {Lebofsky}, M.~J.},
        title = "{The interstellar extinction law from 1 to 13 microns.}",
      journal = {\apj},
         year = 1985,
        month = jan,
       volume = {288},
        pages = {618-621},
          doi = {10.1086/162827},
       adsurl = {https://ui.adsabs.harvard.edu/abs/1985ApJ...288..618R}
}

@ARTICLE{Harper2018,
       author = {{Harper}, Doyal A. and {Runyan}, Marcus C. and {Dowell}, C. Darren and {Wirth}, C. Jesse and {Amato}, Michael and {Ames}, Troy and {Amiri}, Mandana and {Banks}, Stuart and {Bartels}, Arlin and {Benford}, Dominic J. and {Berthoud}, Marc and {Buchanan}, Ernest and {Casey}, Sean and {Chapman}, Nicholas L. and {Chuss}, David T. and {Cook}, Brant and {Derro}, Rebecca and {Dotson}, Jessie L. and {Evans}, Rhodri and {Fixsen}, Dale and {Gatley}, Ian and {Guerra}, Jordan A. and {Halpern}, Mark and {Hamilton}, Ryan T. and {Hamlin}, Louise A. and {Hansen}, Christopher J. and {Heimsath}, Stephen and {Hermida}, Alfonso and {Hilton}, Gene C. and {Hirsch}, Robert and {Hollister}, Matthew I. and {Hostetter}, Carl F. and {Irwin}, Kent and {Jhabvala}, Christine A. and {Jhabvala}, Murzban and {Kastner}, Joel and {Kov{\'a}cs}, Attila and {Lin}, Sean and {Loewenstein}, Robert F. and {Looney}, Leslie W. and {Lopez-Rodriguez}, Enrique and {Maher}, Stephen F. and {Michail}, Joseph M. and {Miller}, Timothy M. and {Moseley}, S. Harvey and {Novak}, Giles and {Pernic}, Robert J. and {Rennick}, Timothy and {Rhody}, Harvey and {Sandberg}, Eric and {Sandford}, Dale and {Santos}, Fabio Pereira and {Shafer}, Rick and {Sharp}, Elmer H. and {Shirron}, Peter and {Siah}, Javad and {Silverberg}, Robert and {Sparr}, Leroy M. and {Spotz}, Robert and {Staguhn}, Johannes G. and {Toorian}, Armen S. and {Towey}, Shannon and {Tuttle}, Jim and {Vaillancourt}, John and {Voellmer}, George and {Volpert}, Carolyn G. and {Wang}, Shu-I. and {Wollack}, Edward J.},
        title = "{HAWC+, the Far-Infrared Camera and Polarimeter for SOFIA}",
      journal = {Journal of Astronomical Instrumentation},
         year = 2018,
        month = jan,
       volume = {7},
       number = {4},
          eid = {1840008-1025},
        pages = {1840008-1025},
          doi = {10.1142/S2251171718400081},
       adsurl = {https://ui.adsabs.harvard.edu/abs/2018JAI.....740008H}
}

@ARTICLE{Coude2026,
       author = {{Coud{\'e}}, Simon and {Stephens}, Ian W. and {Myers}, Philip C. and {Karnath}, Nicole and {Smith}, Howard A. and {Guzm{\'a}n}, Andr{\'e}s E. and {Marin}, Jessy and {Zucker}, Catherine and {Andersson}, B.-G. and {Li}, Zhi-Yun and {Looney}, Leslie W. and {Novak}, Giles and {Pillai}, Thushara G.~S. and {Sadavoy}, Sarah I. and {Sanhueza}, Patricio and {Soam}, Archana},
        title = "{FIELDMAPS Data Release: Far-infrared Polarization in the ``Bones'' of the Milky Way}",
      journal = {\apjs},
         year = 2026,
        month = jan,
       volume = {282},
       number = {1},
          eid = {2},
        pages = {2},
          doi = {10.3847/1538-4365/ae0e61},
archivePrefix = {arXiv},
       eprint = {2509.25832},
 primaryClass = {astro-ph.GA},
       adsurl = {https://ui.adsabs.harvard.edu/abs/2026ApJS..282....2C}
}

@ARTICLE{2024ApJ...966..120L,
       author = {{Liu}, Junhao and {Zhang}, Qizhou and {Lin}, Yuxin and {Qiu}, Keping and {Koch}, Patrick M. and {Liu}, Hauyu Baobab and {Li}, Zhi-Yun and {Girart}, Josep Miquel and {Pillai}, Thushara G.~S. and {Li}, Shanghuo and {Chen}, Huei-Ru Vivien and {Ching}, Tao-Chung and {Ho}, Paul T.~P. and {Lai}, Shih-Ping and {Rao}, Ramprasad and {Tang}, Ya-Wen and {Wang}, Ke},
        title = "{Dark Dragon Breaks Magnetic Chain: Dynamical Substructures of IRDC G28.34 Form in Supported Environments}",
      journal = {\apj},
         year = 2024,
        month = may,
       volume = {966},
       number = {1},
          eid = {120},
        pages = {120},
          doi = {10.3847/1538-4357/ad3105},
archivePrefix = {arXiv},
       eprint = {2403.03437},
 primaryClass = {astro-ph.GA},
       adsurl = {https://ui.adsabs.harvard.edu/abs/2024ApJ...966..120L}
}

@ARTICLE{2001ApJ...548..296W,
       author = {{Weingartner}, Joseph C. and {Draine}, B.~T.},
        title = "{Dust Grain-Size Distributions and Extinction in the Milky Way, Large Magellanic Cloud, and Small Magellanic Cloud}",
      journal = {\apj},
         year = 2001,
        month = feb,
       volume = {548},
       number = {1},
        pages = {296-309},
          doi = {10.1086/318651},
archivePrefix = {arXiv},
       eprint = {astro-ph/0008146},
 primaryClass = {astro-ph},
       adsurl = {https://ui.adsabs.harvard.edu/abs/2001ApJ...548..296W}
}

@ARTICLE{1977ApJ...217..425M,
       author = {{Mathis}, J.~S. and {Rumpl}, W. and {Nordsieck}, K.~H.},
        title = "{The size distribution of interstellar grains.}",
      journal = {\apj},
         year = 1977,
        month = oct,
       volume = {217},
        pages = {425-433},
          doi = {10.1086/155591},
       adsurl = {https://ui.adsabs.harvard.edu/abs/1977ApJ...217..425M}
}

\begin{appendix}\label{Sect:Appendix}
\onecolumn
\section{Data overview}\label{sect:Data_overview}

    In this paper we have used a collection of multi-tracer, -wavelength, and -scale datasets. 
    In Table~\ref{tab:overview}, we report an overview of the main details of each dataset.

    \begin{table}[h!]
        \caption{Overview of the properties of the datasets used in this work.}
        \centering
        \begin{tabular}{lccccc}
        \hline
            Dataset & Tracer & Wavelength(s) or Filter(s) & Polarization info & Beam & Equivalent spatial scale \\
        \hline
            OPD-2MASS & Starlight & J, H, K  & \cmark & \xmark & \xmark \\
            SOFIA & Dust & 214\,$\mu$m & \cmark & 18.2$^{\prime\prime}$ &  0.36\,pc \\
            ALMA & Dust &  1.3\,mm & \cmark & 1.27$^{\prime\prime}$ &  0.025\,pc \\
            ALMA Synthetic Observations & Dust &  1.27\,mm & \cmark & 1.3$^{\prime\prime}$ & 0.025\,pc \\
            \hline
            {\it Spitzer} Space Telescope & Dust & (5.8, 8, 24)\,$\mu$m  & \xmark & (2-6)$^{\prime\prime}$ & (0.04-0.12)\,pc \\
            {\it Herschel} & Dust &  250\,$\mu$m  & \xmark & 20$^{\prime\prime}$ & 0.4\,pc \\
            JCMT-SCUBA & Dust &  850\,$\mu$m & \cmark & 20$^{\prime\prime}$ &  0.4\,pc \\
            
        \hline
        \end{tabular}
        \tablefoot{Rows 1-3 correspond to the new datasets presented in this work, row 4 corresponds to the synthetic data produced for this science case, and rows 5-7 correspond to dataset already analyzed in the literature.
        The equivalent spatial scales are computed for a cloud distance of 4.1\,kpc (\citealt{2022ApJS..262...42L}).}
        \label{tab:overview}
    \end{table}

\section{Example of PCA application}\label{sect:PCA_proof_of_concept}

    We estimated the orientation continuum structures in G11 maps by first performing a PCA on the 2D coordinates of the contour points independently for each contour level. 
    Specifically, for each contour, we used the coordinates of its corners (each point of a contour) to compute the centroid and the corresponding centered coordinates, i.e., the positions of the contour points relative to the centroid.
    The ratio between the major and minor axes was also computed to retrieve the aspect ratio of the contour.
    Then we computed the covariance matrix of the centered points and performed its eigen-decomposition to identify the eigenvector with the largest (smallest) eigenvalue, i.e., the major (minor) axis of the contour.
    The orientation of the contour with respect to the north direction was computed by converting the PCA orientation from the map $x$-axis to the astronomical position-angle convention, i.e., by adding 90$^\circ$ to the orientation of the major axis with respect to the $x$-axis.
    With this method, we were able to identify the dominant orientation and the aspect ratio of different emission structures at each contour level. 
    To ensure reliable orientation estimates, we only considered results relative to contours with an aspect ratio (major-to-minor axis ratio) greater than 1.2 and an area larger than half of the beam area. 
    Nearly circular features (aspect ratio\,$<$\,1.2) were excluded as they provide no meaningful orientation. 
    
    For each map, the orientations corresponding to the different contour levels were combined to characterize the overall continuum orientation.
    We computed both the weighted axial mean and weighted axial median of the position angles across contours, with weights corresponding to the normalized flux of the i-th contour, obtained by dividing each flux level by the sum of the fluxes across all contours.
    Since the contours were defined at eight logarithmically spaced levels (see Section~\ref{sec:Multi-scale structure identification and characterization}), the contour-level-based weighting scheme we adopted gave greater importance to the orientations measured at higher flux levels and was motivated by our particular interest toward the brightest and compact features in each map.
    To solve the 180$^\circ$ ambiguity in orientation, caused by the fact that PCA defines orientations on a 360$^\circ$ basis, we used circular statistics.
    Specifically, we determined the weighted circular median as the observed orientation that minimizes the weighted sum of the angular distances to all other orientations.
    By applying this procedure, we assessed the orientation of the main emission features consistently across the available spatial scales.
    For comparison, we report
    both contour-weighted and non-weighted results in Table~\ref{tab:Continuum orientation} to illustrate the effect of the weighting scheme. 
    Given the low-number statistics available for the continuum orientation (we start from eight levels, but as we explained,  we then do not include the orientations of contours with aspect ratio $<1.2$), some differences between the two approaches are expected.
    In our analysis, the weighted and unweighted estimates are generally consistent (see Table~\ref{tab:Continuum orientation}), with the largest difference occurring for the Herschel median orientation.
    
\begin{figure}[h!]
        \centering
        \sidecaption
        \includegraphics[width=13cm]{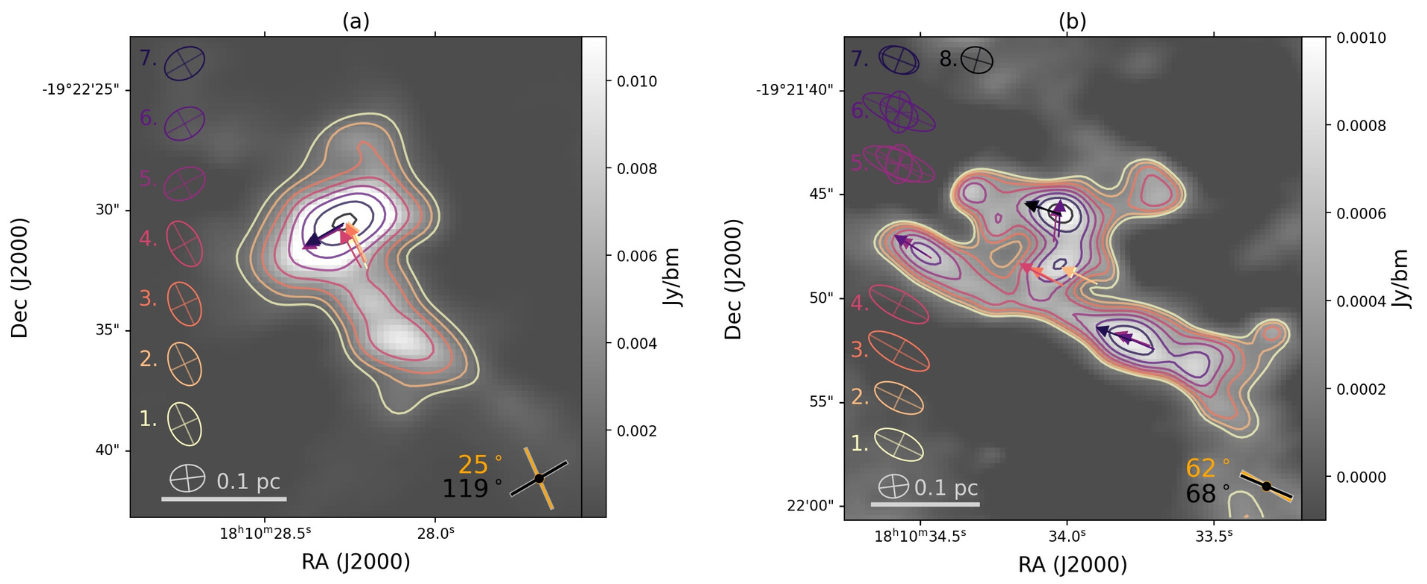}
        \caption{Example of PCA application to our ALMA dataset. The numbered ellipses serve as a representation of the aspect ratio and position angle of the emission area(s) enclosed by the corresponding color-coded contour level.
        The axial median orientations of the inner (outer) contour levels are displayed in black (orange) on the bottom-right corner as a reference. The representative scale of 0.1\,pc and the beams are provided for reference on the bottom left corner}
        \label{fig:PCA_proofofconcept}
    \end{figure}

    In Figure~\ref{fig:PCA_proofofconcept}, we provide an example of the PCA application to our dataset, using P1 and P2 maps as reference.
    Each contour level is associated to a different color of our color map, with lighter colors corresponding to lower contour levels and vice versa.
    For each closed contour enclosing the peaks of emission, we show a representative ellipse with the same aspect ratio and position angle of the contour.
    Toward P1 and P2, we define levels $1$, $2$, $3$ and $4$ as outer contours, since they are continuous contours enclosing the bright emission area in the maps.
    Levels higher than $4$ are defined instead as the inner contours.
    Specifically, levels $5$, $6$, $7$, and $8$ in the P2 map correspond to multiple detached contours exhibiting different orientations.
    The axial median orientations of the inner (outer) contour levels are displayed as a reference as black (orange) vectors on the bottom-right corner.

    \clearpage

    \begin{table}[h!]
        \caption{Continuum orientation statistics.}
        \centering
        \begin{tabular}{lcccccc}
            \hline
            Dataset & Weighted mean & Weighted median & Weighted std & Mean & Median & Std \\
             & ($^\circ$) & ($^\circ$) & ($^\circ$) & ($^\circ$) & ($^\circ$) & ($^\circ$) \\
            \hline
            {\it Herschel} & 38.83 & 50.39 & 17.09  & 37.93 & 22.54 & 16.82 \\
            SOFIA & 48.44 & 49.95 & 12.54  & 48.81 & 49.95 & 10.56 \\
            SCUBA & 39.17 & 37.94 & 27.13  & 37.65 & 38.66 & 25.57 \\
            Large scale & 40.39 & 48.78 & 22.87  & 41.23 & 48.78 & 21.02 \\
            ALMA P1 envelope & 26.42 & 24.90 & 1.93   & 25.75 & 24.89 & 1.72 \\
            ALMA P1 in & 119.33 & 119.07 & 0.69 & 119.10 & 119.07 & 0.71 \\
            ALMA P2 envelope & 62.65 & 61.90 & 1.50   & 62.91 & 64.31 & 1.54 \\
            ALMA P2 in & 61.70 & 68.05 & 26.63  & 59.55 & 67.40 & 28.62 \\
            \hline
        \end{tabular}
        \tablefoot{We provide the contour levels-weighted (columns: 2 - 5) and non-weighted (columns: 6 - 8) statistics.}
        \label{tab:Continuum orientation}
    \end{table}

\section{Hyper-py photometry}\label{sec:Hyper-py photometry}

    The \textit{Hyper-py}\footnote{The software package is publicly available at \url{https://github.com/Alessio-Traficante/hyper-py}.} software package (\citealt{2025arXiv250922453T}) allowed us to perform background-subtracted photometry for the fragments observed with ALMA and to obtain an estimate of their masses using the following equation:      
    \begin{equation}\label{eq:mass}
        M = \frac{S_\nu\, D^2}{ B_\nu(T_\mathrm{dust})\, \kappa_\nu}\,,
    \end{equation} 
    
    \noindent where $S_\nu$ is the integrated flux at the observing frequency, $D$ is the distance to the cloud, $\kappa_\nu$ is the dust opacity, and $B_\nu$($T_\mathrm{dust}$) is the Planck function at the dust temperature $T_\mathrm{dust}$.
    We adopted two values of temperature of the fragments in order to obtain a realistic mass range.
    $T_\mathrm{min, dust}$\,$\sim$\,17\,K was derived from the {\it Herschel} temperature map of G11.
    $T_\mathrm{max, dust}\sim40$\,K has been chosen as upper limit according to previous works on analogous scales (e.g., \citealt{2023MNRAS.520.2306T}, \citealt{2025A&A...701A.219N}).
    We adopted a dust opacity of $\kappa_{1.2\,\mathrm{mm}}=0.005$\,cm$^2$/g  (\citealt{1993A&A...279..577P}), corresponding to thin ice mantles at density $10^4-10^5$\,cm$^{-3}$, and assumed a gas-to-dust ratio of 100.      
    We report the results from the source identification and photometry in Table~\ref{tab:hyperpy}.
        
    The mass estimate indicates that the P1-core structure contains a mass of $M_{min}$\,$\sim$\,41\,M$_\odot$ ($M_{max}$\,$\sim$\,120\,M$_\odot$), where $M_{min}$ is obtained using $T_{\text{max,dust}}$ in Equation~\ref{eq:mass}, and vice versa.
    Combined together, P1-core and P1-south contribute to a total mass of  $M_{min}$\,$\sim$\,65\,M$_\odot$ ($M_{max}$\,$\sim$\,190\,M$_\odot$).
    The mass estimates indicate that the P2 structures contribute to a total mass of  $M_{min}$\,$\sim$\,9\,M$_\odot$ ($M_{max}$\,$\sim$\,25\,M$_\odot$), a much smaller value if compared to the mass estimate across P1.
    Considering that measurements of P1 and P2 clump masses on pc scales yield values on the order of $\sim$\,1000\,M$_\odot$ (\citealt{2010A&A...518L..95H}, \citealt{2017MNRAS.471..100E}), the efficiency of structure formation of the two clumps (defined as the ratio between the total mass in fragments at a given scale and the total clump mass) as retrieved by ALMA is very different. 
    With $\leq$\,12\% structure formation efficiency observed toward P1 compared to the $\leq$\,3\% efficiency for P2.

     \begin{table*}[h!]
        \caption{Results of \textit{Hyper-py} source identification and photometry.}
        \centering
        \begin{tabular}{lcccccccc}
        \hline
        ID & RA & DEC & Peak flux & Flux & $R_1$ & $R_2$ & $M_{min}$ ($T=40$\,K) & $M_{max}$ ($T=17$\,K) \\
         & deg & deg & mJy/bm & mJy & arcsec & arcsec & M$_\odot$ & M$_\odot$\\
        \hline
        P1\_1 & 272.61776 & -19.37512 & 37.490 & 153.300 & 2.536 & 1.902 & 37.516 & 109.959 \\
        P1\_2 & 272.61708 & -19.37651 & 6.961 & 26.660 & 2.536 & 1.988 & 6.524 & 19.123 \\
        P1\_3 & 272.61738 & -19.37623 & 4.387 & 51.780 & 2.536 & 2.536 & 12.672 & 37.141 \\
        P1\_4 & 272.61753 & -19.37409 & 3.703 & 13.970 & 2.536 & 1.902 & 3.419 & 10.020 \\
        P1\_5 & 272.61711 & -19.37726 & 2.919 & 18.910 & 2.536 & 2.047 & 4.628 & 13.564 \\
        \hline
        P2\_1 & 272.64175 & -19.36273 & 1.237 & 7.080 & 2.510 & 2.296 & 1.733 & 5.078 \\
        P2\_2 & 272.64078 & -19.36444 & 1.084 & 4.595 & 2.506 & 2.463 & 1.125 & 3.296 \\
        P2\_3 & 272.64375 & -19.36329 & 1.047 & 3.815 & 2.447 & 2.297 & 0.934 & 2.736 \\
        P2\_4 & 272.63982 & -19.36476 & 0.963 & 7.863 & 2.509 & 2.498 & 1.924 & 5.640 \\
        P2\_5 & 272.64302 & -19.36244 & 0.803 & 0.783 & 2.237 & 2.043 & 0.192 & 0.562 \\
        P2\_6 & 272.64179 & -19.36345 & 0.774 & 3.742 & 2.345 & 2.359 & 0.916 & 2.684 \\
        P2\_7 & 272.64031 & -19.36249 & 0.648 & 1.632 & 2.453 & 2.368 & 0.399 & 1.171 \\
        P2\_8 & 272.64269 & -19.36287 & 0.621 & 1.846 & 2.473 & 2.489 & 0.452 & 1.324 \\
        P2\_9 & 272.64311 & -19.36372 & 0.599 & 1.536 & 2.471 & 2.414 & 0.376 & 1.102 \\
        P2\_10 & 272.64160 & -19.36413 & 0.433 & 0.896 & 2.482 & 1.977 & 0.219 & 0.643 \\
        P2\_11 & 272.64207 & -19.36391 & 0.390 & 1.624 & 2.530 & 2.514 & 0.397 & 1.165 \\
        \hline
        \end{tabular}
        \vspace{3pt}
        \tablefoot{Column 1: Source ID; Columns 2-3: Coordinates (J2000); Column 4: Flux peak; Column 5: Integrated flux within elliptical aperture; Columns 6-7: Semi-axes estimated for the aperture photometry; Columns 8-9: Mass estimates obtained using two temperatures: 40 and 17\,K, respectively.}
        \label{tab:hyperpy}
    \end{table*}

\section{Polarization fraction toward P1 and P2}\label{sec:Pfrac_check}

\begin{figure*}[h!]
        \centering
        \includegraphics[width=\textwidth]{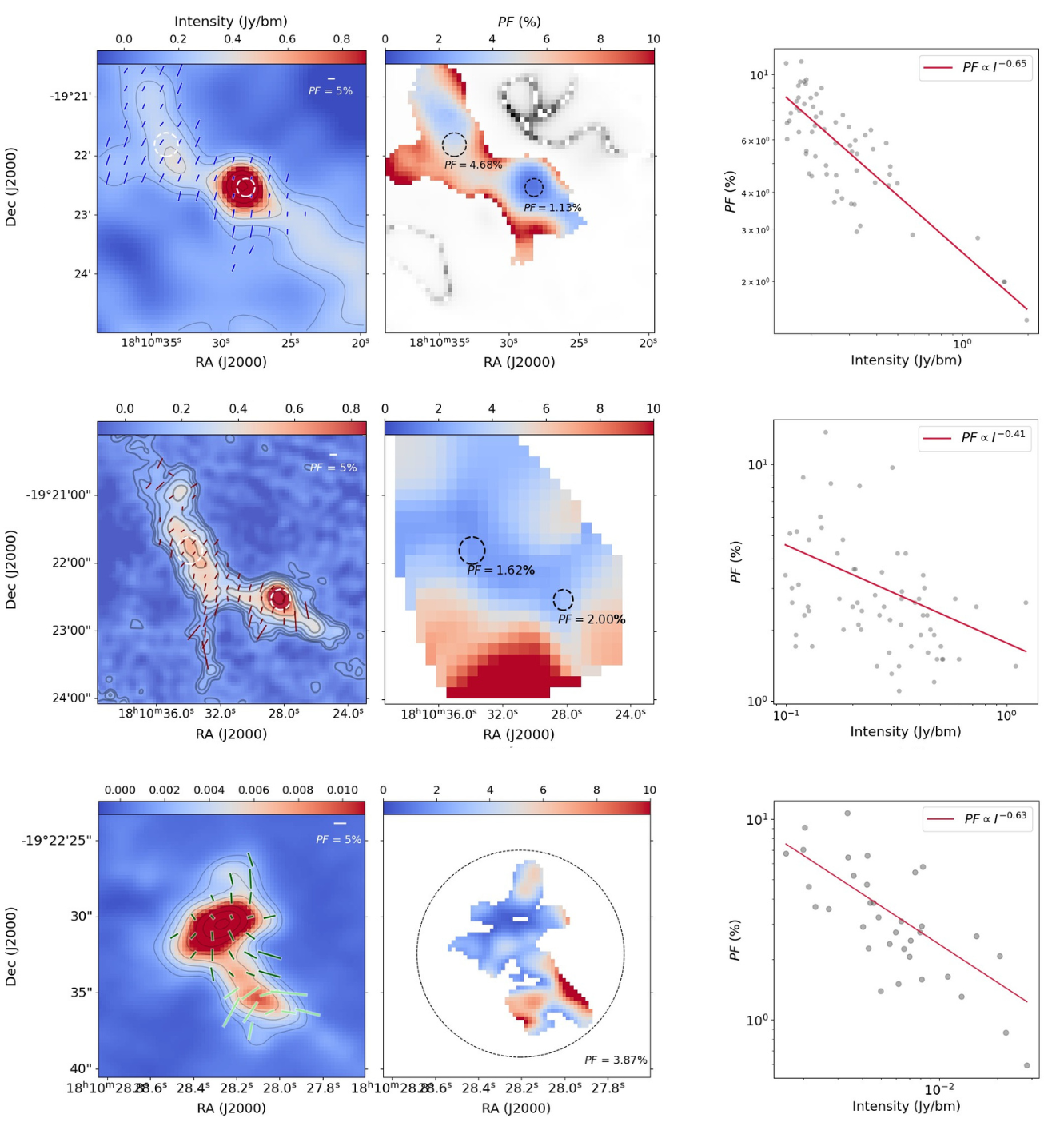}
        \caption{Polarization fraction toward P1 and P2 as derived from SOFIA (top row), SCUBA (center), and ALMA P1 (bottom row) observations. 
        Continuum emission with magnetic field vectors overlaid are displayed for each dataset (left column), together with the relative polarization fraction maps (center) and polarization fraction vs. intensity trends (right column). 
        The red solid lines represent the power-law fit obtained for each dataset.}
        \label{fig:pol_frac_comparison}
    \end{figure*}

    In Figure~\ref{fig:angle_sequence_allscales} we displayed the morphology of the magnetic field across wavelengths using magnetic field vectors of uniform length for plot readability purposes.
    In Figure~\ref{fig:pol_frac_comparison} we provide the polarization fraction maps from dust emission and a version of the relative continuum maps with the length of magnetic field vectors scaled according to the retrieved polarization fraction.

    In Figure~\ref{fig:pol_frac_comparison} (right column) we show how the polarization fraction evolves as a function of the intensity of the emission, also providing a reference power-law fit.
    While for the SOFIA and ALMA dataset we use pixel-by-pixel measurements of Stokes $I$ and polarized intensity, for the ancillary SCUBA data we rely on the value of polarization fraction and reference intensity derived for each polarization vector by \cite{2015ApJ...799...74P}.
    The three datasets show an anti-correlation between polarization fraction and Stokes $I$, commonly referred to as depolarization effect toward bright regions. 
    The strength of this depolarization appears to depend on the observing wavelength, as discussed by \cite{2023ApJ...953...66N}, with power-law exponent in the range $\sim$\,(-0.7 to -0.4).
    However, the power-law index derived from the ALMA data is closer to the value obtained for SOFIA data, suggesting that the fit obtained for the SCUBA data may be less robust because of the larger scatter in polarization fraction in each intensity bin. 
    Consequently, the observed variation of the power-law index with wavelength cannot be uniquely attributed to physical mechanisms such as grain growth or opacity effects.

\section{Impact of the line of sight}\label{sec:Photometric analysis: the impact of the line of sight}

\begin{figure*}[h!]
        \centering
        \includegraphics[width=\linewidth]{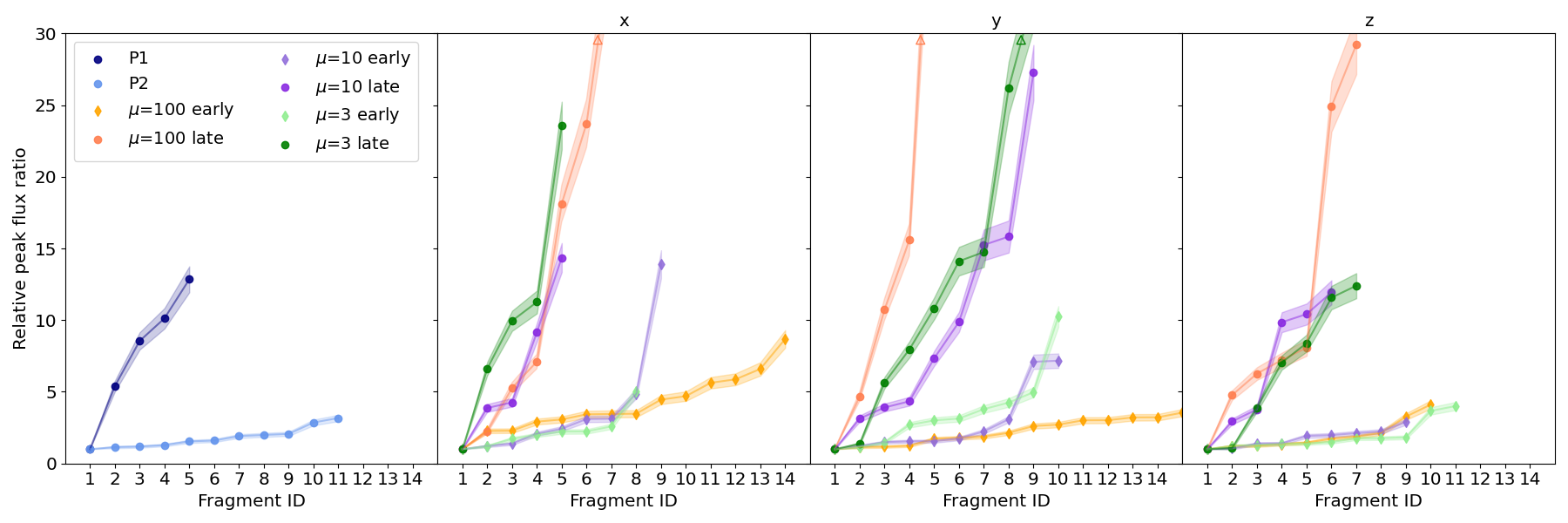}
        \caption{Photometric analysis: the impact of the line of sight. 
        As in Figures~\ref{fig:source_hierarchy} and~\ref{fig:SO_Hyper_flux_comparison}, we display the ratio between the brightest peak and the peak fluxes of individual fragments in each map color-coded by clump magnetization and marker-coded evolutionary stage. 
        The distinction between early and late evolutionary stage trends is robust across the line of sight (i.e., across the $x$, $y$, and $z$ projections), while the hierarchy of magnetization changes.}
        \label{fig:Photometric analysis: the impact of the line of sight}
    \end{figure*}

\begin{figure*}[h!]
        \centering
        \includegraphics[width=0.96\linewidth]{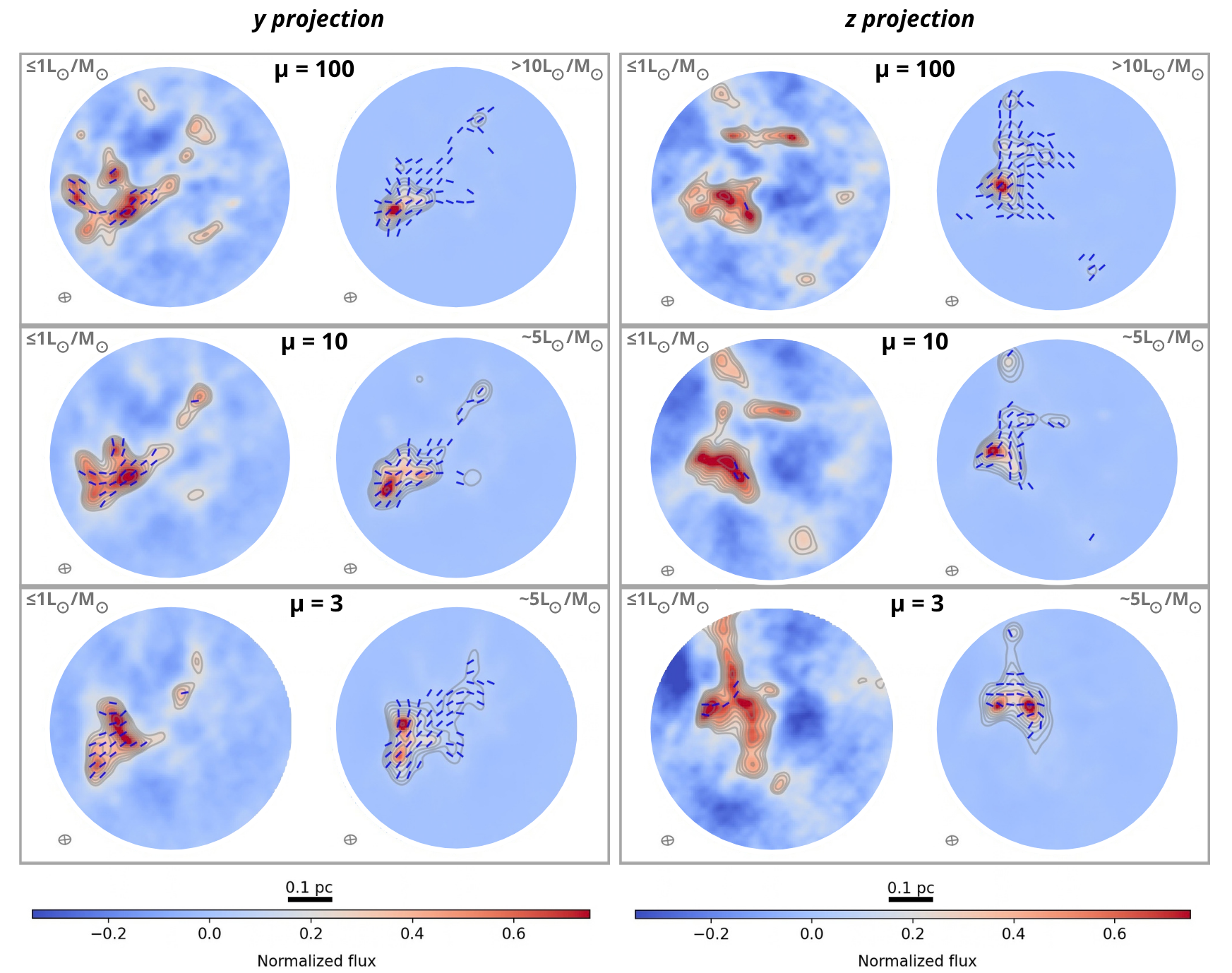}
        \caption{Continuum and polarized dust emission of synthetic observations. 
        The two panels show the results obtained for the $y$ and $z$ projections, complementing the $x$ projection presented in Figure~\ref{fig:synth_obs}.
        The synthetic images are optimized to reproduce the ALMA observations presented in this work
        and reproduce the case of a 1000\,M$_\odot$ clump collapse initialized with  $\mathcal{M}=7$ and $\mu=$\,100,\,10, and 3 (increasing magnetic field strength). 
        For each model we display two distinct evolutionary steps.
        The representative scale of 0.1\,pc and the synthetic beam are provided for reference.}
        \label{fig:synth_obs_yz}
    \end{figure*}

    \noindent To assess the impact of the line of sight on the synthetic observations, we complement the continuum and polarized dust emission results for the $x$ projection presented in Figures~\ref{fig:synth_obs} and~\ref{fig:SO_Hyper_flux_comparison} with the corresponding $y$ and $z$ projections in Figures~\ref{fig:Photometric analysis: the impact of the line of sight} and~\ref{fig:synth_obs_yz}.
    First, we report on the results of the peak flux analysis across the three available projections (see Figure~\ref{fig:Photometric analysis: the impact of the line of sight}). 
    Our findings are consistent across projections: the early stage peak flux trend and the later stage one are never mixed.
    However, our results are not robust when considering the magnetic field dependency of the peak flux hierarchy.
    By changing from the $x$ to the $y$ or $z$ projections, for instance, more peaks are resolved toward the evolved magnetized clump (in dark green), and the relative brightness between the brightest and the second most bright peaks decreases.
    We encourage caution in the interpretation of the observational results, particularly when relating clump properties to fragmentation properties, as some of the derived conclusions might not be robust against projection effects.
    In this specific case, it is also important to stress that this result is derived within the evolutionary framework examined here, in which the evolved $\mu$\,=\,100 model corresponds to a later evolutionary stage with respect to the evolved $\mu$\,=\,3 and 10 models.

    Moreover, we provide a visual representation of how the overall continuum morphology and magnetic field structure change with the adopted viewing angle (see Figure~\ref{fig:synth_obs_yz}). The general considerations discussed for the $x$ projection also apply to the $y$ and $z$ projections. 
    In particular, more compact continuum structures and a more organized projected magnetic field morphology are preferentially associated with the more strongly magnetized clumps (see Figures~\ref{sec:Fragmentation and continuum morphology} and~\ref{sec:Polarization properties and magnetic field morphology}), although their number and detailed distribution changes with the line of sight.

\clearpage
\section{Relative orientation analysis for the synthetic observations}\label{sec:Relative orientation analysis for the synthetic observations}
    
    As in Section \ref{sec:Multi-wavelength and multi-scale polarization data}, we present the polar histograms of magnetic field vectors orientations obtained from our synthetic observations of 1000\,M$_\odot$ clump collapse initialized with $\mathcal{M}=7$ and $\mu=$\,100, 10, and 3.
    These have to be read and interpreted together with the magnetic field and continuum morphology results provided in Section \ref{sec:Comparison with synthetic observations of clump collapse} and displayed in Figure~\ref{fig:synth_obs}, \ref{fig:SO_Hyper_flux_comparison}, and \ref{fig:mu10_20_annotated}.
    The more magnetized the clumps are, the more coherent and consistent with the clump-scale magnetic field orientation the local magnetic field vectors are.
    Specifically, the axial median orientation shifts from almost perpendicular ($\sim$\,45-95$^\circ$) to the clump magnetic field orientation in the quasi-hydrodynamical case, to preferentially parallel ($\sim$\,142-167$^\circ$) in the magnetized cases.
    Moreover, magnetic field vectors are preferentially perpendicular to the dominant local density structures only in the most magnetized case, this behavior drives the scatter observed toward the later stage of $\mu=$\,3 if compared to its early stage distribution.
    
    \begin{figure*}[ht!]
        \centering
        \includegraphics[width=\linewidth]{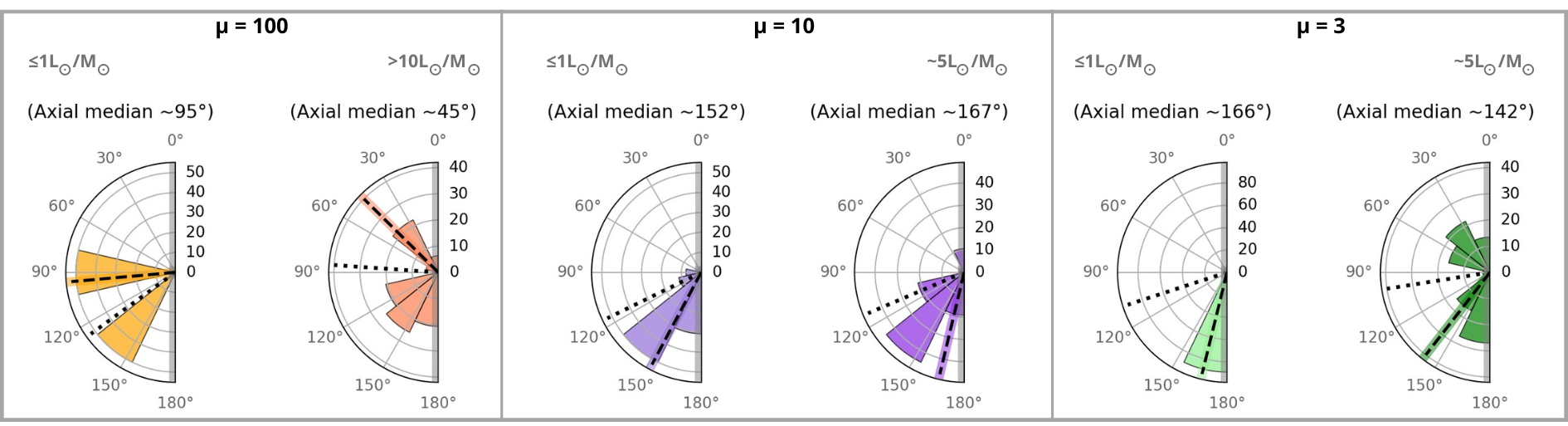}
        \caption{Polar histograms of magnetic field vectors obtained from the synthetic observations of 1000\,M$_\odot$ clump collapse initialized with $\mathcal{M}=7$ and $\mu=$\,100, 10, and 3. 
        As in Figure~\ref{fig:synth_obs}, for each model we display two evolutionary steps. The counts axis provides the percentage of the dataset relative to each bin. Colored dashed lines represent the axial median angles of each dataset, weighted by flux. Black dotted lines represent the continuum axial median orientation of each dataset, weighted by contour level. 
        The gray vertical lines represent the initial orientation of magnetic fields in the models.}
        \label{fig:synth_obs_polar_hist}
    \end{figure*}

\end{appendix}
\end{document}